\documentclass[11pt]{article}
\pdfoutput=1
\usepackage[a4paper,margin=25mm]{geometry}
\usepackage[T1]{fontenc}
\usepackage{lmodern,microtype,amsmath,amssymb,amsthm,mathtools}
\usepackage{enumitem,xcolor,needspace}
\usepackage{float}
\usepackage{tikz}
\usetikzlibrary{arrows.meta,positioning,calc,fit,decorations.pathreplacing}
\usepackage[colorlinks=true,linkcolor=blue!45!black,
citecolor=blue!45!black,urlcolor=blue!45!black]{hyperref}
\hypersetup{pdftitle={An Arithmetic Characterization of Clifford-Cyclotomic Circuits},pdfauthor={Mark Deaconu}}
\setlist{itemsep=2pt,topsep=4pt,leftmargin=1.5em}
\newcommand{\Z}{\mathbb Z}
\newcommand{\Q}{\mathbb Q}
\newcommand{\F}{\mathbb F}
\newcommand{\OO}{\mathcal O}
\newcommand{\HH}{\mathbb H}
\newcommand{\SU}{\operatorname{SU}}
\newcommand{\U}{\operatorname{U}}
\newcommand{\SO}{\operatorname{SO}}
\newcommand{\SL}{\operatorname{SL}}
\newcommand{\CS}{\operatorname{CS}}
\newcommand{\CZ}{\operatorname{CZ}}
\newcommand{\diag}{\operatorname{diag}}
\newcommand{\Stab}{\operatorname{Stab}}
\newcommand{\ket}[1]{\lvert#1\rangle}
\usepackage[most]{tcolorbox}
\newtcolorbox{mainresult}{enhanced,breakable,colback=black!5,colframe=black!5,
 boxrule=0pt,arc=0pt,left=7pt,right=7pt,top=1pt,bottom=3pt,
 before skip=8pt,after skip=8pt}
\newtheorem{theorem}{Theorem}[section]
\newtheorem{lemma}[theorem]{Lemma}
\newtheorem{proposition}[theorem]{Proposition}
\newtheorem{corollary}[theorem]{Corollary}
\theoremstyle{definition}
\newtheorem{example}[theorem]{Example}
\numberwithin{equation}{section}
\tikzset{>={Stealth[length=2.2mm]},
  blk/.style={draw,minimum height=7mm,inner sep=2pt,font=\small,align=center},
  lab/.style={font=\footnotesize},
  roadarrow/.style={->,draw=blue!45!black,line width=.65pt}}
\begin{document}
\title{An Arithmetic Characterization of Clifford-Cyclotomic Circuits}
\author{Mark Deaconu\\[3pt]
{\normalsize Quantum Complexity and Cryptography Laboratory}\\
{\normalsize \'Ecole Polytechnique F\'ed\'erale de Lausanne (EPFL)}\\
{\normalsize\texttt{mark.deaconu@epfl.ch}}}
\date{}
\maketitle

\begin{abstract}
Allowing one clean ancilla, we characterize the unitaries exactly
implementable by the whole family of prime-power Clifford-cyclotomic
circuits in every prime qudit dimension $p$.
For any number of input wires, these are precisely
the unitaries with entries in $\Z[1/p,\zeta_{p^k}]$, where $p^k$
is the order of the non-Clifford phase gate.
One ancilla is optimal in the worst case, replacing the previous
$k-3$ and $k$ upper bounds for qubit (Dinh and Ross) and
qutrit (Glaudell et al.) cyclotomic synthesis, the former being
improved only for $k\ge5$.
The proof uses arithmetic generation tools that also give
ancilla-free arithmetic characterizations of the circuits on two or more wires.
To our knowledge, these characterizations are all new except for qubit
Clifford+$T$ (Kliuchnikov, Maslov and Mosca; Giles and Selinger) and
qubit Clifford+$\sqrt T$ with one clean ancilla (Dinh and Ross). For
qutrit Clifford+$T$, an earlier construction of Kalra et al.\ used two
ancillas.
\end{abstract}
\section{Introduction}\label{sec:intro}
\subsection{Motivation}

The exact characterization of qubit Clifford+$T$ circuits~\cite{KMM,ar:GilesSelinger} is a cornerstone of circuit synthesis. It describes the set of unitaries representable exactly by a Clifford+$T$ circuit as those with entries in a ring $R$, up to a determinant condition. Such characterizations serve as the basis of Ross--Selinger-style approximate synthesis algorithms~\cite{RossSelinger,KMMApproximation} and are a common starting point for the study of exact synthesis~\cite{KMM,ar:GilesSelinger,ar:Kalra,ar:Glaudell}.

Qubit Clifford+$T$ is the first member of a two-parameter family of gate sets. On the one hand, we can keep qubits and allow phase gates of higher order $2^k$, which results in the family of Clifford-cyclotomic gate sets~\cite{mot:FGKM}. These phase gates and their controlled versions appear in the quantum Fourier transform used in Shor's algorithm~\cite{mot:Shor} and in Fourier arithmetic~\cite{mot:Draper}, making them desirable primitives for quantum computation. On the other hand, we can move to qudits of prime dimension $p$.
In this family, the phase gate of order $p^k$ multiplies $\ket{x}$
by $e^{2\pi i x/p^k}$ for $x=0,\ldots,p-1$.
Advances in error correction~\cite{WatsonAnwarBrowne}, magic-state distillation~\cite{CAB,Campbell2014}, and experimental control~\cite{Ringbauer,Hrmo} for qudits of odd prime dimension motivate developing an efficient circuit synthesis theory for them as well.

In this paper, we generalize the qubit Clifford+$T$ characterization across both axes, hoping to advance the more general Clifford-cyclotomic synthesis theory.

\subsection{Background}\label{sec:background}

Every gate of qubit Clifford+$T$ has entries in the ring
$R=\Z[\zeta_8,1/2]$, where $\zeta_m=e^{2\pi i/m}$. Therefore, on $n$
qubits every circuit lies in $\U_{2^n}(R)$, the group of
unitaries on those qubits with entries in $R$. Kliuchnikov, Maslov and
Mosca showed that on a single qubit every unitary in this group is
implementable as a Clifford+$T$ circuit~\cite{KMM}. Moving to two or more qubits, Giles and Selinger
showed the same relationship, but with a determinant condition on the unitary group that depends on the number of qubits. Thus the
Clifford+$T$ unitaries account for one half of $\U_{2^n}(R)$ on two qubits,
one quarter on three and one eighth on four or
more~\cite[Corollary~2]{ar:GilesSelinger}.

These fractions are reciprocals of the \emph{index}, the number of
distinct cosets obtained by multiplying the group of Clifford+$T$ circuits by unitaries
over the same ring. We call a specified number of wires a \emph{register}, and we call a gate set \emph{arithmetic} on a register when this index is finite. Generally, arithmeticity on a single wire does not extend to the Clifford-cyclotomic family. On a single qubit, Clifford+$\sqrt{T}$
still gives the full unitary group over $\Z[\zeta_{16},1/2]$~\cite[Theorem~1.1]{mot:Ingalls}. However, at phase
orders $32,64,\ldots$, the circuits form a subgroup of \emph{infinite
index}~\cite[Theorem~1.3]{mot:Ingalls}. Similarly, single-qutrit Clifford+$T$ has infinite index in the unitary group over
$\Z[\zeta_9,1/3]$~\cite[Theorem~3.8]{mot:EvraParzanchevski}. A central consequence of these findings was that the Ross--Selinger approximate synthesis technique, which promises an approximation of an arbitrary unitary by one whose entries lie in a specified ring, could no longer promise that the approximating unitary was also exactly synthesizable. In our view, this algorithm is both practically useful and the most direct bridge between the space of circuits and the continuous unitary space. It is thus worth recovering when possible.

A \emph{clean ancilla} is an extra
wire initialized in $\ket{0}$ and returned there for every input.
Ancillas were first used to overcome the determinant condition. Giles and
Selinger showed that with a single clean ancilla, every unitary over $R$
on any number of qubits is implementable as a Clifford+$T$
circuit~\cite[Theorem~1]{ar:GilesSelinger}, rather than just a fraction. Allowing the gates to act on a larger Hilbert space by adding an ancilla supplies the extra degrees of freedom that may be needed to generate a larger group of unitaries on the target subspace.

Supplying ancillas for infinite-index gate sets can have a similar effect. Amy et al.\ showed that for the Clifford-cyclotomic gate set with the qubit phase gate of any order $2^k$
with $k\ge3$, every unitary over the ring of entries is implementable with
$k-2$ clean ancillas, on any number of
qubits~\cite[Theorem~1]{qt:AmyCyclotomic}. Their proof uses
catalytic embeddings~\cite{ar:AmyCatalytic}, a constructive technique useful for synthesis, to recover the full unitary group by supplying ancillas. Specifically, a unitary over the ring of
order $2^k$ is replaced by a unitary of twice the size over the ring of
order $2^{k-1}$. The new unitary acts on one more qubit. Repeating this step brings
the order down to $8$, where the theorem of Giles and Selinger applies.
Each step costs an ancilla. Dinh and Ross saved one of them by studying
the effect of these embeddings on the determinant. This gives $k-3$
ancillas for $k\ge4$~\cite[Corollary~6.4]{qt:DinhRoss}. The same method
works for qutrits.
For qutrit Clifford+$T$, Kalra et al.\ showed that two
ancillas suffice over the ring $\Z[\zeta_9,1/3]$
on any number of qutrits~\cite[Theorem~2]{ar:Kalra}. More
generally, Glaudell et al.\ prove a bound of $k+1$ ancillas for
phase order $3^k$, $k\ge2$, and state that a modification uses
$k$ clean ancillas~\cite[Theorem~6.3 and Remark~6.2]{ar:Glaudell}.
The previous bounds for both towers grow with $k$ (Table~\ref{tab:defect}).

\begin{table}[H]
\centering
\small
\begin{tabular}{lccccc}
\hline
 & Order $p$ & $p^2$ & $p^3$ & $p^4$ & $p^k$, $k\ge5$\\
\hline
$p=2$ & Clifford & Clifford & $1$~\cite{KMM,ar:GilesSelinger} & $1$~\cite{qt:DinhRoss} & $k-3$~\cite{qt:DinhRoss}\\
$p=3$ & Clifford & $2$~\cite{ar:Kalra} & $3$~\cite{ar:Glaudell} & $4$~\cite{ar:Glaudell} & $k$~\cite{ar:Glaudell}\\
$p\ge5$ & Clifford & --- & --- & --- & ---\\
\hline
\end{tabular}
\caption{The number of clean ancillas known to suffice before this work, for
Clifford gates with a phase gate of order $p^k$ on qudits of dimension $p$.
A dash marks a case for which we know of no prior bound. The entry ``Clifford'' means that the
phase gate of that order is a Clifford gate.}
\label{tab:defect}
\end{table}

This raises a general question, asked by Dinh and Ross for the
Clifford-cyclotomic gate sets~\cite[Section~8]{qt:DinhRoss}. What is the
smallest number of ancillas that suffices to implement all unitaries with entries in the
ring?

In this paper, we use a different approach for synthesis, based on arithmetic generation in four dimensions. It results in a proof that each prime-power Clifford-cyclotomic gate set is arithmetic on a register of two or more qudits. As a consequence, we answer the power-of-two case of the question of
Dinh and Ross, together with its generalization to qudits of any prime
dimension. We conclude that one clean ancilla always suffices to
implement any unitary over the ring, and that this ancilla cannot be
dropped once the target acts on two or more wires.

\subsection{Results}

For any prime $p$, write $C_{p,n}$ for the Clifford group on $n$ wires and put
\[
 R_{p^k}=\Z[\zeta_{p^k},1/p],\qquad
 T_{p,k}=\diag(1,\zeta_{p^k},\ldots,\zeta_{p^k}^{p-1}).
\]
The Clifford phase conventions are specified in
Section~{\ref{cyc:sec:results}}. The usual $T$ gate is $T_{2,3}$ for
qubits and, up to a Clifford gate, $T_{3,2}$ for qutrits.
Let $\mu_j$ denote the group of $j$th roots of unity, with $\mu_1=\{1\}$.

First we characterize the exactly implementable unitaries on two or more wires, with respect to any prime-power Clifford-cyclotomic gate set.

\begin{mainresult}
\begin{theorem}[Ancilla-free characterization]\label{cyc:thm:arithmetic}
Let $p$ be prime and $n\ge2$. Assume $k\ge3$
for $p=2$ and $k\ge2$ for odd $p$.
Then the circuits on these $n$ wires, without ancillas, form the group
\[
 \langle C_{p,n},T_{p,k}\rangle=
 \{V\in\U_{p^n}(R_{p^k}):\det V\in\Delta_{p,k,n}\},
 \qquad
 \Delta_{p,k,n}=
 \begin{cases}
  \mu_{2^{\max(k+1-n,0)}},&p=2,\\
  \{\pm1\}\mu_{p^{\max(k-n,0)}},&p\text{ odd}.
 \end{cases}
\]
This group has finite index in $\U_{p^n}(R_{p^k})$ and is therefore
arithmetic.
\end{theorem}
\end{mainresult}
The proof is given in Section~\ref{sec:cyclotomic-towers}. The edge cases of two or three
qubits and two qutrits do not follow from the general proof and are treated in Appendix~\ref{cyc:sec:two-wires}.

A circuit $C$ on $m+1$ wires
implements a unitary $U$ on $m$ wires \emph{with one clean ancilla} if
\begin{equation}\label{eq:clean-ancilla}
 C(\ket0\otimes\ket\psi)=\ket0\otimes U\ket\psi
\end{equation}
for every state $\ket\psi$ of the $m$ wires.

\begin{mainresult}
\begin{theorem}[One clean ancilla]\label{thm:one-ancilla}
Let $p$ be prime and $m\ge1$. Assume $k\ge3$ for $p=2$ and $k\ge2$ for odd
$p$. Then a unitary on $m$ wires has an exact implementation over
Clifford+$T_{p,k}$ with one clean ancilla if and only if its entries lie in
$R_{p^k}$.
Moreover, the ancilla cannot be dropped,
except on one qubit at the orders $8$ and $16$: in every other case, some unitary
on $m$ wires with entries in $R_{p^k}$ has no exact implementation
without it.
\end{theorem}
\end{mainresult}
This follows by applying Theorem~\ref{cyc:thm:arithmetic} on $m+1$
wires (Section~\ref{cyc:sec:ancilla}). Table~\ref{tab:defect} lists the previous bounds.

For example, the five-qubit Fourier transform $F$ has entries in $R_{32}$.
However, $F^2$ sends $x$ to $-x$ modulo $32$, which exchanges fifteen pairs
of basis states, and so $(\det F)^2=-1$. Since
Theorem~\ref{cyc:thm:arithmetic} allows only the determinants $\pm1$ here,
$F$ has no circuit on five qubits alone, whereas one clean ancilla suffices for a six-qubit implementation.

For primes $p\ge5$, we start with $T_{p,2}$, the first non-Clifford phase in our cyclotomic family. We prove that Clifford+$T_{p,2}$ contains every determinant-one unitary over the smaller ring $R_p$ on two or more wires. The known qubit result~\cite{ar:GilesSelinger} and our qutrit Clifford+$T$ result (Appendix~\ref{cyc:sec:two-wires}) give the starting cases for the other two prime dimensions. We then extend these starting cases to the cyclotomic gate sets of higher phase order. The base case for $p\ge5$ is sketched in Section~\ref{sec:base-proof-sketch}, and the cyclotomic extension in Section~\ref{sec:cyclotomic-proof-sketch}.

\subsection{Proof sketch of the Clifford+\texorpdfstring{$T_{p,2}$}{T\_p,2} base case}\label{sec:base-proof-sketch}

For $p\ge5$ and $N=p^n$ with $n\ge2$, the first step in proving
Theorem~\ref{cyc:thm:arithmetic} is to synthesize matrices over the
smaller ring $R=R_p=\Z[\zeta_p,1/p]$ using the Cliffords and the phase gate $T_{p,2}$.
We need the inclusion
\begin{equation}\label{eq:arithmetic}
 \SU_N(R_p)\subseteq \langle C_{p,n},T_{p,2}\rangle.
\end{equation}
Let $M\in\SU_N(R)$ be the determinant-one unitary we wish to synthesize. We do this from the top down. Starting from $M$, we show that it can be synthesized with a reduced family of gates. These are in turn synthesized by a smaller family of gates, and so on until we reach Clifford+$T_{p,2}$. Each of these reductions itself uses some Clifford+$T_{p,2}$ gates, such as permutations of the levels. So a smaller family does not generate the larger one on its own, but only together with gates that we already have. The steps below are numbered to match the sections in the paper, so the first one is Step~\ref{sec:arithmeticity}.

\paragraph{Step~\ref{sec:arithmeticity}: four-level embeddings.}
Following Giles and Selinger~\cite[Section~4]{ar:GilesSelinger}, we work through $M$ one column at a time, turning entries into zeros. An arithmetic argument shows that this can be done with unitaries over $R$ that act only on four computational basis states, which we call levels, leaving the others unchanged (Figure~\ref{fig:support-reduction}). Repeated zeroing of entries reduces a unitary to the identity. Thus $M$ can be built from a product of these four-level gates. We then reduce the burden of synthesizing this family of four-level gates by allowing extra action on most other levels, which we show can be cancelled by the following argument. With $U$ the desired four-level block, $G_U$ an unspecified unitary block, and $\oplus$ denoting a block-diagonal sum, let
\[
 W_U=U\oplus I_4\oplus G_U.
\]
Define $W_V$ analogously, let $\Pi$ exchange the first two four-level blocks, and write $[A,B]=ABA^{-1}B^{-1}$ for the commutator. Then
\[
[[W_U,\Pi],W_V]=[U,V]\oplus I_{N-4},
\]
so the two commutators cancel the extra action $G_U$ (Figure~\ref{fig:isolation}).

We prove in Section~\ref{ar:app:compression} (Proposition~\ref{ar:prop:perfection}) that $\SU_4(R)$ is a perfect group, which means that products of these isolated commutators give every special unitary over $R$ on the first four levels. Permutations move it to any four levels. This is a helpful reduction, as we now have full freedom to pick the $G_U$ which makes $W_U$ easiest to synthesize.

\paragraph{Step~\ref{sec:rational-encoding}: rational encoding.}
Now we choose $G_U$ to be a block-diagonal unitary built from the Galois conjugates of $U$, with $F$ denoting the block on the leftover levels. We then show that with this choice of $G_U$, the conjugation of $W_U$ by qudit Hadamard (Fourier) gates maps $W_U$ to a matrix with rational entries outside $F$ (Figure~\ref{fig:rational-encoding}). This reduces the problem to a rational synthesis one, still with some extra freedom to choose or act on $F$ as we like.

\paragraph{Step~\ref{ar:sec:rational}: rational synthesis.}
We reuse the idea of Step~\ref{sec:arithmeticity} to build these rational orthogonal matrices from gates on just four levels, together with signed permutations and flat reflections (those whose axes have $2p$ nonzero entries, all $\pm1$), which are both in Clifford+$T_{p,2}$. Up to signed permutations, we can write the $4\times4$ block of a four-level gate as a two-sided quaternion map. Factoring the quaternions on the left and right gives a finite family of rotations. It is simpler to build these rotations in a block-diagonal matrix, each accompanied by its inverse. We build these pairs using signed permutations and flat reflections and retroactively define $F$ to be the product of all the unwanted inverse blocks.

Reversing the reductions then gives a Clifford+$T_{p,2}$ circuit for $M$. This proves~\eqref{eq:arithmetic}.

\subsection{Proof sketch of Theorem~\ref{cyc:thm:arithmetic}}
\label{sec:cyclotomic-proof-sketch}

We now extend the starting cases to the rest of the Clifford-cyclotomic gate sets. Thus, the new task is to enlarge the ring of entries without adding wires.
On qubits, for example, the rings form the tower
\[
 R_8\subset R_{16}\subset R_{32}\subset\cdots.
\]

We proceed one ring at a time up the tower, by induction on $k$. Since $T_{p,k}^p=T_{p,k-1}$, every circuit over Clifford+$T_{p,k-1}$ is also a circuit over Clifford+$T_{p,k}$. Consequently, the induction hypothesis gives every determinant-one unitary over the preceding ring $R_{p^{k-1}}$ inside Clifford+$T_{p,k}$. The inductive step then uses the new gate $T_{p,k}$, combined with some of the unitaries over $R_{p^{k-1}}$, to synthesize the four-level gates over $R_{p^k}$. By the same arguments as in Section~\ref{sec:base-proof-sketch}, these generate every determinant-one unitary over $R_{p^k}$. Computing the determinants of the circuit generators then gives the full characterization.

\paragraph{The inductive step.}
As in the previous sketch, our only targets are the matrices $W_U=U\oplus I_4\oplus G_U$, one for every four-level gate $U$ over the new ring, where we may choose $G_U$. We build them with the standard catalytic embedding~\cite{ar:AmyCatalytic,qt:AmyCyclotomic}. The new root of unity $\xi=\zeta_{p^k}$ satisfies $\xi^p=\zeta_{p^{k-1}}$. The embedding replaces $\xi$ by a $p\times p$ matrix over the preceding ring with the same relation. For qubits this is
\[
 \xi\longmapsto
 \begin{pmatrix}0&1\\\xi^2&0\end{pmatrix}.
\]
This turns $U$ into a matrix on $4p$ levels with entries in the preceding ring. By the induction hypothesis, this matrix has a circuit. A change of basis by the one-wire gate $T_{p,k}H_p$ then recovers $U$, together with its Galois conjugates over the preceding ring. The conjugates are the only by-product, and we put them in $G_U$. Four levels that the embedding does not touch give the block $I_4$. This is the whole inductive step. A catalytic embedding of an entire register would need an additional wire. However, since we only need to embed a four-level gate, the embedding fits inside the register and we can reuse the same levels for every step up the tower.

This needs $4p+4$ of the $p^n$ levels. Two qudits already have room for all $4p+4$ levels when $p\ge5$, and so do four or more qubits and three or more qutrits. Two or three qubits and two qutrits have too few levels for this technique, and we treat them separately in Appendix~\ref{cyc:sec:two-wires}.

\subsection{Discussion}
Our proof of the base case extends easily to other gate sets. It
uses the gates only through the operations of
Proposition~\ref{ar:prop:native-resources}, so it applies to any gate
set that has these operations and whose gates have entries in $R_p$.
Such a gate set generates exactly the unitaries over $R_p$ whose
determinant is the determinant of one of its circuits. For three or more qudits of
prime dimension $p\ge5$, we show this for Clifford+Toffoli,
Clifford+$\CS$, and Clifford with the cubic phase gate in
Section~\ref{cyc:sec:other-gates}
(Corollary~\ref{cyc:cor:toffoli}). We also expect similar
characterizations for hybrid registers of qubits and qudits of
different dimensions, once conventions for the entangling gates are
fixed. The number theory needed for such registers is already proved
in Section~\ref{ar:app:compression}, which treats the rings
$\Z[\zeta_d,1/M]$ for composite $d$.

The matrix groups of our theorems, which our circuits generate in full on two or more wires,
are classically studied through the symmetries they induce on
a type of geometric object called a Bruhat--Tits building,
in the same way that $\SO_3(\mathbb{R})$ and $\SU_2(\mathbb{C})$
act by rotations of a sphere.
From this perspective, which we explored for qutrits in our previous work~\cite{Buildings}, two gate sequences related by a rewrite rule induce the same symmetry of the building. Working out
this correspondence between known circuit rewrite rules and the
building's symmetries could further develop our understanding of the structure of quantum circuits.

Approximate synthesis is the other natural direction. With our
characterization, the ideas of Ross and
Selinger~\cite{RossSelinger} apply in principle, although in practice
we believe that this form of approximate synthesis is computationally
intractable in these larger dimensions.
The one insight our proof offers is that, up to a single global phase,
we can decompose any unitary into a product of determinant-one unitaries
that each act on only four levels. Each of these factors can then be
approximated separately by an element of $\SU_4(R_{p^k})$,
which is a problem in four dimensions regardless of register size, analogous to two-qubit approximate synthesis. The resulting
four-level gates
are the ones that this paper shows can be synthesized, which makes this
a viable strategy. Adapting this technique, or creating another that
results in low-depth circuits, is an open question.

\section{Preliminaries}\label{sec:conventions}

\paragraph{Rings and unitary groups.}
In Sections~\ref{sec:conventions}--\ref{ar:sec:rational}, $p\ge5$ is
prime and $\zeta=\zeta_p$. We use
\[
 R=R_p=\Z[\zeta,1/p],\qquad A=\Z[1/p].
\]
Thus elements of $R$ are cyclotomic integers divided by powers of $p$.
The unitary and special unitary groups over $R$ are
\[
 \U_m(R)=\{U\in M_m(R):U^\dagger U=I_m\},\qquad
 \SU_m(R)=\{U\in\U_m(R):\det U=1\}.
\]
Similarly $O_m(A)$ denotes the $m\times m$ orthogonal matrices with
entries in $A$.

\begin{lemma}[Arithmetic phases]\label{lem:arithmetic-phases}
The elements $u\in R$ satisfying $u\bar u=1$ are precisely
\[
 \mu_{2p}=\{\pm\zeta^a:a\in\F_p\}.
\]
Consequently, $\det\U_m(R)=\mu_{2p}$.
\end{lemma}
\begin{proof}
The unique prime above $p$ is fixed by conjugation, so
$u\bar u=1$ forces its valuation there to vanish.
Thus $u$ is integral, and all its conjugates have modulus one.
Kronecker's theorem makes it a root of
unity~\cite[Chapter~1]{ar:Washington}.
Every element of $\mu_{2p}$ occurs as the determinant of a
diagonal unitary.
\end{proof}

\paragraph{Clifford gates.}
Basis labels and phase exponents are evaluated in $\F_p$.
In particular, fractions in exponents denote inverses modulo $p$.
Our single-qudit generators are
\begin{align*}
 X\ket x&=\ket{x+1},
 & Z\ket x&=\zeta^x\ket x,\\
 S\ket x&=\zeta^{x(x-1)/2}\ket x,
 & H_{xy}&=\frac{\zeta^{xy}}{g},
\end{align*}
where
\[
 g=\sum_{t\in\F_p}\zeta^{t^2},
 \qquad g\bar g=p.
\]
We call $H$ the Hadamard gate. This normalization makes it unitary
with entries in $R$, since $1/g=\bar g/p$.

The two-qudit Clifford gate used below is
\[
 \operatorname{SUM}\ket{x,y}=\ket{x,x+y}.
\]
We define $C_{p,n}$ to be generated by the single-qudit gates
on individual wires, $\operatorname{SUM}$ on ordered pairs of
wires, and the scalar matrices $\mu_{2p}I_N$.

\paragraph{The phase gate.}
For the base case over $R_p$ we use the order-$p^2$ gate
$T_{p,2}\ket x=\zeta_{p^2}^{\,x}\ket x$, with $x$ represented by
$0,\ldots,p-1$. Its $p$th power is $Z$.

\paragraph{Levels.}
We call the computational basis states of the register its \emph{levels}.
On $n$ qudits we can label them $\ket0,\ldots,\ket{N-1}$, where $N=p^n$.
Each level labels one row and the corresponding column of a gate matrix.

\paragraph{Multilevel gates.}
For an ordered set $P$ of computational basis states, $V[P]$
denotes the unitary that acts as $V$ on those states and fixes
all others. We call this a \emph{multilevel} gate.

A reflection with nonzero real axis $v$ is
\[
 r_v=I-\frac{2vv^\dagger}{v^\dagger v}.
\]
An integer axis is \emph{flat} if it has $2p$ nonzero entries, all
$\pm1$.

\begin{proposition}[Available operations]\label{ar:prop:native-resources}
For $n\ge2$, the Clifford+$T_{p,2}$ group $\langle C_{p,n},T_{p,2}\rangle$ contains the following operations.
\begin{enumerate}[label=\textup{(\roman*)}]
 \item every signed permutation of the $N$ levels
 \item the multilevel Hadamard $H[P]$ on any ordered $p$-set $P$, fixing its complement
 \item every flat reflection $r_v=I-vv^\dagger/p$.
\end{enumerate}
\end{proposition}
\begin{proof}
\emph{A shift on one row.}
Arrange the two-wire basis states $\ket{x,y}$ in a square, with
$\ket{x,y}$ in row $x$ and column $y$.
Put $h=(p-1)/2$ and $L_a=(I\otimes X^h)\operatorname{SUM}^a$, so that
$L_a\ket{x,y}=\ket{x,y+ax+h}$. For each $a\in\F_p$, the gate
$L_a^{-1}(I\otimes T_{p,2})L_a$ is diagonal, and its phase at
$\ket{x,y}$ is $\zeta_{p^2}$ raised to the label $y+ax+h$, read as an
integer from $0$ to $p-1$. Take the product of these $p$ gates. On row $x=0$ the
label is $y+h$ for every $a$, so the phase of the product is
$\zeta_{p^2}^{\,p(y+h)}=\zeta^{y+h}$.
On every other row, $y+ax+h$ runs through all $p$ labels, so the
phase is $\zeta_{p^2}^{\,ph}=\zeta^h$, since $0+1+\cdots+(p-1)=ph$.
Dividing by the common scalar $\zeta^h$ leaves $Z$ on the second wire
when $x=0$, and the identity on every other row. Conjugating by
$H^{-1}$ on the second wire turns this $Z$ into $X$, since
$H^{-1}ZH=X$. The result is the shift $\ket{0,y}\mapsto\ket{0,y+1}$ of
row zero, which fixes all other levels.

\emph{Relabelling levels.}
We need the single-wire permutations $M_a\ket y=\ket{ay}$ for $a\ne0$.
The same calculation will later give a Hadamard on just one row.
Put $Q_a\ket y=\zeta^{ay^2/2}\ket y$, so $Q_a=S^a Z^{a/2}$. Then
\begin{equation}\label{ar:eq:gauss-native}
 Q_a H Q_{1/a} H^{-1} Q_a=\sigma_a H M_a,\qquad \sigma_a\in\{1,-1\}.
\end{equation}
Indeed, both sides are $p\times p$ matrices, indexed by the labels of
one wire as in the definition of $H$. Multiplying out the left side,
with $t$ the label between $H^{-1}$ and $H$, its entry in row $x$ and
column $y$ is
\[
 \frac{1}{p}\sum_{t\in\F_p}\zeta^{a(x^2+y^2)/2+(x-y)t+t^2/(2a)}
 =\frac{\zeta^{axy}}{p}\sum_{t\in\F_p}\zeta^{t^2/(2a)}.
\]
The equality completes the square in $t$, using
$t^2/(2a)+(x-y)t=(t+a(x-y))^2/(2a)-a(x-y)^2/2$, and then replaces
$t+a(x-y)$ by $t$.
The entry of $HM_a$ in row $x$ and column $y$ is $\zeta^{axy}/g$.
The last sum is $\bar g=\sum_t\zeta^{-t^2}$ when $-1/(2a)$ is a square.
Otherwise the nonzero exponents of the two sums cover the squares
and the nonsquares, each twice, and zero occurs once in each sum.
Thus they add to $2\sum_t\zeta^t=0$, and the last sum is $-\bar g$. Also
$g\bar g=\sum_{u,v}\zeta^{u^2-v^2}=\sum_{r,s}\zeta^{rs}=p$,
where $r=u-v$ and $s=u+v$. Hence $\bar g/p=1/g$, proving
\eqref{ar:eq:gauss-native}. Both signs occur as $a$ varies.
Multiplying by $H^{-1}$ and the allowed global sign gives $M_a$ exactly.

We now have the shifts $X$ on each wire, the multiplications $M_a$
and the controlled sums. By elementary row operations they give every
invertible affine map of the labels $(x,y)$
\cite[Sections~III--IV]{ar:Hostens}, so all of these maps are
available as gates. Conjugating the shift of row zero
by such a map gives the shift along any line of the square, with any
nonzero step.
For three noncollinear points $a,b,c$, let $\mathsf R$ shift along
$ab$ from $a$ to $b$ and $\mathsf C$ along $ac$ from $a$ to $c$. The
lines meet only at $a$, so
$\mathsf R\mathsf C\mathsf R^{-1}\mathsf C^{-1}=(a\ b\ c)$. For collinear points take $d$ off
their line and use $(a\ b\ d)(b\ c\ d)=(a\ b\ c)$.
These three-cycles generate all even permutations. If $u$ generates
$\F_p^\times$, the wire gate $M_u$ is odd since it acts as a
$(p-1)$-cycle on each of $p^{n-1}$ rows. This gives all permutations
on two wires.

For more wires, we add one control at a time. Suppose $V$ shifts the
target by one when the controls so far are zero and fixes it otherwise.
Take the two-wire permutation $D$ that doubles the target label when
the new control is zero and fixes it otherwise. When both conditions
hold, $DVD^{-1}$ acts by
\[
 y\ \xrightarrow{D^{-1}}\ y/2\ \xrightarrow{V}\ y/2+1\
 \xrightarrow{D}\ y+2.
\]
Thus $DVD^{-1}V^{-1}$ shifts by one there. If either condition fails,
$D$ or $V$ acts as the identity, so the commutator fixes the target.
This gives a shift on one row for any number of wires. The same
three-cycles and odd permutation then give every permutation.

\emph{A Hadamard and signs on chosen levels.}
Fix the values of all wires except the last, and call the resulting
row $P$, ordered by the last label. Take the permutation $D$ that
doubles this label only on $P$.
Write $\widehat Q_b$ and $\widehat H$ for $Q_b$ and $H$ applied to the
last wire.
The diagonal $D^{-1}\widehat Q_b D\widehat Q_b^{-1}$ fixes every
level outside $P$. On $P$, its phase at $y$ is
\[
 \zeta^{b(2y)^2/2}\,\zeta^{-by^2/2}=\zeta^{3by^2/2}.
\]
Thus we have $Q_{3b}[P]$. Since $p\ge5$, we can divide by three and
obtain every $Q_a[P]$. Using these phases in the one-wire calculation gives
\begin{equation}\label{ar:eq:supported-H}
 Q_a[P]\,\widehat H\,Q_{1/a}[P]\,\widehat H^{-1}\,Q_a[P]\,M_a[P]^{-1}
 =(\sigma_a H)[P].
\end{equation}
On $P$ this is~\eqref{ar:eq:gauss-native}, and on every other row the
two Hadamards cancel. Thus we have both $H[P]$ and $(-H)[P]$.
Permutations move them to any ordered $p$ levels, proving~\textup{(ii)}.
Their quotient changes the signs of all $p$ levels. To change just one
sign, choose $p+1$ levels including the desired one. For each of the
other $p$ levels in turn, change the signs of all but that one in
the chosen set. The desired level changes sign $p$ times and each of the other $p$ levels
changes sign $p-1$ times. This gives a single sign change and proves~\textup{(i)}.

\emph{Flat reflections.}
Take the levels $i,j$ with last label zero in two different rows $P,Q$.
Their transposition reflects in $e_i-e_j$. The last-wire Hadamard
sends this vector to $g^{-1}(\mathbf1_P-\mathbf1_Q)$, where
$\mathbf1_P$ is one on $P$ and zero elsewhere. Scaling the axis
does not change its reflection, so
\begin{equation}\label{ar:eq:flat-native}
 \widehat H\,(i\ j)\,\widehat H^{-1}=r_{\mathbf1_P-\mathbf1_Q}.
\end{equation}
Signed permutations move these $2p$ nonzero entries to any
positions and give them any signs, proving~\textup{(iii)}.
\end{proof}
The non-Clifford phase is essential in the single-row step because Clifford
permutations alone are affine maps of $\F_p^n$.

\Needspace{18\baselineskip}
\section{Four-level embeddings}\label{sec:arithmeticity}

Throughout Sections~\ref{sec:arithmeticity}--\ref{ar:sec:rational},
we work on $n\ge2$ qudits, so $N=p^n\ge p^2$.
Recall that $R=\Z[\zeta,1/p]$.

The aim of this section
is to reduce synthesis of an arbitrary $M\in\SU_N(R)$ to one
family of four-level operations.
We follow the support-reduction strategy of Giles and Selinger~\cite[Section~4]{ar:GilesSelinger}, using matrices in $\SU_4(R)$ on four chosen levels and the identity elsewhere. We show that these operations reduce any $M\in\SU_N(R)$ to the identity. A commutator identity and perfection of $\SU_4(R)$ then reduce their synthesis to the easier targets $W_U=U\oplus I_4\oplus G_U$, with $G_U$ unrestricted.

\begin{figure}[ht]
\centering
\begin{tikzpicture}[x=1cm,y=1cm,font=\small]
 \foreach \x in {0,6.4} {
   \fill[black!4] (\x,1.8) rectangle ++(.95,.65);
   \draw[black!35,line width=.4pt] (\x,0) rectangle ++(.95,2.45);
   \draw[black!35,line width=.4pt] (\x,1.8) -- ++(.95,0);
 }
 \fill[blue!8] (0,0) rectangle (.95,1.8);
 \fill[blue!8] (6.4,.45) rectangle (7.35,1.8);
 \draw[blue!55!black,line width=.7pt] (0,0) rectangle (.95,1.8);
 \draw[blue!55!black,line width=.7pt] (6.4,0) rectangle (7.35,1.8);
 \foreach \y in {.45,.9,1.35} {
   \draw[blue!25] (0,\y) -- (.95,\y);
   \draw[blue!25] (6.4,\y) -- (7.35,\y);
 }
 \node at (.475,2.125) {$w$};
 \node at (6.875,2.125) {$w$};
 \foreach \j/\y in {1/1.575,2/1.125,3/.675,4/.225}
   \node at (.475,\y) {$x_{\j}$};
 \foreach \j/\y in {1/1.575,2/1.125,3/.675}
   \node at (6.875,\y) {$y_{\j}$};
 \node[text=blue!65!black] at (6.875,.225) {$\boldsymbol{0}$};
 \draw[decorate,decoration={brace,amplitude=4pt},
       draw=blue!55!black] (-.15,0) -- (-.15,1.8)
   node[midway,left=7pt,align=right,font=\footnotesize]
   {four nonzero\\coordinates};
 \draw[->,black!35,densely dashed] (1.2,2.125) -- (6.15,2.125)
   node[midway,above=2pt,text=black!65,font=\footnotesize]
   {unchanged};
 \draw[roadarrow] (1.55,.9) -- (5.8,.9)
   node[midway,above=4pt,text=black] {$I\oplus U,\qquad U\in\SU_4(R)$}
   node[midway,below=4pt,text=black,font=\footnotesize]
   {one entry becomes zero};
\end{tikzpicture}
\caption{A four-level gate changes four coordinates and fixes all the
others. Repeating the move reduces the support.}
\label{fig:support-reduction}
\end{figure}
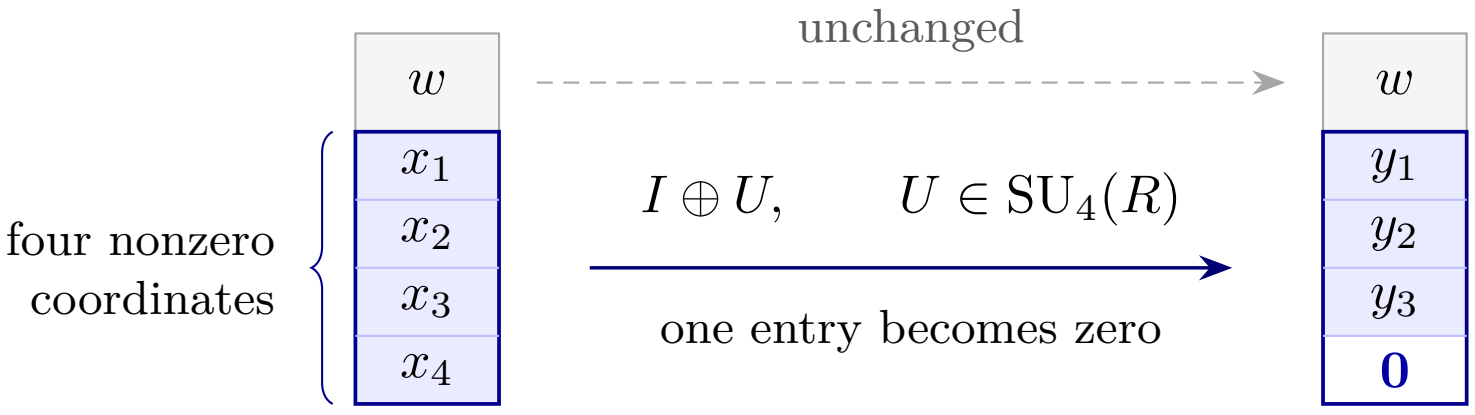

\subsection{Support reduction}
\label{ar:sec:reduction}

As in multiqubit and multiqutrit synthesis
\cite[Section~4]{ar:GilesSelinger},~\cite[Section~3.1]{ar:Kalra},
we send one column to a basis vector and recurse. To reduce the support of $x\in R^4$ as in Figure~\ref{fig:support-reduction}, first find a unit vector
$z\in R^4$ perpendicular to $x$. Then find a unitary $U$ which sends $z$ to $e_4$. The last
coordinate of $x$ becomes zero because
\[
 Uz=e_4\quad\Longrightarrow\quad e_4^\dagger Ux=z^\dagger x=0.
\]

Section~\ref{ar:app:compression} proves that, for every nonzero $x\in R^4$, such $z$ and $U$ can be chosen with entries in $R$ and $\det U=1$. This gives the following support-reduction move.

\begin{lemma}[Support reduction]
\label{ar:lem:hermitian-compression}
For every nonzero $x\in R^4$, some $U\in\SU_4(R)$ makes the last
coordinate of $Ux$ zero.
\end{lemma}

\begin{proposition}[Four-level generators]
\label{ar:prop:coordinate-generation}
For $m\ge4$, multilevel copies of $\SU_4(R)$ generate $\SU_m(R)$.
\end{proposition}
\begin{proof}
The case $m=4$ is immediate. For $m>4$, repeatedly act on four
nonzero entries of the first column with the support reduction operation from Lemma~\ref{ar:lem:hermitian-compression} embedded into those levels, until at most three remain.
The remaining support and the desired basis position fit in four levels.
On these levels the column is a unit vector $y\in R^4$ with
$y_j=0$ for some $j$. Put
\[
 w=y-e_j,\qquad w^\dagger w=2,\qquad Q=I_4-ww^\dagger.
\]
Then $Q$ is a unitary reflection with determinant $-1$ and
$Qy=e_j$. Its entries lie in $R$ because the formula involves no
division. Choose a signed permutation $P$ of determinant
$-1$ taking $e_j$ to the desired basis vector. Then $PQ\in\SU_4(R)$
sends $y$ there.

Every other column is orthogonal to the basis vector just obtained, so the corresponding row is zero off the diagonal. Continue on the unfinished
rows until four remain. The remaining matrix is $I_{m-4}\oplus U$,
where $U\in\SU_4(R)$ because every step preserves determinant one.
Left multiplication by $I_{m-4}\oplus U^{-1}$ therefore gives $I_m$.
Writing $M$ for the original matrix and $E_1,\ldots,E_k$ for the
successive four-level operations, we have
\[
 E_k\cdots E_1M=I_m,\qquad M=E_1^{-1}\cdots E_k^{-1}.
\]
Thus undoing the operations in reverse order expresses $M$ as a
product of multilevel $\SU_4(R)$ operations.
\end{proof}

\subsection{Commutator reduction}

A group is \emph{perfect} when every element is a finite product
of commutators $[A,B]=ABA^{-1}B^{-1}$. The group $\SU_4(R)$ has
this property (Proposition~\ref{ar:prop:perfection} in
Section~\ref{ar:app:compression}).
It therefore suffices to synthesize multilevel embeddings of $[U,V]$ for $U,V\in\SU_4(R)$, as they generate all multilevel $\SU_4(R)$ gates. The next lemma constructs them from implementations $W_U=U\oplus I_4\oplus G_U$, whose action $G_U$ on the remaining levels is unrestricted.
The permutations required by the lemma belong to
$\langle C_{p,n},T_{p,2}\rangle$ by Proposition~\ref{ar:prop:native-resources}.

\begin{lemma}[Commutator reduction]\label{ar:lem:isolation}
Suppose $\Gamma\le\U_N(\mathbb C)$ contains all permutations and,
on two prescribed disjoint four-level blocks, contains
$W_U=U\oplus I_4\oplus G_U$ for every $U\in\SU_4(R)$, with $G_U$
unrestricted. Then $\Gamma$ contains every multilevel $\SU_4(R)$.
\end{lemma}
\begin{proof}
Let $\Pi$ swap the two blocks, fixing the other levels. With
$[A,B]=ABA^{-1}B^{-1}$,
\begin{equation}\label{ar:eq:isolation}
 [W_U,\Pi]=U\oplus U^{-1}\oplus I_{N-8},
 \qquad [[W_U,\Pi],W_V]=[U,V]\oplus I_{N-4}.
\end{equation}
Perfection expresses every element as a product of the isolated
commutators. Permutations place it on any four levels.
\end{proof}

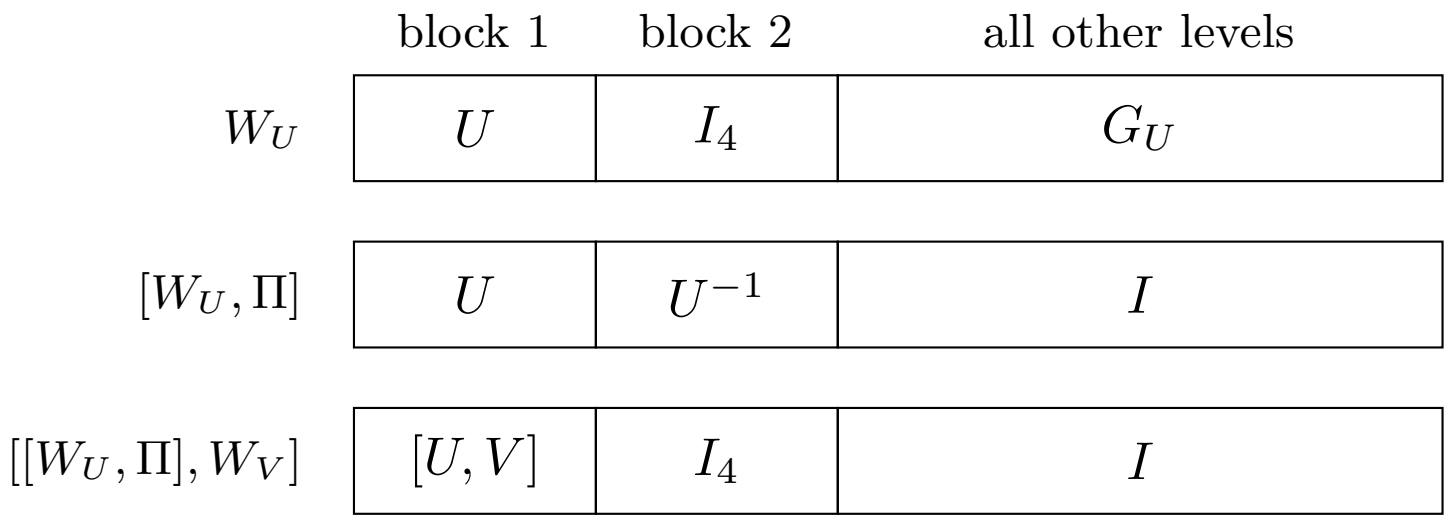
\begin{figure}[ht]
\centering
\begin{tikzpicture}[x=1mm,y=1mm]
\foreach \yy/\lbl/\a/\b/\c in {
  0/{$W_U$}/{$U$}/{$I_4$}/{$G_U$},
  -11/{$[W_U,\Pi]$}/{$U$}/{$U^{-1}$}/{$I$},
  -22/{$[[W_U,\Pi],W_V]$}/{$[U,V]$}/{$I_4$}/{$I$}}{
 \node[lab,anchor=east] at (-2,\yy+3.5) {\lbl};
 \node[blk,minimum width=16mm,anchor=south west] at (0,\yy) {\a};
 \node[blk,minimum width=16mm,anchor=south west] at (16,\yy) {\b};
 \node[blk,minimum width=40mm,anchor=south west] at (32,\yy) {\c};
}
\node[lab] at (8,10) {block 1};
\node[lab] at (24,10) {block 2};
\node[lab] at (52,10) {all other levels};
\end{tikzpicture}
\caption{The commutator reduction lemma. The swap $\Pi$ exchanges the two
four-level blocks and fixes everything else, so the first commutator
cancels the unwanted action $G_U$ and the second cancels the inverse
block.}\label{fig:isolation}
\end{figure}

The same argument applies to the cyclotomic rings of Section~\ref{ar:app:compression}. Therefore we restate the commutator reduction lemma for more general cyclotomic rings, to be used in Section~\ref{sec:cyclotomic-towers}.

\begin{corollary}[Generalized commutator reduction]\label{ar:cor:commutator-criterion}
Let $B=\Z[\zeta_d,1/M]$, where $d\ge5$ and $M\ge1$ are integers
and every prime divisor of $d$ divides $M$, and let $N\ge8$.
Suppose $\Gamma\le\U_N(B)$ contains all even permutations and,
on two fixed disjoint four-level blocks, contains
$W_U=U\oplus I_4\oplus G_U$ for every $U\in\SU_4(B)$, with
$G_U$ unrestricted. Then
\[
 \SU_N(B)\subseteq\Gamma,
 \qquad
 \Gamma=\{V\in\U_N(B):\det V\in\det\Gamma\}.
\]
\end{corollary}
\begin{proof}
The swap $\Pi$ of the two blocks is even because it consists of four
transpositions. Equation~\eqref{ar:eq:isolation} therefore applies.
Perfection (Proposition~\ref{ar:prop:perfection}) gives every
$\SU_4(B)$ operation on the first block. Even permutations move
it to any ordered four levels, since we can correct the parity
of a routing permutation by swapping two levels outside that set.
Four-level generation (Proposition~\ref{ar:prop:cyclotomic-support})
then gives $\SU_N(B)\subseteq\Gamma$.
For any $V$ with determinant in $\det\Gamma$, choose $C\in\Gamma$
with $\det C=\det V$. Then $C^{-1}V\in\SU_N(B)\subseteq\Gamma$,
which proves the equality.
\end{proof}

\Needspace{18\baselineskip}

\section{Rational encoding}
\label{sec:rational-encoding}
\begin{figure}[ht]
\centering
\begin{tikzpicture}[x=1.08cm,y=1cm,font=\small]
 \foreach \i in {0,1,2,3} {
   \pgfmathsetmacro{\yy}{3.3-1.1*\i}
   \fill[blue!10] (1.1*\i,\yy) rectangle ++(1.1,1.1);
 }
 \draw[black!45,line width=.5pt] (0,0) rectangle (4.4,4.4);
 \foreach \a in {1.1,2.2,3.3} {
   \draw[black!12] (\a,0) -- (\a,4.4);
   \draw[black!12] (0,\a) -- (4.4,\a);
 }
 \node at (.55,3.85) {$I_4$};
 \node at (1.65,2.75) {$U$};
 \node at (2.75,1.65) {$\ddots$};
 \node[font=\footnotesize] at (3.85,.55) {$\sigma_{p-1}(U)$};
 \node[text=black!45] at (3.85,3.85) {$0$};
 \node[text=black!45] at (.55,.55) {$0$};
 \node at (2.2,4.75) {$D(U)$};
 \node[font=\footnotesize] at (2.2,-.35) {separate Galois blocks};
 \begin{scope}[xshift=8.64cm]
   \fill[blue!5] (0,0) rectangle (4.4,4.4);
   \foreach \i in {0,1,2,3} {
     \pgfmathsetmacro{\yy}{3.3-1.1*\i}
     \fill[blue!13] (1.1*\i,\yy) rectangle ++(1.1,1.1);
   }
   \draw[blue!45!black,line width=.5pt] (0,0) rectangle (4.4,4.4);
   \foreach \a in {1.1,2.2,3.3} {
     \draw[blue!20] (\a,0) -- (\a,4.4);
     \draw[blue!20] (0,\a) -- (4.4,\a);
   }
   \node at (.55,3.85) {$C_0$};
   \node at (1.65,3.85) {$C_1$};
   \node at (2.75,3.85) {$\cdots$};
   \node at (3.85,3.85) {$C_{p-1}$};
   \node at (.55,2.75) {$C_{p-1}$};
   \node at (1.65,2.75) {$C_0$};
   \node at (2.75,2.75) {$\cdots$};
   \node at (3.85,2.75) {$C_{p-2}$};
   \foreach \x in {.55,1.65,3.85} \node at (\x,1.65) {$\vdots$};
   \node at (2.75,1.65) {$\ddots$};
   \node at (.55,.55) {$C_1$};
   \node at (1.65,.55) {$C_2$};
   \node at (2.75,.55) {$\cdots$};
   \node at (3.85,.55) {$C_0$};
   \node at (2.2,4.75) {$\rho(U)$};
   \node[font=\footnotesize] at (2.2,-.35) {rational blocks $C_j\in M_4(A)$};
 \end{scope}
 \draw[<->,draw=blue!45!black,line width=.65pt] (4.7,2.2) -- (7.7,2.2)
   node[midway,above=4pt,align=center,text=black,font=\footnotesize]
   {Hadamard\\change of basis}
   node[midway,below=5pt,text=black,font=\footnotesize]
   {$H\otimes I_4$};
\end{tikzpicture}
\caption{Each cell is a $4\times4$ block. Mixing all the Galois conjugates
makes the entries rational. Reversing the change of basis recovers $U$
and the protected identity block.}
\label{fig:rational-encoding}
\end{figure}
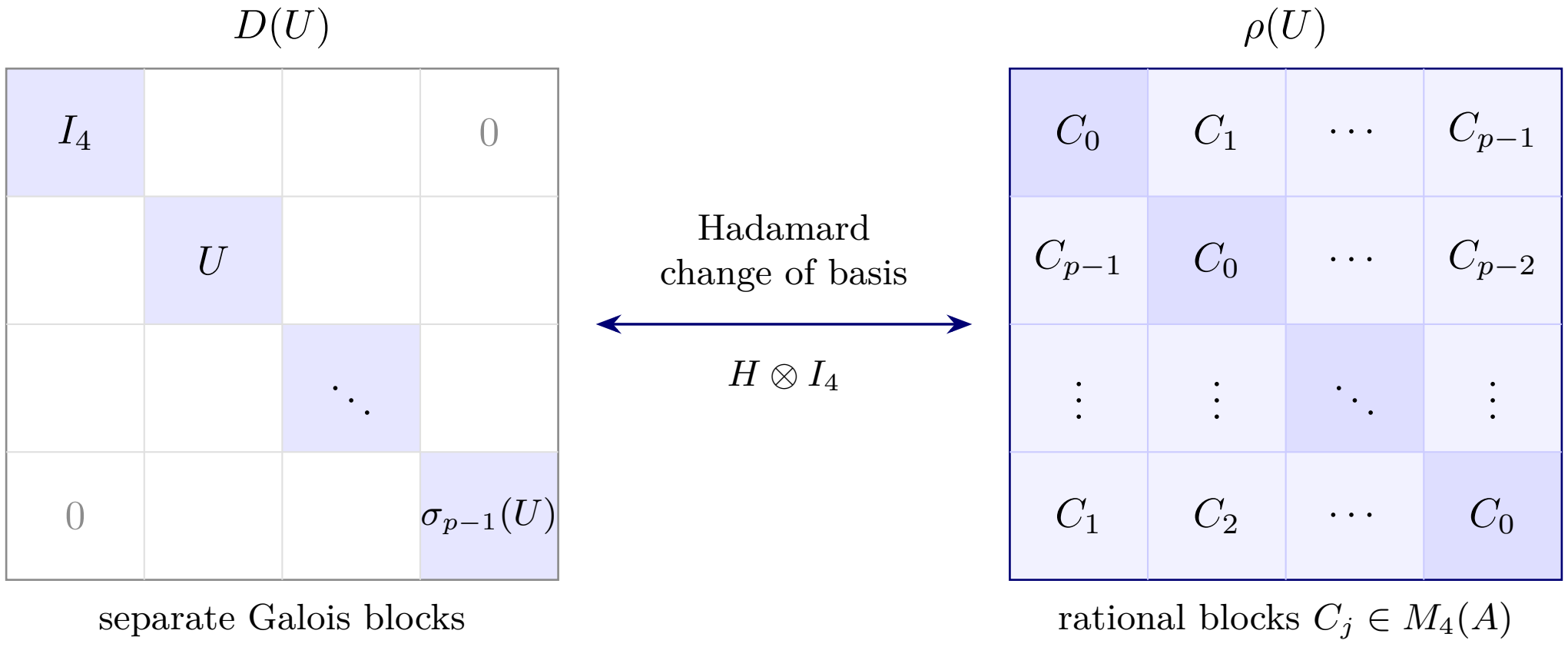

The commutator reduction lemma asks us to implement $U\oplus I_4\oplus G_U$
for each $U\in\SU_4(R)$, without prescribing $G_U$. We use this
freedom to choose $G_U$ such that it contains the other Galois conjugates
of $U$ as blocks, together with a workspace block $F$ that we leave
unspecified. A Hadamard change of basis then produces the unitary
$\rho(U)\oplus F$, where $\rho(U)$ has rational entries in $A=\Z[1/p]$
(Figure~\ref{fig:rational-encoding}). We call this transformation a
rational encoding. It reduces our task to synthesizing the rational
matrices $\rho(U)$, with extra action allowed on the workspace.
Section~\ref{ar:sec:rational} does this, and reversing the change of
basis then gives the required $U\oplus I_4\oplus G_U$.
The multilevel
Hadamards and permutations needed for this encoding are available by
Proposition~\ref{ar:prop:native-resources}.

We now construct $W_U$.

Readers unfamiliar with Galois conjugation can think of it as an extension of complex conjugation. For $1\le t\le p-1$, the automorphism $\sigma_t$ of $K=\Q(\zeta)$ replaces $\zeta$ by $\zeta^t$ throughout an element of $R$. Taking $t=p-1$ gives ordinary complex conjugation. These automorphisms form the Galois group of $K$ over $\Q$, and they commute with complex conjugation. We apply these substitutions to matrices entrywise, calling the resulting matrices Galois conjugates. If a matrix over $R$ is invariant under every Galois conjugation, then its entries are rational. In our case they lie in $A=\Z[1/p]$, the rationals whose denominators are powers of $p$.

We leave a unitary block $F$ over $R$, of dimension $N-4p\ge p^2-4p\ge5$,
unspecified. We will use it as workspace in the rational synthesis step. We now choose
\[
 G_U=\sigma_2(U)\oplus\sigma_3(U)\oplus\cdots\oplus\sigma_{p-1}(U)\oplus F.
\]
Let $\Pi$ swap the first two four-level blocks and fix the others. With this choice, the permuted target is
\[
 \Pi W_U\Pi^{-1}
 =\underbrace{I_4\oplus U\oplus\sigma_2(U)\oplus\cdots\oplus\sigma_{p-1}(U)}_{D(U)\;:\;4p\text{ levels}}
 \oplus\underbrace{F}_{N-4p\text{ workspace levels}}.
\]
The blocks of $D(U)$ are labelled by $t=0,1,\ldots,p-1$. The block
with label $t\ge1$ is $\sigma_t(U)$, and $\sigma_1(U)=U$. There is no
Galois automorphism with label zero, so we put $I_4$ there. This is
the identity block that commutator reduction requires.

The Hadamard change of basis $H\otimes I_4$ on the first $4p$ levels mixes the Galois conjugates and creates the unitary $\rho(U)$, which the next lemma shows has rational entries. This change of basis acts as the identity on the workspace levels, so the full matrix is $\rho(U)\oplus F$.
To recap, we act on $W_U$ with multilevel Hadamards and permutations, which are in Clifford+$T_{p,2}$. We end up with $\rho(U)\oplus F$, where $\rho(U)$ is a fully rational matrix and $F$ is left untouched. Therefore, it is enough to synthesize $\rho(U)\oplus F$ for some $F$, since reversing this process then gives the required $W_U$.

\begin{lemma}[Rational encoding and decoding]\label{ar:lem:encoding}
For $U\in\U_4(R)$ and $\sigma_t(\zeta)=\zeta^t$, define on $4p$ levels
\begin{equation}\label{ar:eq:encoding}
 \begin{aligned}
 D(U)&=I_4\oplus U\oplus\sigma_2(U)\oplus\cdots\oplus\sigma_{p-1}(U),\\
 \rho(U)&=(H\otimes I_4)D(U)(H^{-1}\otimes I_4).
 \end{aligned}
\end{equation}
Then $\rho(U)\in O_{4p}(A)$.
If $\rho(U)\oplus F$ lies in $\langle C_{p,n},T_{p,2}\rangle$ for some
$F\in\U_{N-4p}(R)$, then so does $U\oplus I_4\oplus G_U$ for some
unitary $G_U$.
\end{lemma}

\begin{proof}
Each $\sigma_t$ commutes with conjugation, so $D(U)$ is unitary.
In coordinates $(x,i)$ with $x\in\F_p$ and $1\le i\le4$,
\[
 \rho(U)_{(x,i),(y,j)}
 =\frac1p\left(\delta_{ij}+
 \sum_{t=1}^{p-1}\zeta^{t(x-y)}\sigma_t(U_{ij})\right).
\]
The block in position $(x,y)$ depends only on $y-x$ modulo $p$. This is the block $C_{y-x}$ in Figure~\ref{fig:rational-encoding}. Galois substitutions permute the summands. Thus each entry lies in
$R\cap\Q=A$, and a real unitary matrix is orthogonal.
The basis change $H\otimes I_4$ applies $H$ to the $p$ levels $(x,i)$,
$x\in\F_p$, for each of the four values of $i$. So it is a product of
four multilevel Hadamards, which are available
by Proposition~\ref{ar:prop:native-resources}. Conjugating
$\rho(U)\oplus F$ by
$(H^{-1}\otimes I_4)\oplus I_{N-4p}$ gives $D(U)\oplus F$.
Reorder the blocks to place $U$ first and $I_4$ second. The remaining
Galois conjugates and $F$ form $G_U$. The dimension requirement is
$4p\le p^2\le N$.
\end{proof}

\begin{example}[Encoding a scalar]\label{ex:encoding-scalar}
The same construction works with $1\times1$ blocks in place of
$4\times4$ blocks. Take the scalar $u=\zeta$. Its Galois conjugates are
$\zeta^2,\ldots,\zeta^{p-1}$, so
$D(\zeta)=\diag(1,\zeta,\zeta^2,\ldots,\zeta^{p-1})$ is the gate $Z$.
The formula in the proof above gives
\[
 \rho(\zeta)_{x,y}=\frac1p\sum_{t=0}^{p-1}\zeta^{t(x-y+1)}
 =\begin{cases}1,&y=x+1,\\0,&\text{otherwise},\end{cases}
\]
which is the cyclic shift $X^{-1}$. So the encoding turns a diagonal
phase into a permutation matrix, whose entries are rational. This is
the familiar identity $HZH^{-1}=X^{-1}$. The lemma does the same for a
$4\times4$ unitary over $R$ in place of $\zeta$.
\end{example}

\Needspace{18\baselineskip}
\section{Rational synthesis}
\label{ar:sec:rational}

We use support reduction again to attack this rational synthesis problem.
It suffices to construct a circuit for any $M\in O_m(A)$, $m\le N-4$, while
allowing arbitrary action on four fixed workspace levels (inside the
unspecified block $F$ of the rational encoding). We first show that
$M$ decomposes into orthogonal gates on four levels, together with the
signed permutations and flat reflections of
Proposition~\ref{ar:prop:native-resources}. We then use a quaternion
factorization to implement these four-level gates, which completes the
base case.

\subsection{Support reduction}
\label{ar:sec:rational-matching}

Because $p$ is odd, parity is well-defined in $A=\Z[1/p]$.
An element is \emph{odd} if it is one modulo $2A$.
For support reduction over $A$, we first prove the four-to-three step
when exactly one entry is odd. Lemma~\ref{ar:lem:parity} will arrange
this condition before the column reductions.

We also need to keep track of common factors. A vector over $A$ is
\emph{primitive} if its coordinates have no common factor apart from
powers of $p$, which are invertible in $A$. For example, $(2,3,0,0)$
is primitive and $(2,4,6,0)$ is not. A rotation with entries in $A$ can neither create
nor remove a common factor, so two vectors can only be rotated onto
each other if they have the same one. This is why the next lemma is
stated for primitive vectors. A general vector is handled by dividing
out its common factor first.

The next lemma has two parts. The first says which squared lengths
occur for vectors with only three coordinates. The second says that a
vector can be rotated onto any other vector of the same squared
length. Together they rotate a vector onto one whose last coordinate
is zero. This is the analogue over $A$ of the support reduction in
Lemma~\ref{ar:lem:hermitian-compression}. Like that lemma, it is
proved in Section~\ref{ar:app:compression}.

\begin{lemma}[Support-reducing maps]
\label{ar:lem:rational-arithmetic}
Every positive $c\in A$ with $c\equiv1\pmod{4A}$ is the squared length of a primitive vector in $A^3$. Any two primitive vectors
in $A^4$ with the same positive odd squared length are related
by an element of $\SO_4(A)$.
\end{lemma}

\begin{lemma}[Rational support reduction]
\label{ar:lem:rational-compression}
If $x\in A^4$ has exactly one odd entry, some $U\in\SO_4(A)$
makes the last entry of $Ux$ zero.
\end{lemma}
\begin{proof}
Divide $x$ by an odd greatest common divisor of its coordinates.
The resulting primitive vector has squared length $1$ modulo $4A$.
Lemma~\ref{ar:lem:rational-arithmetic} represents that squared length
primitively on three coordinates and matches the vector to this
representation padded by zero. The same map works before division.
\end{proof}

\subsection{Multilevel synthesis again}

Every unit column in four dimensions has one odd entry, so an
$O_4(A)$ matrix is a permutation modulo $2A$.

\begin{lemma}[Parity preparation]\label{ar:lem:parity}
If $L\ge2p+3$, every $M\in O_L(A)$ satisfies $PM\equiv I_L\pmod{2A}$,
where $P$ is some product of flat reflections and permutations.
\end{lemma}
\begin{proof}
An odd square is one modulo $4A$ and an even square is zero.
Thus the number of odd entries in a unit column is congruent to $1$ modulo $4$.
Our goal is to make this number exactly one in every column, with the
odd entry on the diagonal. If this number exceeds one, the column has
at least five odd entries, so we need an operation that removes four
of them. A four-level gate cannot do this, since it only permutes the
parities of a column. We therefore build, from flat reflections, an
operation that acts modulo two on six chosen positions and flips the
parity of all six whenever an odd number of them are odd. Applied to
five odd entries and one even entry, it leaves a single odd entry.

Choose six positions, partition them into triples $X,Y$, and
choose $2p-3$ further positions $J$. For a set of positions $X$, write
$\mathbf1_X$ for the vector with entry one at each position in $X$
and zero elsewhere. Put
\[
 a=\mathbf1_X+\mathbf1_J,\qquad
 b=\mathbf1_Y+\mathbf1_J,\qquad s=\mathbf1_{X\cup Y}.
\]
The axes $a,b$ are flat, since each has $2p$ entries equal to one. Modulo $2A$, we have
$r_a=I+aa^\dagger$ and $r_ab=a+b=s$, since
$a^\dagger b=2p-3$ is odd. Conjugating $r_b$ by $r_a$ gives
\begin{equation}\label{ar:eq:parity}
 r_ar_br_a\equiv I+ss^\dagger\pmod{2A}.
\end{equation}
This flips the six selected parities when their sum is odd and
leaves all other parities unchanged. In particular, it replaces
five odd entries and one even entry by one odd entry and five even
entries.

Suppose the first $k$ columns are $e_1,\ldots,e_k$ modulo $2A$.
The next column is even in the first $k$ rows. If it has more than
one odd entry, it has at least five, because the number of odd
entries is $1$ modulo $4$. There is also an even entry
in an unfinished row. Otherwise its inner product modulo two with
any other unfinished unit column would be one. Choose the six
positions among unfinished rows and apply~\eqref{ar:eq:parity}.
Earlier columns remain fixed modulo two, even when $J$ uses their
rows. Repeat until one odd entry remains, and permute the unfinished
rows to put it on the diagonal. The column is now $e_{k+1}$ modulo
$2A$. Going through the columns one after another in this way gives
$PM\equiv I_L\pmod{2A}$.
\end{proof}

Lemma~\ref{ar:lem:parity} only controls the matrix modulo two. The
reflections in its proof change the actual entries of every row they
touch, and these include rows of columns that were treated earlier.
This does no harm while we only care about which entries are odd. It
would, however, destroy a column that had already been reduced
exactly to a basis vector. So we apply the lemma first, once, to the
whole matrix. After that we reduce the columns exactly, one at a
time, using only four-level gates.
These gates preserve the number of odd entries in each column because
they act as permutations modulo two.

The exact reduction of a column ends with a unit vector on four
levels, and we then need a gate in $O_4(A)$ that sends it to a basis
vector. Quaternions give such a gate directly.
Identify $\Q^4$ with the Hamilton quaternions $\HH$ by writing
\[
 q=q_0+q_1i+q_2j+q_3k,\qquad i^2=j^2=k^2=ijk=-1,
 \qquad N(q)=q\bar q=q_0^2+q_1^2+q_2^2+q_3^2.
\]
The identity $N(qr)=N(q)N(r)$ shows that multiplication by a
quaternion of norm one preserves lengths, so it is an orthogonal map.
In particular, if $w$ is a unit vector with entries in $A$, then left
multiplication by $\bar w$ has entries in $A$ and sends $w$ to
$\bar ww=1$, which is the first basis vector.
We will also use that left and right multiplication by $q$
have determinant $N(q)^2$, and we write
$\mathcal L=\Z+\Z i+\Z j+\Z k$ for the integer quaternions,
also called the Lipschitz order.

\begin{proposition}[Rational factorization]\label{ar:prop:rational-factorisation}
For $L\ge2p+3$, the group $O_L(A)$ is generated by signed
permutations, multilevel copies of $O_4(A)$, and flat reflections.
\end{proposition}
\begin{proof}
Apply Lemma~\ref{ar:lem:parity} to the whole matrix. Every column now
has exactly one odd entry, and four-level orthogonal gates preserve
this property. Take the first column. As long as it has at least four
nonzero entries, choose four of them, including its odd entry, and
apply Lemma~\ref{ar:lem:rational-compression} to make one of them
zero.

Once at most three nonzero entries remain, they fit into a four-level
block together with the desired basis position. On these four levels
the column is a unit vector $w$, which we regard as a quaternion.
Left multiplication by $\bar w$ sends it to a basis vector, and a
permutation moves this to the desired position. The first column is
now a basis vector, so by orthogonality the rest of its row is zero.
As in Proposition~\ref{ar:prop:coordinate-generation}, continue in
the same way with the remaining columns on the unfinished rows, until
a single four-level block is left, and multiply by its inverse.
Reversing these operations gives the factorization.
\end{proof}

\subsection{Two-sided quaternion form}
\label{ar:sec:quaternion-generation}

Signed permutations and flat reflections are already available by
Proposition~\ref{ar:prop:native-resources}.
It remains to synthesize four-level $O_4(A)$ gates, which we now
reduce to a finite family.
Recall that four real coordinates form a quaternion. Its norm is the squared length of the corresponding vector, and its conjugate negates the $i,j,k$ coefficients.
We can now use the fact that integer orthogonal bases of equal-length vectors admit a two-sided quaternion representation~\cite[Theorem~3.9]{ar:KissKutas}. Combining this with the norm-$p$
factorization used in golden-gate constructions~\cite[Theorem~2.6.13]{ar:DSV},~\cite[Section~3.2]{ar:PS}
gives a finite generating family for $O_4(A)$. It consists of signed permutations
and rotations of the form
\begin{equation}\label{ar:eq:library}
 B_{q,r}(x)=\frac{qxr}{p},
\end{equation}
where $q$ and $r$ are integer quaternions of norm $p$.
The norm and determinant formulas above give $B_{q,r}\in\SO_4(A)$.

\begin{proposition}[Two-sided golden gates]\label{ar:prop:quaternion-library}
The signed permutations and the matrices $B_{q,r}$ generate $O_4(A)$.
\end{proposition}
\begin{proof}
Let $M\in O_4(A)$ and choose $k\ge0$ so that $p^kM$ is integral.
The columns of $p^kM$ are orthogonal
with squared length $p^{2k}$, so each has one odd entry, in a
distinct row. Let $P$ be the row permutation that moves these odd
entries onto the diagonal. By the representation theorem of Kiss and
Kutas~\cite[Theorem~3.9]{ar:KissKutas}, there are a diagonal sign
matrix $Q$ and integer quaternions $a,b\in\mathcal L$, with norms
$N(a)=p^r$ and $N(b)=p^s$ where $r+s=2k$, such that
\[
 (PMQ)(x)=\frac{axb}{p^k}.
\]
Put $t=\max(r,s)$. Since $r,s$ have the same
parity, replacing $a,b$ by
$a'=p^{(t-r)/2}a$, $b'=p^{(t-s)/2}b$ gives
\[
 (PMQ)(x)=\frac{a'xb'}{p^t},\qquad N(a')=N(b')=p^t.
\]

The factorization theorem of Davidoff, Sarnak and
Valette~\cite[Theorem~2.6.13]{ar:DSV} writes each of $a'$ and $b'$ as
a unit times a product of $t$ integer quaternions of norm $p$. Suppose first that $t>0$. A
unit times a quaternion of norm $p$ is again an integer quaternion of
norm $p$, so we can merge the unit into the factor next to it. This
gives $a'=q_1\cdots q_t$ and $b'=r_t\cdots r_1$, where every $q_m$
and $r_m$ is an integer quaternion of norm $p$. Then
\[
 PMQ=B_{q_1,r_1}\cdots B_{q_t,r_t}.
\]
If $t=0$, then $a'$ and $b'$ are units themselves, and left and right
multiplication by a unit is a signed permutation. This proves the
claim in both cases.
\end{proof}

There are only finitely many integer quaternions of norm $p$,
so the generating family depends only on $p$. It remains to implement these rotations on four chosen levels,
allowing extra action on the same four workspace levels.

\subsection{Pairing a rotation with its inverse}

Since signed permutations and flat reflections are in Clifford+$T_{p,2}$, we have reduced the proof of~\eqref{eq:arithmetic} to synthesizing each of these rotations on four chosen levels. For each $B=B_{q,r}$, synthesizing $B\oplus B^{-1}$ is sufficient because we can make the inverse act on the four workspace levels, whose final action is
unspecified.

\begin{lemma}[Reflection decomposition]\label{ar:lem:paired}
Let $B=B_{q,r}$ with $N(q)=N(r)=p$. For $a\in\{1,i,j,k\}$,
put $c_a=qa$ and $d_a=a\bar r$. Then
\begin{equation}\label{ar:eq:paired}
 r_{(c_1,-d_1)}\,
 r_{(c_i,-d_i)}\,
 r_{(c_j,-d_j)}\,
 r_{(c_k,-d_k)}
 \begin{pmatrix}0&I_4\\ I_4&0\end{pmatrix}
 =B\oplus B^{-1}.
\end{equation}
Each reflection has an integer axis of squared length $2p$.
\end{lemma}
\begin{proof}
To synthesize $B\oplus B^{-1}$, we first swap the two four-level
blocks, then use four reflections to swap corresponding vectors of
two bases. The quaternion formula for $B$ tells us which bases to
use, namely $\{c_a\}$ and $\{d_a\}$. Both are rotations of the
standard basis of $\mathbb{R}^4$ with a scaling of $\sqrt{p}$, and
are thus orthogonal bases themselves. The rotation $B$ takes the
second basis to the first, since $Bd_a=qa\bar rr/p=c_a$.

A reflection swaps equal-length vectors when its axis is their
difference. Thus the axis $(c_a,-d_a)=(c_a,0)-(0,d_a) \in \mathbb{R}^8$ gives a
reflection exchanging $(c_a,0)$ and $(0,d_a)$. It fixes the other
three pairs by orthogonality. For $x,y\in\mathbb R^4$, the four reflections therefore send
$(x,y)$ to $(By,B^{-1}x)$. Applying an ordinary block swap first
gives~\eqref{ar:eq:paired}. The quaternion formula ensures that all
four axes have integer entries and the same squared length
$N(c_a)+N(d_a)=2p$.
\end{proof}

At this point, the task is one of reflection synthesis. It remains to synthesize reflections whose integer axes have squared length $2p$. The next recursion reduces them to
flat axes, whose reflections already have the Clifford+$T_{p,2}$
circuits of Proposition~\ref{ar:prop:native-resources}.

\begin{lemma}[Flattening]\label{ar:lem:reflection-recursion}
If $N\ge3p+1$ and $v\in\Z^N$ has squared length $2p$, then $r_v$ is
a product of flat reflections and signed permutations. The resulting
operator fixes every coordinate where $v$ is zero.
\end{lemma}
\begin{proof}
Induct on the even nonnegative integer
$\Delta(v)=2p-\sum_i|v_i|$, which is zero exactly for flat axes.
We write $r_v$ as $r_ar_br_a$ for two vectors $a,b\in\Z^N$ of squared
length $2p$ that are closer to flat than $v$. We define $a$ and $b$
entry by entry.
Group the nonzero coordinates of $v$ into pairs of positions whose
entries have the same parity. The number of odd entries is even
because the squared length $2p$ is even, and a leftover even entry is
paired with a position where $v$ is zero. Let $i,j$ be the two
positions of one pair, and write $x=v_i$ and $y=v_j$. At these two
positions, the entries of $a$ and $b$ are
\[
 (a_i,a_j)=\left(\frac{x-y}{2},\frac{x+y}{2}\right),\qquad
 (b_i,b_j)=\left(-\frac{x+y}{2},\frac{x-y}{2}\right),
\]
which are integers because $x$ and $y$ have the same parity. Next,
choose $p$ further positions where $v$ is zero and give both $a$ and
$b$ the entry one there. All remaining entries of $a$ and $b$ are
zero. Then
\[
 a-b=v,\qquad a^\dagger a=b^\dagger b=2p,
 \qquad a^\dagger b=p.
\]
Conjugating $r_b$ by $r_a$ sends its axis $b$ to $r_ab=-v$, which defines the same reflection as $v$. Hence
\begin{equation}\label{ar:eq:reflection-recursion}
 r_v=r_ar_br_a.
\end{equation}
For each pair,
$|(x-y)/2|+|(x+y)/2|=\max(|x|,|y|)$, so
$\Delta(a)=\Delta(b)\le\Delta(v)/2$. By induction, $r_a$ and $r_b$ are
products of flat reflections, and hence so is $r_v$.

It remains to check that there is always room for this construction.
It uses positions where the current axis is zero, namely at most one
to complete a pair and $p$ for the common ones. An integer vector of
squared length $2p$ has at most $2p$ nonzero entries. So among
$N\ge3p+1$ positions there are always at least $p+1$ where it is zero.
Finally, the individual reflections in the product do act on these
extra positions. But the product is equal to $r_v$ as a matrix, and
$r_v$ fixes every coordinate where $v$ is zero. So the extra positions
are returned unchanged, whatever they contain, and can be used again
for the next reflection.
\end{proof}

Using the same four workspace levels for each rotation $B_{q,r}$ now
gives the rational circuit required by the encoding.
\begin{lemma}[Rational circuits]
\label{ar:lem:rational-circuit}
For $1\le m\le N-4$ and $M\in O_m(A)$, some $F_4\in O_4(A)$ satisfies
\begin{equation}\label{ar:eq:rational-circuit}
 M\oplus F_4\oplus I_{N-m-4}\in \langle C_{p,n},T_{p,2}\rangle.
\end{equation}
\end{lemma}
\begin{proof}
Reserve four levels and pad $M$ by identity to $L=N-4$ levels.
Since $L\ge p^2-4\ge2p+3$, Proposition~\ref{ar:prop:rational-factorisation}
factors this matrix into signed permutations, flat reflections and
four-level orthogonal gates. The first two have Clifford+$T_{p,2}$ circuits
by Proposition~\ref{ar:prop:native-resources}.
Factor each four-level gate using
Proposition~\ref{ar:prop:quaternion-library}, then implement each
rotation $B_{q,r}$ beside its inverse on the workspace block using
Lemmas~\ref{ar:lem:paired} and~\ref{ar:lem:reflection-recursion}.
The extra positions that these reflections need fit because
$3p+1\le p^2\le N$, and each reflection circuit returns them
unchanged.
Each of these circuits also applies the inverse rotation
$B_{q,r}^{-1}$ to the four reserved levels. So the complete circuit
acts on the reserved levels as the product of these inverses, which is
a matrix in $O_4(A)$. This is the matrix $F_4$ of the statement.
\end{proof}

\subsection{Completing the base case}\label{ar:sec:completion}

Reversing the reductions now proves~\eqref{eq:arithmetic}. All three dimension
requirements hold on two qudits. We have $4p+4\le p^2$ for the encoding and
workspace block, $3p+1\le p^2$ for the reflection recursion and
$p^2-4\ge2p+3$ for rational support reduction. This includes $p=5$,
where the encoding and workspace block use $24$ of the $25$ levels.

\begin{proof}[Proof of~\eqref{eq:arithmetic}]
Given $U\in\SU_4(R)$, Lemma~\ref{ar:lem:encoding} constructs
$\rho(U)\in O_{4p}(A)$. Since $4p+4\le p^2$, apply
Lemma~\ref{ar:lem:rational-circuit} and decode to obtain
$U\oplus I_4\oplus G_U$. Commutator reduction gives every multilevel
$\SU_4(R)$, and Proposition~\ref{ar:prop:coordinate-generation} gives
$\SU_N(R)\subseteq \langle C_{p,n},T_{p,2}\rangle$.
\end{proof}

\Needspace{18\baselineskip}
\section{Arithmetic and Perfection}
\label{ar:app:compression}

The proof of the base case relied on three results that go deeper
into number theory. The first is support reduction over $R$
(Lemma~\ref{ar:lem:hermitian-compression}). The second is that
$\SU_4(R)$ is perfect, which commutator reduction needs. The third is
the support reduction over $A$ used in Section~\ref{ar:sec:rational}
(Lemma~\ref{ar:lem:rational-arithmetic}), which we prove here by the
same method as the first.
Section~\ref{sec:cyclotomic-towers} will need the first two results
for the larger family of rings $R_{p^k}$, so we give the more general
proofs here. A reader who takes these results on trust can go directly
to Section~\ref{sec:cyclotomic-towers}.

Throughout this section we work with a more general ring, for which
we keep the letter $R$,
\[
 R=\Z[\zeta_d,1/M],
\]
where $d\ge5$ and $M\ge1$ are integers such that every prime divisor
of $d$ divides $M$. Taking $d=M=p$ gives back the ring $R=R_p$ of the
base case. Taking $d=p^k$ and $M=p$ gives the ring $R_{p^k}$ at each
height of the tower. The general statements are
Proposition~\ref{ar:prop:cyclotomic-support} for support reduction and
Proposition~\ref{ar:prop:perfection} for perfection.

Write $K=\Q(\zeta_d)$, let $K^+$ be its maximal real subfield, and put
$\OO=\Z[\zeta_d]$.
The extension $K/K^+$ is quadratic. The hypothesis $d\ge5$ is used in
the proof of perfection, where we explain it. We write
$h(w,w')=w^\dagger w'$ for the Hermitian form on column vectors,
$q(w)=h(w,w)$ and $N(a)=a\bar a$.

\subsection{Strong approximation}
\label{ar:sec:patching}

The solutions that support reduction asks for must have entries in
$R$. Over the field $K$, where we may divide, we will be able to find
solutions, but their entries will in general have denominators that
are not allowed in $R$. The strong approximation theorem then provides
a correction, which turns a solution over $K$ into one with entries in
$R$. This subsection prepares the statement of that theorem. We first
say what it means to have no denominator at one prime, which gives a
test for membership in $R$ one prime at a time, and we then state the
theorem.

\paragraph{Testing denominators one prime at a time.}
An element of $K$ lies in $R$ exactly when its denominator
involves only primes dividing $M$. We test this at the primes of
$K^+$ and not of $K$, because the unitary groups below are defined by
polynomial equations over $K^+$ and not over $K$, as we explain before
the strong approximation theorem (Theorem~\ref{ar:thm:strong}).

Let $\OO^+$ be the ring of integers of $K^+$. A \emph{finite place}
$v$, which we also call a prime of $K^+$, is a nonzero prime ideal
of $\OO^+$, with valuation $\operatorname{ord}_v$. It contains exactly
one prime number, the prime number \emph{below} $v$, and we say that
$v$ \emph{divides} $M$ when this prime number divides $M$. We write $K^+_v$ for the completion
of $K^+$ at $v$ and $\OO^+_v$ for its valuation ring. For $K^+=\Q$
these are $\Q_\ell$ and $\Z_\ell$.
These notions are recalled in~\cite[\S1.1]{ar:PR}.
We use two features of these rings.
\begin{itemize}
\item \emph{They isolate one prime.} An element of $K^+$ belongs to
$\OO^+_v$ exactly when it has no denominator at $v$.
\item \emph{Integrality survives small changes.} The ring $\OO^+_v$
is open in $K^+_v$. So if $a$ is integral at $v$ and $b$ is close
enough to $a$ in $K^+_v$, then $b$ is integral at $v$ as well. This is
why the theorem below can work with approximations.
\end{itemize}

\paragraph{Matrix entries at a place.}
The fields $K^+_v$ are completions of $K^+$, while our
matrix entries lie in $K$. To view a matrix over $K$ at the place $v$
we must say where its entries then live. An element of $K$ has the form
$a+b\zeta_d$ with $a,b\in K^+$, and at $v$ we let $a$ and $b$ range
over $K^+_v$ instead. This gives the ring
\[
 E_v=\{\,a+b\zeta_d:\ a,b\in K^+_v\,\},
\]
with the same rules of multiplication and conjugation as in
$K$.\footnote{Equivalently, $E_v=K\otimes_{K^+}K^+_v$. Here $\zeta_d$
is a formal symbol subject to these rules, and not a chosen root of
its minimal polynomial in $K^+_v$.} It
contains $K$ as a subring, $K\subset E_v$, because $K^+\subset K^+_v$.
A unitary matrix at $v$ is a matrix
with entries in $E_v$ satisfying $U^\dagger U=I$.

The ring $E_v$ takes one of two forms. Either it is a field, and
then it is a quadratic extension of $K^+_v$, or it is a product
$K^+_v\times K^+_v$ in which complex conjugation exchanges the two
factors, so that $\overline{(c_1,c_2)}=(c_2,c_1)$. When it is a product, the
place $v$ is said to \emph{split}. The elements of $E_v$ with no
denominator at $v$ form the ring
\[
 \OO_v=\{\,a+b\zeta_d:\ a,b\in\OO^+_v\,\},
\]
which in the split case is $\OO^+_v\times\OO^+_v$.

Unitary matrices at a split place have a simple description. A vector
over $E_v=K^+_v\times K^+_v$ is a pair $w=(w_1,w_2)$ of vectors over
$K^+_v$. Since conjugation exchanges the two factors, the Hermitian
form is
\begin{equation}\label{ar:eq:split-form}
 h(w,w')=\bigl(w_2^{\mathsf T}w'_1,\;w_1^{\mathsf T}w'_2\bigr).
\end{equation}
So the form pairs first components with second components by the dot
product. A pair $(g_1,g_2)$ of $m\times m$ matrices is unitary exactly when
$g_2=(g_1^{\mathsf T})^{-1}$, and the special unitary group at a split
place is $\SL_m(K^+_v)$.

\paragraph[The test for membership in R.]{The test for membership in $R$.}
It remains to say at which places we test. Let $S$ consist of the
real places of $K^+$, that is, its embeddings into $\mathbb R$,
together with the finite places that divide $M$. There is at least
one such finite place, because $d$ has a prime divisor and it divides
$M$.
We impose no integrality condition at the places of $S$, because real places do not
test divisibility, and powers of $M$ are allowed in denominators. At
every other finite place, we require integrality in $\OO_v$. Thus
\emph{integral outside $S$} means exactly that the entries lie in $R$.
For $a\in K$ we have
\[
 a\in R\quad\Longleftrightarrow\quad
 a\in\OO_v\quad\text{for every finite }v\notin S.
\]
Indeed, the condition $a\in\OO_v$ says that the fractional ideal
$a\OO$ has no negative exponent at the primes of $K$ above $v$. A
nonzero fractional ideal has only finitely many negative prime
exponents, and if they occur only above primes dividing $M$, a power
of $M$ clears them. This test applies entry by entry to vectors and
matrices. To build a unitary matrix over $R$ it therefore suffices
to build one over $K$ and to make it integral at every finite place
outside $S$.

\paragraph{Strong approximation.}
The strong approximation theorem is a Chinese remainder theorem for
groups of matrices. The Chinese remainder theorem produces an integer with
prescribed residues modulo powers of finitely many primes.
Equivalently, $\Z$ is dense in any finite product of the rings
$\Z_\ell$. Strong approximation asserts the same kind of density for
a group $J$. An element of $J$ over the field can be found arbitrarily
close to prescribed elements at finitely many primes, and integral at
all the other primes outside $S$.

This cannot hold unconditionally: notably, a rotation with integer
entries is a signed permutation matrix, and a unitary matrix with
entries in $\OO$ has roots of unity as its nonzero entries, by Kronecker's theorem as in
Lemma~\ref{lem:arithmetic-phases}. So the elements of our groups that
are integral at every prime form a finite group, and a finite group is
not dense in anything of interest. The density has to be bought by
giving up integrality at the places of $S$, and it holds only if the
group is \emph{noncompact} at one of them, meaning that it contains
matrices with arbitrarily high powers of that prime in their
denominators. This is the arithmetic role of the denominator $1/M$ in
$R$, which for the rings $R_{p^k}$ is $1/p$.

To state the theorem, let $J$ be a group of
matrices defined by polynomial equations with coefficients in $K^+$,
such as a special unitary group, or the subgroup of one that fixes
a given vector. The unitary
condition $U^\dagger U=I$ is not polynomial in the entries of $U$ over
$K$. It becomes polynomial over $K^+$ when each entry is written as
$a+b\zeta_d$ with $a,b\in K^+$, because conjugation is linear in the
coordinates $(a,b)$. We write $J(K^+)$ for the elements of $J$ over
the field, and $J(K^+_v)$ for its elements over the completion at $v$.
For a unitary group these are the unitary matrices with entries in $K$
and in $E_v$, respectively.

To speak of integrality we first fix a lattice of integral
vectors. Suppose that $J$ acts linearly on a $K^+$-vector space, and
let $L$ be a \emph{full lattice} in that space. This is a finitely
generated module over $\OO^+$ that spans the vector space, and its
vectors are the ones we call integral. Write $L_v$ for its completion.
For unitary groups of $m\times m$ matrices we take $L=\OO^m$, whose
completions are
$\OO_v^m$. The equality $jL_v=L_v$ then says that both $j$ and its
inverse have entries in $\OO_v$.

\begin{theorem}[Strong approximation
\textup{\cite[Theorem~7.12]{ar:PR},
\cite[Theorem~2.3]{ar:Rapinchuk}}]
\label{ar:thm:strong}
Let $J$, acting on a space with a full lattice $L$, be as above.
Suppose that
\begin{enumerate}[label=\textup{(\alph*)}]
\item $J$ is connected, simply connected and absolutely almost
simple, and
\item $J(K^+_{v_0})$ is noncompact for some finite place $v_0\in S$.
\end{enumerate}
Let $\Sigma$ be a finite set of finite places outside $S$, and for
each $v\in\Sigma$ let $\mathcal U_v\subseteq J(K^+_v)$ be a nonempty
open set. Then there is $j\in J(K^+)$ such that
\[
 j\in\mathcal U_v\quad(v\in\Sigma),\qquad
 jL_v=L_v\quad(v\notin S\cup\Sigma).
\]
\end{theorem}

For unitary groups, the condition $jL_v=L_v$ is the test for
membership in $R$ at the place $v$. So $j$ passes this test at every
place outside $S$ except those of $\Sigma$, and at the places of
$\Sigma$ it lies in an open set $\mathcal U_v$ that we are free to
choose.\footnote{In the
cited sources integrality is measured in a fixed matrix form of $J$
and not through a lattice. At all but finitely many primes,
integrality in that sense implies $jL_v=L_v$, and at every prime the
elements of $J(K^+_v)$ that preserve $L_v$ form an open subgroup. So
the conditions in the statement above describe a nonempty open set of
the kind to which the cited theorem applies.} When the conclusion
of the theorem holds for a group $J$, we say that $J$ \emph{has strong
approximation away from $S$}.

The conditions in hypothesis~(a) are standard structural conditions
on such groups, and we will not need their definitions. They hold for the
special unitary groups used below because over an algebraic closure of
$K^+$ the quadratic extension splits into two factors, exactly as at a
split place, and they become $\SL_m$, $m\ge2$. The norm-one quaternion
group used for Lemma~\ref{ar:lem:rational-arithmetic} likewise becomes
$\SL_2$ \cite[\S2.3.1 and Proposition~2.15(3)]{ar:PR}.
Hypothesis~(b) has to be checked in each application.

\subsection{Application to support reduction}
\label{ar:sec:support-plan}

The goal is to prove
Lemma~\ref{ar:lem:hermitian-compression} for every ring $R$ of this
section, that is, to show that every nonzero $x\in R^4$ can be sent to
a vector with last coordinate zero by a matrix in $\SU_4(R)$.

Recall from Section~\ref{ar:sec:reduction} what this requires. To make
the last coordinate of $Ux$ zero, one finds a unit vector $z$
perpendicular to $x$ and a unitary matrix $U$ that sends $z$ to $e_4$,
and then $e_4^\dagger Ux=z^\dagger x=0$. We therefore need two things
with entries in $R$.
\begin{enumerate}[label=\textup{(\roman*)}]
\item A unit vector $z$ in the space $W=x^\perp\subset K^4$ of vectors
perpendicular to $x$.
\item A matrix $V\in\SU_4(R)$ whose last column is $z$, because
$U=V^{-1}$ then sends $z$ to $e_4$.
\end{enumerate}
We call them the vector~(i) and the matrix~(ii).

Both are found with strong approximation (Theorem~\ref{ar:thm:strong}), and we now say what
each part of its statement means for them. Suppose that we already
have a solution over the field $K$, whose entries may have
denominators. In~(i) this is a unit vector $z_0$ in $W$ with entries
in $K$. In~(ii) it is a matrix $g_0\in\SU_4(K)$ with last column $z$,
that is, a matrix that sends the basis vector $e_4$ to $z$. The
lattice is $L=\OO^4$. The theorem is applied twice, first for~(i) and
then for~(ii), which uses the vector $z$ that~(i) has produced. The
group $J$, the sets $\Sigma$ and $\mathcal U_v$, and the element $j$
are different in the two applications.

The group $J$ consists of the changes that do not ruin the solution,
and we call it the \emph{group of corrections}. In~(i), every special
unitary map of $W$ sends $z_0$ to another unit vector in $W$. So
$J=\SU(W)$, the group of these maps, extended to $K^4$ by the identity
on $W^\perp$. In~(ii), the special unitary matrices that send $e_4$ to
$z$ are exactly the products $g_0j$ in which $j$ is a special unitary
matrix that fixes $e_4$. So $J$ is the group of these matrices $j$,
which is called the \emph{stabilizer} of $e_4$.

The set $\Sigma$ consists of the primes at which the solution has to
be corrected, that is, the primes outside $S$ at which $z_0$ or $g_0$
has a denominator. We call them its \emph{bad primes}, and they are
finite in number. For a bad prime $v$, the open set $\mathcal U_v$
consists of the corrections that remove the denominator at $v$,
\begin{align*}
 \text{(i)}\quad&\mathcal U_v=\{\,j\in J(K^+_v):\ jz_0\text{ has entries in }\OO_v\,\},\\
 \text{(ii)}\quad&\mathcal U_v=\{\,j\in J(K^+_v):\ g_0j\text{ has entries in }\OO_v\,\}.
\end{align*}
These sets are open, because integrality survives small changes.

The element $j$ that the theorem provides is then a single correction
over $K$ that works at every prime at once. The condition
$j\in\mathcal U_v$ says that it removes the denominator at each bad
prime. The condition $jL_v=L_v$ says that it is integral at all the
other primes outside $S$, so that it creates no denominator there. The
corrected solution therefore has entries in $R$. In~(i) it is the unit
vector $z=jz_0$ in $W$. In~(ii) it is the matrix $V=g_0j$, and
$Ve_4=z$ holds exactly, because $j$ fixes $e_4$.

So strong approximation gives the vector and the matrix, once the
following three things are proved for each of them.
\begin{itemize}
\item \emph{A solution over the field $K$.} We assumed one above. It
is not a hypothesis of the theorem, which only supplies the
correction, so it has to be found separately. In~(i) it is the unit
vector $z_0$ in $W$ (Lemma~\ref{ar:lem:hermitian-field}). In~(ii) it
is the matrix $g_0\in\SU_4(K)$ with last column $z$, which Witt's
extension theorem, recalled below, provides.
\item \emph{Strong approximation for the group of corrections.} The
group $J$ must satisfy hypotheses~(a) and~(b) of the theorem. What has
to be proved is that it is noncompact at a place dividing $M$
(Lemma~\ref{ar:lem:hermitian-field}).
\item \emph{A local solution at each prime outside $S$.} The theorem
asks that each set $\mathcal U_v$ be nonempty. For this we need a
solution of the same problem at the prime $v$ alone, that is, over
$E_v$ and with entries in $\OO_v$
(Lemma~\ref{ar:lem:local-hermitian}). In~(ii), a local solution $g_v$ gives the
element $g_0^{-1}g_v$ of $\mathcal U_v$. In~(i), a local solution is
an integral unit vector, and it must also have the form $g_vz_0$ with
$g_v\in J(K^+_v)$, which Witt's theorem gives at $v$ as well.
\end{itemize}

\subsection{Support reduction over \texorpdfstring{$R$}{R}}
\label{ar:sec:field-local}

We prove the three points of Section~\ref{ar:sec:support-plan} in
turn.

\paragraph{Solutions over the field.}
The first point asks for the vector $z_0$ and the matrix $g_0$ over
$K$. We begin with the vector. The space $W$ has dimension
three, and a unit vector in it is not automatic, because a vector $w$ can
be rescaled to a unit vector only if $q(w)$ has the form $a\bar a$
with $a\in K$. The next lemma shows that such a vector exists, and
that the group $\SU(W)$ is noncompact
at every finite place, which the second point will use. We
state it for a subspace $W\subseteq K^m$ of any dimension at least
three, because Appendix~\ref{cyc:app:more-coordinates} uses larger
spaces. We write $W_v$ for the space $W$ with scalars extended to
$E_v$.

\Needspace{7\baselineskip}
\begin{lemma}[Unit vectors and noncompactness]\label{ar:lem:hermitian-field}
Let $W\subseteq K^m$ be a subspace of dimension $n\ge3$. Then $W$
contains a unit vector, and $\SU(W)(K^+_v)$ is noncompact at every
finite place $v$.
\end{lemma}
\begin{proof}
The form on $W$ is nondegenerate by positivity. Regard $W$ as a space
of dimension $2n\ge6$ over $K^+$ with the quadratic form $q$.

\emph{Unit vectors and noncompactness at a finite place.}
Both come from a single isotropic vector. Fix a
finite place $v$ at which $E_v$ is a field. Every quadratic form of
dimension at least five over $K^+_v$ is \emph{isotropic}, that is, it
vanishes on some nonzero vector
\cite[Theorem~5.31]{ar:SchulzePillot}. So
$W_v$ has a nonzero vector $e$ with $q(e)=0$.
Choose $f$ with $h(e,f)=1$ and replace $f$ by $f-\tfrac12q(f)e$ to make
$q(f)=0$. Now $e,f$ span a \emph{hyperbolic plane}, meaning that
$q(e)=q(f)=0$ and $h(e,f)=1$, and it contains the unit
vector $e+\tfrac12f$. The maps that multiply $e$ by $t$ and $f$ by $t^{-1}$, for
$t\in(K^+_v)^\times$, and fix the orthogonal complement of the plane
form an unbounded subgroup of $\SU(W)(K^+_v)$. So this group is
noncompact. At a split place the
form pairs two dual spaces. It again takes the value one, and
$\SU(W)(K^+_v)\simeq\SL_n(K^+_v)$ is noncompact.

\emph{A unit vector over the field.}
We now pass from these local unit vectors to one over $K$.
At every real place $q$ is positive definite and takes the value one. So
the quadratic form $q(w)-t^2$, in the variables $w\in W$ and
$t\in K^+$, has a nontrivial zero over every
completion of $K^+$. By the Hasse--Minkowski theorem it has one over
$K^+$ \cite[Theorem~6.1]{ar:SchulzePillot}. Positivity forces
$t\ne0$, and $w/t$ is the required unit vector.
\end{proof}

The lemma gives the unit vector over the field. The matrix over the
field comes from Witt's extension theorem in its special-unitary
version. It says that in a nondegenerate Hermitian space of dimension
at least two, any vector can be moved to any other vector of the same
nonzero norm by a special unitary map. This holds over $K$ and over
every $E_v$, including split $E_v$
\cite[(1.5)]{ar:ShimuraHermitian}. So some matrix $g_0\in\SU_4(K)$ sends the basis vector $e_4$ to the
unit vector $z$, and it has $z$ as its last column. This is the matrix
over the field needed in~(ii). Together with the lemma, it gives the
solutions over $K$ both for the vector and for the matrix, and the
first point is settled.

\paragraph{Strong approximation for the groups of corrections.}
The second point is that the group of corrections $J$ satisfies
hypotheses~(a) and~(b) of strong approximation
(Theorem~\ref{ar:thm:strong}). In~(i) nothing
is left to prove. The group $J=\SU(W)$ is a special unitary group, so
it satisfies~(a), and by Lemma~\ref{ar:lem:hermitian-field} it is
noncompact at every finite place, in particular at a place dividing
$M$, which is~(b).

In~(ii), $J$ is the stabilizer of $e_4$, and we show that it is again
a special unitary group, so that the same lemma applies. A special
unitary matrix that fixes $e_4$ preserves the orthogonal complement
$C$ of $e_4$, which is spanned by the other three basis vectors, and
restriction to $C$ gives an isomorphism of groups over $K^+$,
\[
 \Stab_{\SU_4}(e_4)\simeq\SU(C).
\]
Since $\dim C=3$, the group $\SU(C)$ satisfies hypothesis~(a), and it
is noncompact at every finite place by
Lemma~\ref{ar:lem:hermitian-field}. So the
stabilizer has strong approximation away from $S$, as $\SU(W)$ does,
and the second point is settled.

\paragraph[Solutions at the primes outside S.]{Solutions at the primes outside $S$.}
The third point is that each set $\mathcal U_v$ is nonempty, for
which we need a local solution at every prime outside $S$. Local
solutions are found by working modulo a prime and lifting.
Let $v$ be a finite place. A \emph{uniformizer} is a generator $\pi$
of the maximal ideal of $\OO^+_v$, and $\F_v=\OO^+_v/\pi\OO^+_v$ is
the residue field, a finite field. For $K^+=\Q$ these are $\ell$ and
$\F_\ell$, so $\pi$ plays the role of the prime number. When the prime
number below $v$ does not divide $M$, one can in fact take $\pi$ to be
that prime number. An element of $\OO^+_v$ is invertible in $\OO^+_v$
exactly when its residue in $\F_v$ is nonzero, and such elements are
called \emph{units}. Many questions over $\OO^+_v$ are answered by
solving them over the finite field $\F_v$ and then improving the
solution modulo $\pi^2$, $\pi^3$ and so on. For example,
$2^2\equiv-1$ modulo $5$, then $7^2\equiv-1$ modulo $25$, then
$57^2\equiv-1$ modulo $125$. Since this can be continued indefinitely,
we can see that $\Z_5$ contains a square root of $-1$. This process is
called (Hensel) lifting.

This is also where we use that every prime divisor of $d$ divides $M$.
A prime
of $K^+$ is \emph{ramified} in $K$ if it is the square of a prime
there, and this only happens above primes dividing
$d$~\cite[Chapter~2]{ar:Washington}. The
ramified primes then all lie in $S$. At every remaining prime, $E_v$
is either split or an \emph{unramified} quadratic field. In the
unramified case, $\pi$ is also a uniformizer of $\OO_v$, whose residue
field is a quadratic extension of $\F_v$. Part~(i) of the next lemma
is stated in $m$ coordinates for use in
Appendix~\ref{cyc:app:more-coordinates}, and here $m=4$.

\begin{lemma}[Local Hermitian solutions]\label{ar:lem:local-hermitian}
Let $v$ be a finite place outside $S$.
\begin{enumerate}[label=\textup{(\roman*)}]
\item Every $E_v$-subspace of $E_v^m$ of dimension greater than $m/2$
contains a unit vector in $\OO_v^m$. If $E_v$ is split, the
dimension is taken in each of its two factors.
\item Every unit vector in $\OO_v^4$ is the last column of a matrix
in $\SU_4(\OO_v)$.
\end{enumerate}
\end{lemma}
\begin{proof}
As explained above, $E_v$ is split or unramified. Let $\pi$ be a
uniformizer of $\OO^+_v$.

\emph{The unramified case.}
Both parts ask for unit
vectors. To rescale a vector to norm one, we must divide it by an
element whose norm is the norm of the vector. So we first check that
the norm maps $\OO_v^\times$ onto
$(\OO^+_v)^\times$~\cite[Proposition~1.2]{ar:PR}. Indeed, it is onto
on the residue fields, and a lift can be corrected modulo successive
powers of $\pi$, using that the trace is onto on the residue fields
and that
\[
 N(1+\pi^jb)\equiv1+\pi^j(b+\bar b)\pmod{\pi^{j+1}},\qquad j\ge1.
\]
The element of given norm can thus be chosen with any residue of the
correct residue norm, which the proof of perfection
(Proposition~\ref{ar:prop:perfection}) uses.

Both parts also use the following fact about the reduction of
$\OO_v^m$ modulo $\pi$. A subspace of this reduction on which the form
does not vanish identically contains a vector of nonzero norm.
Otherwise, expanding $q(u+cw)=0$ for all scalars $c$ in the residue
field of $\OO_v$ would give $\operatorname{Tr}(c\,h(u,w))=0$ for all $c$, hence
$h(u,w)=0$ for all $u,w$ in the subspace.

For~(i), let $W$ be the subspace and put $D=W\cap\OO_v^m$. The quotient
$\OO_v^m/D$ is torsion-free, hence free over the valuation ring
$\OO_v$. So $D$ is a direct summand, and its reduction has dimension
$\dim W>m/2$. A subspace of this dimension cannot lie in its own
perpendicular. It therefore contains a vector of nonzero norm, which
lifts and scales to a unit vector.

For~(ii), we extend the given unit vector to an orthonormal basis one
vector at a time. The vectors chosen so far split off an orthogonal
complement with invertible Gram matrix. If the complement is nonzero,
the form does not vanish identically on its reduction modulo $\pi$,
because the Gram matrix is invertible, so this reduction contains a
vector of nonzero norm. Lift such a vector, scale it to norm one, and
add it to the list. Repeating gives an orthonormal basis. Arrange it
as the columns of a matrix, with the given vector in the last
position. The determinant has norm one, so scaling one of the new
vectors by the inverse of the determinant gives a matrix in
$\SU_4(\OO_v)$.

\emph{The split case.}
At a split prime, $\OO_v=\OO^+_v\times\OO^+_v$ and the form pairs
two copies of $(\OO^+_v)^m$ by the dot product, as
in~\eqref{ar:eq:split-form}. For~(i), the two factors of the subspace
meet $(\OO^+_v)^m$ in submodules that reduce to subspaces of dimension
greater than $m/2$, which cannot annihilate one another. Lift a pair
with nonzero pairing and scale one member so that the pairing is one.
For~(ii), a unit vector is a pair $(w_1,w_2)$ of vectors in these
copies with $w_2^{\mathsf T}w_1=1$. Complete $w_1$ to a basis using a
basis of the kernel of $w_2^{\mathsf T}$, with $w_1$ in the last
position, take the dual basis on the other side, and correct the
determinant.
\end{proof}

The lemma settles the third point. Let $v$ be a finite place outside
$S$. In~(i), the space $W_v$ has
dimension three, which is greater than $4/2$, so it contains a unit
vector with entries in $\OO_v$. By Witt's theorem in $W_v$, this
vector is $g_vz_0$ for some $g_v\in J(K^+_v)$, and $g_v$ lies in
$\mathcal U_v$. In~(ii), the lemma gives a matrix
$g_v\in\SU_4(\OO_v)$ with last column $z$, and $g_0^{-1}g_v$ lies in
$\mathcal U_v$.

\paragraph{Support reduction.}
With the three points proved, strong approximation gives the vector
and the matrix, and support reduction follows.

\begin{proposition}[Cyclotomic support reduction]
\label{ar:prop:cyclotomic-support}
Let $d\ge5$ and $M\ge1$ be integers such that every prime divisor of
$d$ divides $M$, and put $R=\Z[\zeta_d,1/M]$. Every nonzero
$x\in R^4$ can be sent to a vector with last coordinate zero by an element
of $\SU_4(R)$. Consequently, multilevel copies of $\SU_4(R)$
generate $\SU_m(R)$ for every $m\ge4$.
\end{proposition}
\begin{proof}
Let $x$ be a nonzero vector in $R^4$. By
Section~\ref{ar:sec:support-plan} and the three points, there are a
unit vector $z\in R^4$ perpendicular to $x$ and a matrix
$V\in\SU_4(R)$ with last column $z$.
Put $U=V^{-1}$. Then $Uz=e_4$ and
$e_4^\dagger Ux=z^\dagger x=0$.

Taking $d=M=p$ proves Lemma~\ref{ar:lem:hermitian-compression}.
The column argument of Proposition~\ref{ar:prop:coordinate-generation}
uses nothing else about the ring, so it gives the four-level
generators for every such $R$.
\end{proof}

\subsection{Support reduction over \texorpdfstring{$\Z[1/p]$}{Z[1/p]}}
\label{ar:sec:rational-proof}

We now prove Lemma~\ref{ar:lem:rational-arithmetic}, the analogue of
support reduction over $A=\Z[1/p]$ with $p\ge5$. It makes two claims.
Every positive $c\in A$ with $c\equiv1\pmod{4A}$ is the squared length
of a primitive vector in $A^3$, and any two primitive vectors in $A^4$
with the same positive odd squared length are related by an element of
$\SO_4(A)$. The second claim is proved as in
Section~\ref{ar:sec:support-plan}, over $\Q$ and with quaternions in
place of unitary matrices. Strong approximation
(Theorem~\ref{ar:thm:strong}) applies with
$\Q$ in place of $K^+$, and we use it with $S=\{\infty,p\}$, where
$\infty$ denotes the real place, and with the lattice $\mathcal L$ of
integer quaternions. The quaternion notation is that of
Section~\ref{ar:sec:rational}.

\begin{proof}[Proof of Lemma~\ref{ar:lem:rational-arithmetic}]
For the first claim we clear the powers of $p$ and use the classical
three-square theorem.
Choose $s\ge0$ so that $p^{2s}c$ is an integer. This integer is
congruent to $1$ modulo $4$, because $p^{2s}\equiv1\pmod 4$.
By the primitive three-square theorem, any positive integer
outside the classes $0,4,7$ modulo eight is a sum of three squares
with coprime coordinates~\cite[Theorem~30.1.3]{cyc:Voight}
(see also~\cite[Theorem~6.6 and \S6.9]{ar:ShimuraQuadratic}).
Divide those coordinates by $p^s$ to obtain the first claim.

For the second claim, regard the two vectors as quaternions
$x,y\in\mathcal L[1/p]$, that is, with coefficients in $A$, with
$N(x)=N(y)=c$. A pair $(a,b)$ of quaternions of norm one acts by
$z\mapsto azb^{-1}$, and this map is a rotation of the four
coordinates. We read the statement of strong approximation
(Theorem~\ref{ar:thm:strong}) as in
Section~\ref{ar:sec:support-plan}. The solution over the field is the
pair $g_0=(yx^{-1},1)$, which sends $x$ to $y$. The group of
corrections $J$ is the stabilizer of $x$, which is
$\{(xbx^{-1},b):N(b)=1\}$, a copy of the group $\SL_1(\HH)$ of
quaternions of norm one. Write $\mathcal L_\ell$ for the quaternions
with coefficients in $\Z_\ell$. The bad primes are the primes
$\ell\ne p$ at which $g_0$ does not preserve $\mathcal L_\ell$, and
for such a prime $\mathcal U_\ell$ consists of the corrections $u$ at
$\ell$ for which $g_0u$ preserves $\mathcal L_\ell$. The theorem then
gives a correction $u$ over $\Q$ that lies in each $\mathcal U_\ell$
and preserves $\mathcal L_\ell$ at every other prime $\ell\ne p$. So
$g_0u$ sends $x$ to $y$ and preserves $\mathcal L_\ell$ for every
$\ell\ne p$, which makes it a map in $\SO_4(A)$. The solution over the
field is explicit here, so two of the three points remain. They are
strong approximation for $J$, and a local solution at each bad prime.

\emph{Quaternions as matrices.}
Both points use the following identification.
At every odd prime $\ell$ we identify $\mathcal L_\ell$ with the
matrix ring $M_2(\Z_\ell)$, so that the norm becomes the determinant.
Counting squares modulo $\ell$ and
Hensel lifting give $\alpha,\beta\in\Z_\ell$ with
$\alpha^2+\beta^2=-1$. We can then send
\[
 i\longmapsto\begin{pmatrix}0&1\\-1&0\end{pmatrix},\qquad
 j\longmapsto\begin{pmatrix}\alpha&\beta\\\beta&-\alpha\end{pmatrix}.
\]
Written in the bases $1,i,j,ij$ of $\mathcal L_\ell$ and the four
matrix units of $M_2(\Z_\ell)$, this map has a $4\times4$ matrix of
determinant $4$, a unit,
so it is an isomorphism $\mathcal L_\ell\simeq M_2(\Z_\ell)$.
Under it, the maps $z\mapsto azb^{-1}$ with $a,b$ of norm one are the
row and column operations of determinant one.

\emph{Strong approximation for the group of corrections.}
The group $J\simeq\SL_1(\HH)$ satisfies hypothesis~(a), as noted after
the statement of strong approximation (Theorem~\ref{ar:thm:strong}). At the odd prime $p$ the identification
makes it $\SL_2(\Q_p)$, a noncompact group, which is hypothesis~(b).
So $J$ has strong approximation away from $\{\infty,p\}$.

\emph{Local solutions.}
At the prime two, $c$ is a unit,
so $yx^{-1}=y\bar x/c$ has coefficients in $\Z_2$ and $g_0$ already
preserves $\mathcal L_2$. So two is not a bad prime.
At an odd prime $\ell\ne p$, primitivity gives the matrix images of
$x,y$ a unit entry, so row and column operations of determinant one
take each to $\diag(1,c)$.
They therefore give a map $g_\ell$ from $x$ to $y$ that preserves
$\mathcal L_\ell$, and $g_0^{-1}g_\ell$ lies in $\mathcal U_\ell$.
Both points are settled, and the second claim follows.
\end{proof}

\subsection{Perfection of \texorpdfstring{$\SU_4(R)$}{SU4(R)}}
\label{ar:sec:perfect}

Commutator reduction writes each element
of $\SU_4(R)$ as a product of commutators, so it needs this
group to be perfect.
A group is perfect exactly when it has no nontrivial abelian
quotient. The sign of a permutation and the determinant of a unitary
matrix are abelian quotients of this kind, and the proposition below
says that $\SU_4(R)$ has none. The proof has three steps.
\begin{enumerate}
\item \emph{The congruence subgroup property.} Every finite quotient
of $\Gamma=\SU_4(R)$ is a quotient of its reduction modulo some
integer $\nu$. This is a deep theorem, and it depends on the group. It
fails for $\SL_2(\Z)$ and holds for $\SL_n(\Z)$ with $n\ge3$.
According to Serre's congruence subgroup conjecture, which is a
theorem in our case, the main condition concerns the rank of the group
at the places of $S$ \cite[\S9.5]{ar:PR}.
\item \emph{Local perfection.} The reduction modulo $\nu$ is a product,
over the primes dividing $\nu$, of finite images of the groups
$\SU_4(\OO_v)$, and each of these groups is perfect. This is a
computation with row operations.
\item \emph{Finite generation.} An abelian quotient that no finite
quotient detects is excluded because $\Gamma$ is finitely generated.
\end{enumerate}

\paragraph{The rank at a place.}
The \emph{rank} of a
unitary group at a place $v$ measures how far the group is from being
compact, and rank zero means compact. When $E_v$ is a field, it is
the largest dimension of a subspace on which the form vanishes
identically. At a split place the group is $\SL_m(K^+_v)$, whose rank
is $m-1$.

\begin{lemma}[Local ranks]\label{ar:lem:rank}
At a finite place $v$, the group $\SU_4$ has rank two if $E_v$ is a
field and rank three if $E_v$ is split.
\end{lemma}
\begin{proof}
Let $E_v$ be a field. We show that the standard form on $E_v^4$
is the sum of two hyperbolic planes. The proof of
Lemma~\ref{ar:lem:hermitian-field}, applied to $W=K^4$, gives one
hyperbolic plane. Split it off. The determinant of a Gram matrix
changes by a norm from $E_v$, that is, by a factor of the form
$c\bar c$, under a change of basis. The plane has
determinant $-1$ and $I_4$ has determinant $1$, so the
remaining binary form $\diag(a,b)$ has $-ab$ a norm from $E_v$. Then
$-b/a=(-ab)/a^2$ is a norm, and the binary form is isotropic as well.
So $I_4$ is the sum of two hyperbolic planes.
This applies also at places above two. A subspace on which the form
vanishes identically
lies in its orthogonal complement, so it has dimension at most two
here. The rank of $\SU_4$ is the largest such dimension, its Hermitian
Witt index, and hence is
two~\cite[Proposition~2.15(3)]{ar:PR}. At a split place the group is
$\SL_4(K^+_v)$, of rank three.
\end{proof}

\paragraph{Row operations as commutators.}
The computation in the second step is the following. Write $E_{ij}$
for the matrix with a one in position $(i,j)$ and zeros elsewhere.
For the $2\times2$ matrices $D=\diag(s,s^{-1})$ and $I+bE_{12}$,
\[
 [D,I+bE_{12}]=I+(s^2-1)bE_{12},
\]
and in the same way $[D^{-1},I+bE_{21}]=I+(s^2-1)bE_{21}$.
Over a field or a local ring, if $s$ and
$s^2-1$ are invertible, every row operation $I+bE_{12}$
or $I+bE_{21}$ is a commutator, and the group they generate, which is
$\SL_2$ by Gaussian elimination, is perfect. Such an $s$ exists in a field with
at least four elements. Over $\F_2$ and $\F_3$ there is none, and
$\SL_2$ of these fields is not perfect. This is the reason for the
hypothesis $d\ge5$.

\begin{proposition}[Arithmetic perfection]\label{ar:prop:perfection}
Let $d\ge5$ and $M\ge1$ be integers such that every prime divisor
of $d$ divides $M$. Then $\SU_4(\Z[\zeta_d,1/M])$ is perfect.
In particular, $\SU_4(R_p)$ is perfect.
\end{proposition}
\begin{proof}
Let $G$ be the special unitary group of the standard form $I_4$ on
$K^4$, regarded as a group over $K^+$ as in
Section~\ref{ar:sec:patching}, and put $\Gamma=\SU_4(R)$.
Thus $G(K^+)=\SU_4(K)$, and the $S$-arithmetic
group $\Gamma$ consists of its elements that are
integral outside $S$.

\emph{Step 1. Finite quotients come from congruences.}
By the congruence subgroup theorems, every finite-index subgroup of
$\Gamma$ contains
\[
 \Gamma(\nu)=\{U\in\Gamma:U\equiv I_4\pmod{\nu R}\}
\]
for some positive integer $\nu$ prime to $M$. Thus every finite
quotient is detected by reducing the matrix entries modulo an
integer.

The rest of this step checks the hypotheses of these theorems.
The failure of the congruence property is measured by a group called
the \emph{congruence kernel}. It is trivial exactly when every
finite-index subgroup of $\Gamma$ contains some $\Gamma(\nu)$. The cited
theorems show that it is trivial in three stages. It is first shown
to be central in a completion of $\Gamma$. It is then finite, with
character group a second group called the metaplectic kernel. Finally
the metaplectic kernel vanishes. We will not need the definitions of
these two groups.

The main hypothesis concerns the rank of $G$ at the places in $S$.
The ranks of $G$ at the real places are zero, because $G$ is compact
there. Choose a finite place
$v_0\in S$. Lemma~\ref{ar:lem:rank} gives local rank
at least two there. Thus the sum of the ranks over $S$,
called the $S$-rank, is at least two.
The form $I_4$ is \emph{anisotropic} over the field $K^+$, that is,
not isotropic, by positivity at a
real place, although it is isotropic at the place $v_0$.
It has dimension four over $K$, a quadratic extension of $K^+$. Under these
conditions Tomanov's Theorem~(a) says that the congruence kernel is
central \cite[p.~139 and \S5]{ar:Tomanov}, as does~\cite[Theorem~9.23]{ar:PR}.
For these ordinary Hermitian groups of dimension at least four,
the cokernel condition in \cite[Theorem~9.15]{ar:PR} holds
\cite[p.~558]{ar:PR}. The congruence kernel is therefore finite and
its character group is the metaplectic kernel. The latter vanishes
because $G$ has positive rank at the finite place $v_0\in S$
\cite[Main Theorem, p.~92]{ar:Metaplectic}.
Hence the congruence kernel is trivial, giving the stated congruence
subgroup property~\cite[Proposition~9.10]{ar:PR}.
Integer levels suffice because every nonzero ideal contains a
nonzero integer and the prime divisors of $M$ are units in $R$.

\emph{Step 2. The integral local groups are perfect.}
Reduction modulo an integer sees one prime at a time, so we next
study the group at a single prime.
Fix a finite place $v\notin S$ and put
$\Gamma_v=\SU_4(\OO_v)$. Choose a uniformizer $\pi$ of
$\OO^+_v$.
The quadratic algebra $E_v$ is split or unramified, since all primes
dividing $d$ have been inverted.

We will need $\F_v$ to have at least four elements, and this is
where $d\ge5$ enters.
The reduction of $\zeta_d$ has order $d$, because the residue
characteristic, that is, the prime number below $v$, does not divide
$d$. It belongs to
the multiplicative group of $\F_v$ in the split case,
and to the norm-one subgroup of the quadratic extension of $\F_v$
otherwise. These groups have $|\F_v|-1$ and $|\F_v|+1$ elements,
so $d$ divides $|\F_v|-1$ or $|\F_v|+1$, respectively. Since
$d\ge5$, we have $|\F_v|\ge4$. Choose $s\in\OO^+_v$ such that
$s$ and $s^2-1$ are units. This is possible because some element of
$\F_v$ differs from $0$ and $\pm1$.

We show that $\SL_2(\OO^+_v)$ is perfect and that copies of it,
each acting on two coordinates, generate $\Gamma_v$. This is
enough, because a group generated by perfect subgroups is perfect.
The matrices
$I+bE_{12}$ and $I+bE_{21}$ with $b\in\OO^+_v$ generate
$\SL_2(\OO^+_v)$ by
elimination. Indeed, a unit in the first column can be made equal to
$1$ and moved to the top left corner, and then its row and column can
be cleared. Each of these matrices is a commutator, by the
computation before the proposition with $D=\diag(s,s^{-1})$, and
similarly for $E_{21}$. So $\SL_2(\OO^+_v)$ is perfect.
In the split case, $\Gamma_v\simeq\SL_4(\OO^+_v)$. The
matrices $I+bE_{ij}$ with $i\ne j$
generate this group by elimination over the local ring $\OO^+_v$.
Each of them lies in a copy of $\SL_2(\OO^+_v)$ on two
coordinates, so $\Gamma_v$ is perfect.

\emph{Step 2, the unramified case.}
Suppose now that $E_v$ is an unramified quadratic field. This is the
most technical part of the proof, and its conclusion is again that
$\Gamma_v$ is generated by copies of $\SL_2(\OO^+_v)$ acting on
two coordinates. The difficulty is that $\Gamma_v$ is now a
unitary group over $\OO_v$ and not a group of the form $\SL_4$. We
first show that its two-coordinate subgroups $\SU_2(\OO_v)$ are
copies of $\SL_2(\OO^+_v)$, and we then carry out a unitary version
of Gaussian elimination with them.

To see that $\SU_2(\OO_v)$ is a copy of $\SL_2(\OO^+_v)$, we choose a
basis of $\OO_v^2$ in
which the Gram matrix of the Hermitian form is a unit multiple of the
alternating matrix
$\Omega=\left(\begin{smallmatrix}0&1\\-1&0\end{smallmatrix}\right)$.
Choose $t\in\OO_v$ with $N(t)=-1$ and
$\lambda\in\OO_v$ with $\lambda+\bar\lambda=1$. Such $t$ exists because
the norm is onto the units, and such $\lambda$ exists
because the trace $\OO_v\to\OO^+_v$ is onto. To see this, lift an
element of nonzero residue trace and divide by its trace, which is a
unit. For the standard Hermitian form on $\OO_v^2$, the vectors
\[
 u=(1,t),\qquad w=(1,0)-\lambda u
\]
have zero norm, pairing one, and basis determinant $-t$.
Choose $\beta\in\OO_v$ whose residue is not fixed by conjugation, so that
$\delta=\beta-\bar\beta$ is a unit with $\bar\delta=-\delta$. In the basis
$u,\delta w$ the Gram matrix is $\delta\Omega$.
Every $2\times2$ matrix $g$ of determinant one satisfies
$g^{\mathsf T}\Omega g=\Omega$. In this basis, such a $g$ preserves the
Hermitian form when $\bar g^{\mathsf T}(\delta\Omega)g=\delta\Omega$,
and
\[
 \bar g^{\mathsf T}\Omega g=\Omega=g^{\mathsf T}\Omega g
 \quad\Longleftrightarrow\quad\bar g=g,
\]
because $\Omega g$ is invertible. Thus $\SU_2(\OO_v)$ is
$\SL_2(\OO^+_v)$ in this basis. It contains the map $D$ that
multiplies $u$ by $s$ and $\delta w$ by $s^{-1}$.

We now reduce the first column of a matrix in $\Gamma_v$ to the
first basis vector with these groups, as in Gaussian elimination.
The basic step replaces two entries of the column by a single one.
If two entries $a,b$ have $N(a)+N(b)$ a unit, choose $c$
with $N(c)=N(a)+N(b)$. The inverse of the special unitary matrix
\[
 \begin{pmatrix}a/c&-\bar b/\bar c\\ b/c&\bar a/\bar c\end{pmatrix}
\]
sends $(a,b)$ to $(c,0)$. The norms of the entries of the column sum
to one, so some entry is a unit. Apply this step to every nonunit
entry together with a unit entry. Then apply it to nonzero entries in
pairs, as long as some pair has norms with a unit sum.

Suppose that at least two nonzero entries remain and no pair has
norms with a unit sum. The remaining entries are units and their
norms sum to one, so there cannot be exactly two of them. Hence at
least three remain. Their
residue norms $n_i\ne0$ satisfy $n_i+n_j=0$ for all $i\ne j$. With
three of them this gives
$2n_1=(n_1+n_2)+(n_1+n_3)-(n_2+n_3)=0$, which forces residue
characteristic two, and then all $n_i$ are equal. Since the $n_i$ sum to
one, their number is odd,
hence three. Call these entries $a_1,a_2,a_3$. The residues of
$a_1,a_2$ form a
vector of norm zero. By the norm lifting in the proof of
Lemma~\ref{ar:lem:local-hermitian}, we may take $t\equiv a_2/a_1$
in the construction above. Then $(a_1,a_2)\equiv a_1u$ modulo $\pi$,
so the map $D$ multiplies the residues of $a_1,a_2$ by $s$.
The first entry now has residue norm $s^2n_1$, and
$s^2n_1+n_3=(s^2-1)n_1\ne0$. So the step applies to the first and
third entries, and
the two entries that are left have norms summing to one.

In all cases one entry $c$ remains, with $N(c)=1$. A swap of two
coordinates with one sign changed moves it to the first position.
With $c$ now denoting the entry in that position, $\diag(\bar c,c)$
on two coordinates makes it $1$. The rest of the first row is then
zero, because the
matrix is unitary. Repeat on the remaining $3\times3$ and $2\times2$
blocks. The determinant fixes the last entry. This writes every matrix
in $\Gamma_v$ as a product of elements of the perfect groups
$\SU_2(\OO_v)$ on pairs of coordinates.
Hence $\Gamma_v$ is perfect, also in residue
characteristic two.

\emph{Step 2, conclusion. Every finite quotient is perfect.}
We now return to $\Gamma$. We show that its reduction modulo an
integer is a product of finite images of the local groups.
For $r\ge1$, let $P_v(r)$ be the image of $\Gamma_v$ under reduction
modulo $\pi^r\OO_v$, where $\pi$ is a uniformizer at $v$. This finite
group is perfect as an
image of $\Gamma_v$. For an integer $\nu$ prime to $M$, put
$e_v=\operatorname{ord}_v(\nu)$. Reduction modulo $\nu R$ gives
\[
 \Gamma/\Gamma(\nu)\simeq\prod_{v\mid\nu}P_v(e_v).
\]
Indeed, the Chinese remainder theorem places the reduction of $\Gamma$
in this product, and the kernel is $\Gamma(\nu)$.
Strong approximation (Theorem~\ref{ar:thm:strong}) makes this map
onto. We apply it to $J=G$, with $\Sigma$ the set of places
dividing $\nu$. For each of them, $\mathcal U_v$ is the set of
elements of $\Gamma_v$ with a prescribed image in $P_v(e_v)$, which is
open and nonempty. The theorem gives an element of $G(K^+)$ that lies
in every $\mathcal U_v$ and is integral at every other finite place
outside $S$, that is, an element of $\Gamma$ with the prescribed
images. It applies because $G$ satisfies hypothesis~(a), and
$G(K^+_{v_0})$ is noncompact by Lemma~\ref{ar:lem:hermitian-field}. So
$\Gamma/\Gamma(\nu)$ is a product of perfect groups.
Every finite quotient of $\Gamma$ factors through one of these
groups by the congruence theorem above, and is therefore perfect.

\emph{Step 3. There is no abelian quotient.}
The previous step still allows an abelian quotient that has no
nontrivial finite quotient, such as $\Q$. Finite generation excludes
this.
The group $\Gamma$ is finitely generated
\cite[Theorem~5.11]{ar:PR}. A nontrivial finitely generated abelian
group has a nontrivial finite quotient. Since every finite quotient
of $\Gamma$ is perfect, its abelianization is trivial.
\end{proof}

\Needspace{18\baselineskip}
\section{Cyclotomic towers}\label{sec:cyclotomic-towers}

We now allow phase gates of successively higher order, keeping the
number of wires fixed. On qubits, this means replacing the usual
$T=\diag(1,\zeta_8)$ by $\diag(1,\zeta_{16})$,
$\diag(1,\zeta_{32})$, and so on. The corresponding rings of matrix
entries form the tower
\[
 R_8\subset R_{16}\subset R_{32}\subset\cdots,
 \qquad R_{p^k}=\Z[\zeta_{p^k},1/p].
\]
We show that on two or more wires of any prime dimension, the
determinant condition of Theorem~\ref{cyc:thm:arithmetic} is the only
restriction on a unitary over each ring in the tower, and that one
clean ancilla then suffices for any number of wires.

The idea is to climb the tower one ring at a time, using the circuits
we already have over the preceding ring. As in the base case, it
suffices at each step to build a matrix $W_U=U\oplus I_4\oplus G_U$
for every four-level gate $U$ over the new ring, where the block
$G_U$ is ours to choose
(Corollary~\ref{ar:cor:commutator-criterion}). To build $W_U$ we use
the standard catalytic embedding of
Amy et al.~\cite[Section~3]{qt:AmyCyclotomic} and
Glaudell et al.~\cite[Section~5]{ar:Glaudell}, which trades a matrix
over one ring for a larger matrix over the preceding ring. Applied to
an entire register, this would cost an additional wire. Since we only
apply it to the $4\times4$ unitary $U$, it needs just $4p$ levels and
fits inside the register. The embedding also produces the Galois
conjugates of $U$ as by-products, which we simply absorb into $G_U$.

\subsection{Gate sets}\label{cyc:sec:results}

In this section $p$ may be any prime, and $\zeta_m=e^{2\pi i/m}$.
The new single-wire gate is
\[
 T_{p,k}=\diag(1,\zeta_{p^k},\ldots,\zeta_{p^k}^{p-1}).
\]
The exponents $0,\ldots,p-1$ are ordinary integers. The circuits on
$n$ wires form the group $\langle C_{p,n},T_{p,k}\rangle$.
For qubits, $C_{2,n}$ is generated by the usual gates
\[
 H_2=\frac1{\sqrt2}\begin{pmatrix}1&1\\1&-1\end{pmatrix},
 \qquad S_2=\diag(1,i),\qquad \mathrm{CX},
\]
on the chosen wires. For odd primes, use the Clifford conventions
of Section~\ref{sec:conventions}, including the scalar phases
$\mu_{2p}$, now also allowing $p=3$. In particular,
\[
 S_3=\diag(1,1,\zeta_3),\qquad
 H_3=\frac1{\zeta_3-\zeta_3^2}
 \begin{pmatrix}1&1&1\\1&\zeta_3&\zeta_3^2\\1&\zeta_3^2&\zeta_3\end{pmatrix}.
\]
We write $H_p$ for the Hadamard gate in dimension $p$, so that
$H_p=H$ for $p\ge5$.
The gate $T_{2,3}$ is the usual qubit $T$. On qutrits, $T_{3,2}$
gives the usual Clifford+$T$ gate set since $T=T_{3,2}S_3^{-1}$
in the convention of~\cite{cyc:YvW}.

\subsection{The induction and its starting cases}\label{cyc:sec:bases}

Fix a prime $p$ and a register of $n\ge2$ wires. Most of the work is
to show that the circuits contain every determinant-one unitary over
each ring of the tower, namely
\begin{equation}\label{cyc:eq:special}
 \SU_{p^n}(R_{p^k})\subseteq\langle C_{p,n},T_{p,k}\rangle .
\end{equation}
The determinants of the gates then give
Theorem~\ref{cyc:thm:arithmetic}.

We prove~\eqref{cyc:eq:special} by induction on $k$, with $p$ and $n$
fixed. A circuit over Clifford+$T_{p,k-1}$ is also a circuit over
Clifford+$T_{p,k}$, because $T_{p,k}^p=T_{p,k-1}$. So at step $k$ we
may use every determinant-one unitary over $R_{p^{k-1}}$, together
with the new gate $T_{p,k}$. Section~\ref{cyc:sec:step} builds the
matrices $W_U$ over $R_{p^k}$ from these.

The induction starts as follows.
\begin{itemize}
\item \emph{Qubits, $n\ge4$.} Giles and Selinger's
extension~\cite[Corollary~2]{ar:GilesSelinger}
of the one-qubit characterization~\cite{KMM} gives
$\langle C_{2,n},T_{2,3}\rangle=\SU_{2^n}(R_8)$.
Their scalar generator is available in our gate convention since
$XT_{2,3}XT_{2,3}=\zeta_8I_2$, with $X=H_2S_2^2H_2$.
\item \emph{Primes $p\ge5$.}
By~\eqref{eq:arithmetic}, $\langle C_{p,n},T_{p,2}\rangle$ contains $\SU_{p^n}(R_p)$.
So the first step of the induction goes from $R_p$ to $R_{p^2}$ with
the same gate $T_{p,2}$.
\item \emph{Qutrits, $n\ge3$.} The starting case is
$\SU_{3^n}(R_9)\subseteq\langle C_{3,n},T_{3,2}\rangle$. We prove it on
two qutrits in Appendix~\ref{cyc:sec:two-qutrits} and carry it to more
wires in Appendix~\ref{cyc:sec:lift}.
\end{itemize}

The inductive step needs $4p+4$ of the $p^n$ levels, namely $4p$ for
the embedding and four for the block $I_4$. Two qudits already have room for all
$4p+4$ levels when $p\ge5$, and so do four or more qubits and three or
more qutrits. Three registers have too few levels, namely two qubits,
three qubits and two qutrits. Appendix~\ref{cyc:sec:two-wires} treats
them separately.

\subsection{The inductive step}\label{cyc:sec:step}

We first say what we want to build, and then build it.

\paragraph{The target.}
Let $B=R_{p^k}$ be the new ring. Recall that a level is a
computational basis state of the register. By the commutator
reduction in the form of Corollary~\ref{ar:cor:commutator-criterion},
the circuits contain $\SU_{p^n}(B)$ as soon as they contain the even
permutations and, for every $U\in\SU_4(B)$, one matrix
\[
 W_U=U\oplus I_4\oplus G_U
\]
on fixed levels (Figure~\ref{fig:isolation}). Here $\oplus$ denotes a
block-diagonal sum, and $G_U$ may be any unitary block. So the
matrices $W_U$ are our only targets.

\paragraph{The catalytic embedding.}
The new root $\xi=\zeta_{p^k}$ satisfies
$\xi^p=\zeta_{p^{k-1}}$, and the embedding replaces it by a
$p\times p$ matrix over the preceding ring with the same relation.
This moves the entries of $U$ into the preceding ring, at the cost of
replacing four levels by $4p$ levels. The proof of the next lemma
does this and then recovers $W_U$ from the larger matrix.

\begin{lemma}[Tower step]\label{cyc:lem:step}
Let $N=p^n\ge4p+4$, with $k\ge4$ if $p=2$ and $k\ge2$
if $p$ is odd. Suppose $\Gamma\le\U_N(R_{p^k})$ contains
$\SU_N(R_{p^{k-1}})$ and the gates $H_p$ and $T_{p,k}$ on
the first wire. Then $\SU_N(R_{p^k})\subseteq\Gamma$.
\end{lemma}
\begin{proof}
\emph{Encoding over the preceding ring.}
We first rewrite $U$ over the preceding ring.
Put $\xi=\zeta_{p^k}$, $\eta=\xi^p$ and $\omega=\zeta_p$, so that
$\eta=\zeta_{p^{k-1}}$ lies in $R_{p^{k-1}}$. The powers
$1,\xi,\ldots,\xi^{p-1}$ form a basis of $R_{p^k}$ over
$R_{p^{k-1}}$. So every
$U\in\SU_4(R_{p^k})$ has a unique expression
\[
 U=\sum_{j=0}^{p-1}\xi^j A_j,
 \qquad A_j\in M_4(R_{p^{k-1}}).
\]
The only part of this expression outside the preceding ring is $\xi$
itself. We replace it by a matrix over the preceding ring that
satisfies the same equation $\xi^p=\eta$.
Let $\Lambda$ be the $p\times p$ matrix defined by
\[
 \Lambda(v_0,\ldots,v_{p-1})^{\mathsf T}
 =(v_1,\ldots,v_{p-1},\eta v_0)^{\mathsf T},
 \qquad \Lambda^p=\eta I_p,
\]
and replace each power of $\xi$ by the corresponding power of
$\Lambda$ to obtain
\[
 \Phi(U)=\sum_{j=0}^{p-1}\Lambda^j\otimes A_j.
\]
This is a $4p\times4p$ matrix over the preceding ring.
For qubits this gives
\[
 U=A_0+\xi A_1,
 \qquad \Lambda=\begin{pmatrix}0&1\\\xi^2&0\end{pmatrix},
 \qquad \Phi(U)=\begin{pmatrix}A_0&A_1\\\xi^2A_1&A_0\end{pmatrix}.
\]
This is the two-dimensional catalytic embedding of~\cite[Section~3]{qt:AmyCyclotomic},
with the tensor factors ordered to put the encoding wire first.
The three-dimensional version is used in~\cite[Section~5]{ar:Glaudell}.

\emph{Recovering the conjugate blocks.}
Next we recover $U$ from $\Phi(U)$ by diagonalizing $\Lambda$. Since
$\Lambda^p=\eta I_p$, the eigenvalues of $\Lambda$ are the $p$th roots
of $\eta$, namely $\xi\omega^a$ for $a=0,\ldots,p-1$. On an
eigenvector of $\Lambda$ with eigenvalue $\xi\omega^a$, the matrix
$\Phi(U)$ acts as
\[
 \sigma_a(U)=\sum_{j=0}^{p-1}(\xi\omega^a)^jA_j,
\]
which is $U$ with $\xi$ replaced by $\xi\omega^a$. In particular
$\sigma_0(U)=U$.
The change of basis that diagonalizes $\Lambda$ is the one-wire
circuit $Q=T_{p,k}H_p$.
Its column with label $a$ is proportional to
\[
 (1,\xi\omega^a,\ldots,(\xi\omega^a)^{p-1})^{\mathsf T},
\]
an eigenvector of $\Lambda$ with eigenvalue $\xi\omega^a$.
Consequently,
\begin{equation}\label{cyc:eq:diagonalise}
 (Q^\dagger\otimes I_4)\Phi(U)(Q\otimes I_4)
 =\bigoplus_{a=0}^{p-1}\sigma_a(U).
\end{equation}
Each $\sigma_a$ is the automorphism of $\Q(\xi)$ that fixes the
preceding cyclotomic field and sends $\xi$ to $\xi\omega^a$, applied
to every entry. So the blocks are the Galois conjugates of $U$ in this
extension. These automorphisms commute with complex
conjugation, so each block remains unitary with determinant one.
Since $Q$ is unitary, this also proves
$\Phi(U)\in\SU_{4p}(R_{p^{k-1}})$.

\emph{Using levels of the existing register.}
Finally we place $\Phi(U)$ inside the register, in such a way that
the basis change $Q$ becomes a gate on the first wire.
Label basis states $\ket{a,b}$, where $a=0,\ldots,p-1$ is the state of
the first wire and $b$ is the state of the remaining wires. The matrix
$\Phi(U)=\sum_j\Lambda^j\otimes A_j$ acts on a space of dimension $p$
tensored with a space of dimension four. We take the first wire for
the space of dimension $p$, and four states $b_1,\ldots,b_4$ of the
remaining wires for the space of dimension four. Any four states will
do. Let $C_U$ be the matrix that acts as $\Phi(U)$ on the $4p$ levels $\ket{a,b_i}$ and as
the identity on all other levels. This block contains every state of
the first wire, so a gate on the first wire maps it to itself. The
full-register matrix $C_U$ belongs to $\SU_N(R_{p^{k-1}})$, so it lies
in $\Gamma$ by hypothesis.

Now apply $Q$ on the first wire, writing $\widehat Q=Q\otimes I_{N/p}$.
On the $4p$ chosen levels $\widehat Q$ acts as $Q\otimes I_4$, which
is the basis change of~\eqref{cyc:eq:diagonalise}. So
$\widehat Q^\dagger C_U\widehat Q$, which lies in $\Gamma$, has the
blocks of~\eqref{cyc:eq:diagonalise} on these levels, with $U$ on the
four levels $\ket{0,b_i}$. For any other state $b$ of the remaining
wires, $C_U$ is the identity on the $p$ levels $\ket{a,b}$, and
conjugating the identity by $Q$ gives the identity. So every level
outside the chosen $4p$ stays fixed.
There are at least four such levels because $N-4p\ge4$.
Choose four of them once and for all. Ordering the levels as the
four that carry $U$, these four fixed levels, and the remainder gives
\[
 W_U=U\oplus I_4\oplus G_U.
\]
The unwanted conjugates are part of $G_U$. All even permutations
already lie in $\SU_N(R_{p^{k-1}})\subseteq\Gamma$, so
Corollary~\ref{ar:cor:commutator-criterion} completes the step.
\end{proof}

For qubits, the construction uses eight levels for the encoding
and four fixed levels. These fit in the sixteen levels of four
qubits. On three qubits the encoding alone fills the register.

None of these levels is an ancilla. We never ask a wire to start in a
particular state, and the input state may be supported on every level
of the register. The matrix $W_U$ does more than apply $U$, since it
also acts on the other levels by the block $G_U$. This does no harm,
because we only use $W_U$
inside the commutators of~\eqref{ar:eq:isolation}. There $G_U$ cancels,
and what remains is exactly $[U,V]$ on four levels and the identity on
all the others. For the same reason the levels are not used up. The
next step of the induction uses the same $4p+4$ levels again, so the
register does not grow with $k$.

\subsection{The ancilla-free characterization}\label{cyc:sec:characterization}

We now assemble the first main theorem. The starting cases and the
tower step give the special unitary group. The determinants of the
gates give the rest.

\begin{proposition}[Special unitary group]\label{cyc:prop:special}
Let $p$, $k$ and $n\ge2$ be as in Theorem~\ref{cyc:thm:arithmetic}.
Then the inclusion~\eqref{cyc:eq:special} holds, that is, the circuits
on these $n$ wires contain $\SU_{p^n}(R_{p^k})$.
\end{proposition}
\begin{proof}
Suppose first that $p^n\ge4p+4$. Section~\ref{cyc:sec:bases} gives
the starting case of the induction on $k$. Since
$T_{p,k}^p=T_{p,k-1}$, every circuit over the preceding gate set is
still available at each step, so Lemma~\ref{cyc:lem:step} applies with
$\Gamma=\langle C_{p,n},T_{p,k}\rangle$. Induction then
gives~\eqref{cyc:eq:special} for every $k$ in the theorem.

Three registers remain, namely two qubits, three qubits and two
qutrits. Appendix~\ref{cyc:sec:two-wires} treats them.
Proposition~\ref{cyc:prop:two-wires} gives two qubits and two qutrits,
and Appendix~\ref{cyc:sec:lift} lifts the two-qubit circuits to three
qubits. Table~\ref{tab:registers} records which argument treats which
register.
\end{proof}

\begin{table}[ht]
\centering
\small
\begin{tabular}{lll}
\hline
Register & Phase order & Argument\\
\hline
$p\ge5$, $n\ge2$ & $p^k$, $k\ge2$ & Section~\ref{ar:sec:completion} starts the tower, then Lemma~\ref{cyc:lem:step}\\
qubits, $n\ge4$ & $2^k$, $k\ge3$ & \cite{ar:GilesSelinger} starts the tower, then Lemma~\ref{cyc:lem:step}\\
qutrits, $n\ge3$ & $3^k$, $k\ge2$ & Appendices~\ref{cyc:sec:two-qutrits} and~\ref{cyc:sec:lift} start the tower, then Lemma~\ref{cyc:lem:step}\\
\hline
qubits, $n=2$ & $2^k$, $k\ge3$ & Proposition~\ref{cyc:prop:two-wires}\\
qubits, $n=3$ & $2^k$, $k\ge3$ & lifting from two wires (Appendix~\ref{cyc:sec:lift})\\
qutrits, $n=2$ & $3^k$, $k\ge2$ & Proposition~\ref{cyc:prop:two-wires}\\
\hline
\end{tabular}
\caption{The argument that gives the special unitary group for each register
in Theorem~\ref{cyc:thm:arithmetic}.}
\label{tab:registers}
\end{table}

Write $\mu_j$ for the group of $j$th roots of unity, with
$\mu_1=\{1\}$.
\theoremstyle{plain}
\newtheorem*{cyclotomicrestatement}{Theorem~\ref{cyc:thm:arithmetic}}
\begin{cyclotomicrestatement}[Ancilla-free characterization, restated]
Let $p$ be prime and $n\ge2$. Assume $k\ge3$
for $p=2$ and $k\ge2$ for odd $p$.
Then the circuits on these $n$ wires, without ancillas, form the group
\begin{equation}\label{cyc:eq:arithmetic}
 \langle C_{p,n},T_{p,k}\rangle=
 \{V\in\U_{p^n}(R_{p^k}):\det V\in\Delta_{p,k,n}\},
 \qquad
 \Delta_{p,k,n}=
 \begin{cases}
  \mu_{2^{\max(k+1-n,0)}},&p=2,\\
  \{\pm1\}\mu_{p^{\max(k-n,0)}},&p\text{ odd}.
 \end{cases}
\end{equation}
This group has finite index in $\U_{p^n}(R_{p^k})$ and is therefore
arithmetic.
\end{cyclotomicrestatement}
\begin{proof}
By Proposition~\ref{cyc:prop:special}, the circuits contain the full
special unitary group in every stated range. Every circuit also has entries in $R_{p^k}$. It remains to
show that the determinants of the circuits are exactly the elements
of $\Delta_{p,k,n}$. The determinants of the circuits form the group
generated by the determinants of the gates. A gate on one wire acts
on the register as its tensor product with $I_{p^{n-1}}$, which
raises its determinant to the power $p^{n-1}$. For a gate on two
wires the power is $p^{n-2}$.

We begin with qubits. Here $\det H_2=-1$, $\det S_2=i$ and
$\det\mathrm{CX}=-1$. So on two qubits the Clifford determinants are
signs, and on three
or more qubits they are all one. The phase gate contributes
\[
 \det(T_{2,k}\otimes I_{2^{n-1}})
 =\zeta_{2^k}^{\,2^{n-1}},
\]
whose powers give $\mu_{2^{\max(k+1-n,0)}}$. This group contains the
signs when $n=2$, because $k\ge3$.

For odd $p$, we show that the Clifford determinants form the group
$\{\pm1\}$ on
the registers in the theorem. For $p\ge5$ we check the generators of
Section~\ref{sec:conventions}.
For $H$, put $\epsilon=(-1)^{(p-1)/2}$. The Gauss sum identity
$g^2=\epsilon p$ gives
$H^2\ket x=\epsilon\ket{-x}$. The permutation $x\mapsto-x$ has
$(p-1)/2$ transpositions, hence determinant $\epsilon$. Therefore
$(\det H)^2=\epsilon^{p+1}=1$.
The exponent sums of $S$ and $Z$ vanish modulo $p$, so these gates
have determinant one.
Shifts and controlled sums are permutations, with determinant $\pm1$.
Extending a gate to the full register raises its determinant to an
odd power, so it remains a sign. The scalar matrices also satisfy
$(\pm\zeta_p^a)^{p^n}\in\{1,-1\}$. The scalar $-I_{p^n}$ has determinant
$-1$.
For $p=3$ the same calculation covers $H_3$, $Z$ and the permutations. The embedded $S_3$ has determinant $(\zeta_3)^{3^{n-1}}=1$, and the included scalar $-I_{p^n}$ gives
determinant $-1$. The phase gate contributes
\[
 \det(T_{p,k}\otimes I_{p^{n-1}})
 =\zeta_{p^k}^{\,p^n(p-1)/2},
\]
of order $p^{\max(k-n,0)}$.

In both cases the determinants of the circuits are precisely the
group $\Delta_{p,k,n}$ in the statement. Finally, we pass from the
special unitary group to every allowed determinant.
For any target with an allowed determinant, multiply by the inverse
of a circuit with that determinant. The result has determinant one
and is therefore synthesizable. Restoring the circuit gives the target.
The index is finite, because every determinant of a unitary
over $R_{p^k}$ is a root of unity in this ring and these form a finite
group. It is computed below.
\end{proof}

We can also compute the index of the circuits in the full unitary
group. For this we need to know which determinants a unitary over
$R_{p^k}$ can have. Such a determinant is an element $u\in R_{p^k}$
with $u\bar u=1$.
The phase argument of Lemma~\ref{lem:arithmetic-phases} also applies
to $R_{p^k}$.
The unique prime ideal of $\Z[\zeta_{p^k}]$ above $p$ is fixed by conjugation,
so $u$ has no denominator, and Kronecker's theorem
makes it a root of unity. The roots of unity in $R_{p^k}$ form
$\mu_{2^k}$ for $p=2$
and $\mu_{2p^k}$ for odd $p$, and each of them is the determinant of
a diagonal unitary. The index is therefore the index of
$\Delta_{p,k,n}$ in this group, namely
\[
 [\U_{p^n}(R_{p^k}):\langle C_{p,n},T_{p,k}\rangle]=
 \begin{cases}
  2^{\min(k,n-1)},&p=2,\\
  p^{\min(k,n)},&p\text{ odd}.
 \end{cases}
\]
In particular, all the characterized groups are arithmetic.

For example, Clifford+$T_{2,4}$ on four qubits gives exactly the
unitaries over $R_{16}$ with determinant $\pm1$.
Clifford+$T_{5,2}$ on two five-level qudits gives exactly the
unitaries over $\Z[\zeta_{25},1/5]$ with determinant $\pm1$.
On two qutrits the order-nine phase also gives precisely the
unitaries over $R_9$ of determinant $\pm1$.

\subsection{One clean ancilla}\label{cyc:sec:ancilla}

The determinant is the only restriction in
Theorem~\ref{cyc:thm:arithmetic}, and a clean ancilla removes it.
To implement a target $V$, we add one wire that starts in the state
$\ket0$. On the larger register we take the matrix that applies $V$
when the added wire is in the state $\ket0$, applies $V^\dagger$ when
it is in the state $\ket1$, and does nothing otherwise. Its determinant
is $\det V\cdot\det V^\dagger=1$, so it has a circuit by
Theorem~\ref{cyc:thm:arithmetic}. Since the added wire starts in
$\ket0$, this circuit applies $V$ to the other wires.

\theoremstyle{plain}
\newtheorem*{ancillarestatement}{Theorem~\ref{thm:one-ancilla}}
\begin{ancillarestatement}[One clean ancilla, restated]
Let $p$ be prime and $m\ge1$. Assume $k\ge3$ for $p=2$ and $k\ge2$ for odd
$p$. Then a unitary on $m$ wires has an exact implementation over
Clifford+$T_{p,k}$ with one clean ancilla if and only if its entries lie in
$R_{p^k}$.
Moreover, the ancilla cannot be dropped,
except on one qubit at the orders $8$ and $16$: in every other case, some unitary
on $m$ wires with entries in $R_{p^k}$ has no exact implementation
without it.
\end{ancillarestatement}
\begin{proof}
Let $V\in\U_{p^m}(R_{p^k})$.
On the register with the additional wire, let $\widetilde V$ act as
$V$ where the ancilla is $0$, as $V^\dagger$ where the ancilla is $1$,
and as the identity where the ancilla has any other value. Its entries
lie in $R_{p^k}$, and its determinant is
$\det V\,\overline{\det V}=1$.
Theorem~\ref{cyc:thm:arithmetic} gives a circuit for
$\widetilde V$, and
\[
 \widetilde V(\ket0\otimes\ket\psi)=\ket0\otimes V\ket\psi
\]
for every input $\ket\psi$. Conversely, every gate has entries in
$R_{p^k}$, and therefore so does the full circuit. By~\eqref{eq:clean-ancilla},
the target is the block of this circuit on the levels where the ancilla is zero.

It remains to show that the ancilla cannot be dropped outside
the two exceptional cases. For $m\ge2$,
Theorem~\ref{cyc:thm:arithmetic} applies to the $m$ wires themselves.
Its determinant group $\Delta_{p,k,m}$ does not contain
$\det\diag(\zeta_{p^k},1,\ldots,1)=\zeta_{p^k}$, so this diagonal
matrix has entries in $R_{p^k}$ but no circuit without an ancilla.
The same matrix
works on one wire for odd $p$. There the Clifford determinants lie in
$\mu_{2p}$, and $\det T_{p,k}=\zeta_{p^k}^{p(p-1)/2}$ has order
$p^{k-1}$, so every circuit determinant lies in $\mu_{2p^{k-1}}$,
which does not contain $\zeta_{p^k}$.
On one qubit the circuits without ancillas form all of $\U_2(R_{2^k})$ at orders
$8,16$~\cite{KMM},~\cite[Theorem~1.1]{mot:Ingalls} and have infinite index at every order $2^k$ from $32$
onwards~\cite[Theorem~1.3]{mot:Ingalls},
so that some unitary over the ring has no circuit there.
\end{proof}

For qubit targets of any size and $k\ge5$, this reduces
the $k-3$ sufficient ancillary wires of Dinh and Ross
\cite[Corollary~6.4]{qt:DinhRoss} to one.
For qutrit targets of any size and $k\ge2$, it reduces the
$k$ fresh ancillary wires of Glaudell et al.~\cite[Remark~6.2]{ar:Glaudell}
to one.

The proofs also give an exact synthesis algorithm, which follows them
step by step. After removing the determinant as in the proof
of Theorem~\ref{cyc:thm:arithmetic}, or passing to the determinant-one
extension when a clean ancilla is used, the target is a special
unitary. We split it into four-level gates as in
Proposition~\ref{ar:prop:coordinate-generation}, write each of these as
a product of commutators, and build the matrices $W_U$ for the gates
in the commutators. In the base case this means synthesizing the
rational matrix $\rho(U)$ through the factorizations of
Section~\ref{ar:sec:rational}. At higher orders it means applying the
tower step (Lemma~\ref{cyc:lem:step}) and repeating the procedure over
the preceding ring, until a starting case is reached. On the
three small registers the tower step is replaced by the constructions
of Appendix~\ref{cyc:sec:two-wires}.

Most of these steps are explicit formulas or finite computations. Two
kinds of steps are not, because there our proofs only show that a
matrix or a vector over the ring with the required property exists.
The first kind is support reduction and its variants
(Lemmas~\ref{ar:lem:hermitian-compression}
and~\ref{ar:lem:rational-arithmetic},
Proposition~\ref{ar:prop:cyclotomic-support}, and
Lemmas~\ref{cyc:lem:old-rotations}, \ref{cyc:lem:more-coordinates}
and~\ref{cyc:lem:four-real} for the
small registers). The second is writing a four-level gate as a product
of commutators (Proposition~\ref{ar:prop:perfection}). In these steps
we search. We list the candidates in order of increasing size, measured
by the number of factors, the absolute values of their numerator
coefficients and the powers of $p$ in their denominators, and we test
each candidate exactly. The search ends because a solution exists. We
give no bound on the length of the resulting circuit or on the time
needed to find it.

\subsection{Other gate sets over \texorpdfstring{$R_p$}{R\_p}}\label{cyc:sec:other-gates}

We end this section with an aside, which is not needed for
Theorems~\ref{cyc:thm:arithmetic} and~\ref{thm:one-ancilla}.
Theorem~\ref{cyc:thm:arithmetic} starts at $k=2$ for odd $p$, because
$T_{p,1}=Z$ is a Clifford gate. For $p\ge5$, the ring $R_p$ at the
bottom of the tower is instead reached by other familiar gates. The
reason is that the proof of the base case used Clifford+$T_{p,2}$ only
through Proposition~\ref{ar:prop:native-resources}, and that
proposition holds for these gates as well.

\begin{corollary}[Other gates over $R_p$]\label{cyc:cor:toffoli}
Let $p\ge5$, $n\ge3$ and $\zeta=\zeta_p$. Consider the Toffoli gate,
the controlled-$S$ gate and the cubic phase gate,
\[
 \mathrm{Tof}\ket{x,y,z}=\ket{x,y,z+xy},\qquad
 \CS\ket{x,y}=\zeta^{xy(y-1)/2}\ket{x,y},\qquad
 \Theta\ket x=\zeta^{x^3}\ket x .
\]
For each of them, the circuits on $n$ wires over the Clifford gates
and this gate form the group
$\{V\in\U_{p^n}(R_p):\det V=\pm1\}$.
\end{corollary}
\begin{proof}
All three gates have entries in $R_p$ and determinant one, since the
Toffoli gate is a product of $p$-cycles and the exponents of the other
two sum to zero modulo $p$. The Clifford gates have entries in $R_p$
and determinant $\pm1$, as computed in the proof of
Theorem~\ref{cyc:thm:arithmetic}. So every circuit lies in the stated
group. Conversely,
Sections~\ref{sec:arithmeticity}--\ref{ar:sec:rational} use the gate
set only through Proposition~\ref{ar:prop:native-resources}, and the
proof of that proposition uses $T_{p,2}$ only to construct the shift on
one row. So it suffices to construct this shift. The circuits then
contain $\SU_{p^n}(R_p)$, and $-I$ has determinant $-1$.

For the Toffoli gate, let $G_k\ket{x,y}=\ket{x,y+x^k}$, so that
$G_1=\operatorname{SUM}$. If $G_k$ is available on the first two
wires, then $\mathrm{Tof}^{-1}G_k^{-1}\,\mathrm{Tof}\,G_k$ adds
$x(y+x^k)-xy=x^{k+1}$ to the third wire and restores the second. So
every $G_k$ is available on any two wires. Now $XG_{p-1}^{-1}$ adds
$1-x^{p-1}$ to its target, which is one when $x=0$ and zero otherwise.
This is the shift on the row $x=0$.

The other two gates give the Toffoli gate. Write $\zeta^f$ for the
diagonal gate that multiplies $\ket{x,y,z}$ by $\zeta^{f(x,y,z)}$.
Conjugating it by a controlled sum replaces a variable of $f$ by a sum
of two variables, and a Hadamard on the third wire conjugates
$\zeta^{xyz}$ to the Toffoli gate. Now $\CS^2\zeta^{xy}=\zeta^{xy^2}$,
where $\zeta^{xy}$ is a Clifford gate, and
\begin{align*}
 x(y+z)^2-xy^2-xz^2&=2xyz,\\
 (x+y+z)^3-(x+y)^3-(x+z)^3-(y+z)^3+x^3+y^3+z^3&=6xyz.
\end{align*}
Since $2$ and $6$ are invertible modulo $p$, each of $\CS$ and
$\Theta$ gives $\zeta^{xyz}$.
\end{proof}

\section*{Acknowledgements}
The author thanks Thomas Vidick, Itammar Steinberg, and Jonathan Conrad
for feedback on the presentation of ideas.

The author is supported by an EDIC fellowship from the School of
Computer and Communication Sciences at EPFL.

This work was supported in part by a grant of access to OpenAI models
through the ChatGPT for Academic Researchers program. LLMs were used for some proof steps and writing assistance.

\appendix

\section{Small registers}\label{cyc:sec:two-wires}

This appendix treats the three registers that are too small for the
tower step, namely two qubits, three qubits and two qutrits. It also
contains the qutrit starting case at order nine, which
Section~\ref{cyc:sec:bases} uses. Nothing here is needed for $p\ge5$
or for four or more qubits.

A circuit argument lifts the two-qubit result to three qubits and the
order-nine qutrit result to any larger qutrit register
(Appendix~\ref{cyc:sec:lift}). It remains to synthesize gates on two
wires.

\begin{proposition}[Two wires]\label{cyc:prop:two-wires}
The group of circuits on two wires contains $\SU_4(R_{2^k})$ for qubits
($k\ge3$) and $\SU_9(R_{3^k})$ for qutrits ($k\ge2$).
\end{proposition}

A single input qubit or qutrit with one clean ancilla uses exactly
these two wires.

The proof is by induction on the phase order. In a step above the
starting order, write $A=R_{p^{k-1}}$ for the preceding ring and
$B=R_{p^k}$ for the new ring, with fraction
fields $K_0$ and $K$. In this appendix $A$ always has this meaning,
and no longer denotes $\Z[1/p]$. Superscript $+$ denotes the real
subfields or the corresponding real subrings, as in $A^+$ and $B^+$.
A circuit over the preceding
ring is available on the same two wires because $T_{p,k}^p=T_{p,k-1}$.
So in such a step we assume that the circuits contain the special
unitary group over $A$, and we must show that they contain the
special unitary group over $B$.

The tower step of Section~\ref{cyc:sec:step} needs $4p+4$ levels and
does not fit on two wires, so each of the two registers needs its own
construction. On two qubits we view the gates as rotations of six
real coordinates, in which the new phase gate rotates a plane
(Appendix~\ref{cyc:sec:two-qubits}). On two qutrits we apply the
catalytic embedding to one amplitude at a time
(Appendix~\ref{cyc:sec:two-qutrits-higher}). In both cases perfection
(Proposition~\ref{ar:prop:perfection}) then gives the four-level
gates, through explicit commutators on two qutrits and through an
abelian quotient on two qubits.
The two-qutrit argument uses the vector and the matrix of
Section~\ref{ar:app:compression} in more than four coordinates, and
Appendix~\ref{cyc:app:more-coordinates} extends them.
The arithmetic particular to the two-qubit argument is
collected in Appendix~\ref{cyc:app:two-wire-inputs}.

\subsection{Two qutrits at order nine}\label{cyc:sec:two-qutrits}

For qutrits the starting order is nine, and here we argue directly.
We reduce a unit column to a basis vector, using a
Hadamard on three entries at a time to lower its denominator.
We first list the gates that we use, here and again in
Appendix~\ref{cyc:sec:two-qutrits-higher}. Write
$\omega=\zeta_3$ and $g=\omega-\omega^2$, so $H_3=(\omega^{ij})/g$,
and put $\xi=\zeta_9$.

\emph{Scalars.} Every permutation of one qutrit is affine, hence
Clifford. Let $P$ be the reversal $x\mapsto2-x$ of the labels. Then
$PT_{3,2}P^{-1}=\diag(\xi^2,\xi,1)$, and its product with
$T_{3,2}=\diag(1,\xi,\xi^2)$ is $\xi^2I_3$. Since $\xi^2$ generates
the ninth roots of unity, this and $-I_3$ give every scalar in
$\mu_{18}$, on any number of wires.

\emph{Permutations and Hadamards.} Yeh and van de Wetering construct
every permutation of the computational basis and a controlled $H_3$
without ancillas~\cite[Lemma~12 and Theorem~2]{cyc:YvW}. Their $T,S,H$
are $T_{3,2}S_3^{-1},\xi^8S_3,H_3$ in our notation, and the scalar
$\xi^8$ is available by the previous paragraph. A controlled $H_3$
on two qutrits acts as $H_3$ on three of the nine levels and fixes
the other six. Together with the permutations, this
gives every permutation of the nine levels and $H_3$ on any ordered
triple of levels.

\emph{Balanced phases.} Take the commutator of $T_{3,k}$ on one wire
with a
transposition of two levels whose labels on that wire are $0$ and $1$.
This gives $\zeta_{3^k}$ on one level and its inverse on the other.
Permutations move the pair to any two levels. Products of these gates
are the diagonal gates whose entries are powers of $\zeta_{3^k}$ with
exponents summing to zero. We call them
\emph{balanced phases}.

\begin{lemma}[The order-nine starting case]\label{cyc:lem:nine}
On two qutrits, Clifford+$T_{3,2}$ contains $\SU_9(R_9)$.
\end{lemma}

\begin{proof}
We first show that $H_3$ on triples, permutations, and individual
phases in $\mu_{18}$ generate $\U_4(R_9)$ on four levels. We then
realize these generators on two qutrits.

\emph{Reducing a column.} Let $x$ be a unit column on at most four
coordinates. We reduce it to a basis vector by lowering its
denominator one step at a time. The element $\pi=1-\xi$ generates the
unique prime of $\Z[\xi]$ above three, so the denominators in $R_9$
are powers of $\pi$.
Take the least $m\ge0$ such that $a=\pi^m x$
is integral. Then $\sum a_j\bar a_j=(\pi\bar\pi)^m$.
For $m>0$, at least one entry is nonzero modulo $\pi$ by minimality of $m$. The residue field is $\F_3$, so each such entry contributes one to the norm modulo $\pi$, and their number is divisible by three. With at most four entries, exactly three are nonzero modulo $\pi$. Put them first and pad a
missing fourth coordinate by zero. In fact $m\ge2$. In the real
cubic subfield each nonzero $a_j\bar a_j$ has trace at least three
by the arithmetic--geometric mean inequality, whereas
$\operatorname{Tr}(\pi\bar\pi)=6$.

\emph{Lowering the denominator.} We now multiply the first three
entries by phases so that $H_3$, applied to them, lowers $m$. The
Hadamard replaces these entries by the three sums
$\sum_j\omega^{ij}a_{j+1}$, divided by $g$. Write $v_\pi$ for the
exponent of $\pi$ in an element. Since $v_\pi(g)=3$, we want all
three sums to vanish modulo $\pi^4$.
Since $v_\pi(3)=6$, we can work in
$\Z[\xi]/(\pi^4)=\F_3[\pi]/(\pi^4)$. Give each of the three units constant
coefficient one using a sign, then kill its linear coefficient
with a power of $\xi=1-\pi$. Write
\[
 a_j=1+b_j\pi^2+c_j\pi^3\bmod\pi^4\quad (j=1,2,3),
 \qquad a_4=t\pi\bmod\pi^2 .
\]
Since $m\ge2$, the norm equation gives
$\sum a_j\bar a_j\equiv0$ modulo $\pi^4$.
Using $\bar\pi=-\pi/(1-\pi)$, this reads
$2(b_1+b_2+b_3)=t^2$ in $\F_3$.
Represent $t$ by $0$, $1$, or $-1$ and multiply the three
entries by $1,\xi^t,\xi^{-t}$, respectively. Since the entries are one
modulo $\pi^2$, their sum changes modulo $\pi^3$ by
$\xi^t+\xi^{-t}-2=(\xi^t-1)^2/\xi^t\equiv t^2\pi^2$.
This cancels $(b_1+b_2+b_3)\pi^2$, because the norm equation says
$b_1+b_2+b_3=-t^2$ in $\F_3$. A power of
$\omega=\xi^3\equiv1-\pi^3\bmod\pi^4$ on the first entry now
makes the sum zero modulo $\pi^4$. The other two rows of $H_3$ give
the same sum modulo $\pi^4$, since each entry is one modulo $\pi$
and $\sum_{j=0}^2(\omega^{ij}-1)a_{j+1}
\equiv-i\pi^3(0+1+2)=0\bmod\pi^4$. Applying $H_3$ divides by
$g$, with $v_\pi(g)=3$. All four entries are now divisible by
$\pi$, so the denominator exponent falls. The fourth entry thus determines which phases precede the Hadamard.
For three coordinates, the cubic phase adjustment also appears in
the proof of~\cite[Proposition~5.11]{cyc:KMV}.

\emph{No denominator.} At $m=0$ the column is a basis state times a root of unity. Indeed every conjugate
of every entry has modulus at most one, and the absolute norm of a
nonzero integral entry is a positive integer. Hence that entry and
all its conjugates have modulus one. Kronecker's theorem makes it a
root of unity, and the other entries vanish. After each column is
reduced to a basis vector, orthogonality leaves its row zero in all
later columns. The next reduction uses only the remaining rows.
With fewer than three rows the residue count already forces $m=0$.
Thus these operations generate $\U_4(R_9)$.

\emph{Circuits on nine levels.} It remains to realize these
generators on two qutrits. They include phases on a single level,
which need not be circuits there. So we use a fifth level to hold the
inverse of the determinant, and implement $V\mapsto V\oplus(\det V)^{-1}\oplus
I_4$ on the generators. Balance each phase on the first four levels with its inverse on the fifth. For an odd permutation, put a minus sign on the fifth level. Individual signs
are available because $H_3^2$ is minus a transposition of two levels of its triple.
Undo the transposition to obtain a sign $J_{abc}$ on three chosen levels
$a,b,c$.
Then $J_{abc}J_{abd}J_{acd}$ changes only the sign of $a$.
The three-level $H_3$ has determinant one. Thus the circuits contain
$V\oplus I_5$ for every $V\in\SU_4(R_9)$, which fixes the other five
levels exactly. With the permutations,
Proposition~\ref{ar:prop:cyclotomic-support} finishes the base case.
\end{proof}

\subsection{From two wires to larger registers}\label{cyc:sec:lift}
Suppose all two-wire special unitaries at a given height are
available. On $n>2$ wires, choose one value of the additional wires.
The $p^2$ levels on which the additional wires take this value form a
block that looks like a two-wire register.
We will run any two-wire circuit in that block in such a way that
its action on all other levels is diagonal. The diagonal part will
then cancel in a commutator.

We run the two-wire circuit one generator at a time.
Use every diagonal generator on its original wire, without controls.
It acts on the chosen block as before and diagonally on the other
levels. The other generators have to be confined to the chosen block.
On qubits, a two-wire Clifford generator $E$ can be applied to just
the chosen four levels by balancing its determinant on one outside
level. The matrix $E\oplus(\det E)^{-1}\oplus I$ belongs to
$\SU_{2^n}(R_8)$, available by~\cite[Corollary~2]{ar:GilesSelinger}.
On qutrits, a permutation confined to the chosen nine levels is
itself a basis permutation. A Hadamard confined there is $H_3$
controlled on the additional wires. Both are available without
ancillas by~\cite[Theorems~1 and~2]{cyc:YvW}, with the gate
conventions checked in Appendix~\ref{cyc:sec:two-qutrits}.

In particular, for each $U\in\SU_4(B)$ we can implement
$U\oplus D_U$, where $U$ occupies four levels of the chosen block
and $D_U$ is diagonal. On qutrits, start from a two-wire circuit for
$U\oplus I_5$.
The diagonal matrices $D_U$ and $D_V$ commute, giving
\[
 [\,U\oplus D_U,\ V\oplus D_V\,]=[U,V]\oplus I .
\]
Perfection (Proposition~\ref{ar:prop:perfection}) gives every
four-level special unitary on those levels. Even permutations,
available on qubits by~\cite[Corollary~2]{ar:GilesSelinger} and on
qutrits by~\cite[Theorem~2]{cyc:YvW}, move them to any ordered
four levels (two spare levels absorb a change of parity).
Proposition~\ref{ar:prop:cyclotomic-support} now gives the full
special unitary group on $n$ wires.

\subsection{Two qubits}\label{cyc:sec:two-qubits}

At order eight the two-qubit circuits contain
$\SU_4(R_8)$~\cite[Corollary~2]{ar:GilesSelinger}. Now take $k\ge4$
and $\xi=\zeta_{2^k}$. We view a two-qubit gate as a rotation of six
real coordinates, in which the new phase gate rotates a coordinate
plane.
We first use it to synthesize pairs of reflections, then use those
pairs to fix two real coordinates of an arbitrary target.

\paragraph{Six real coordinates.}
Write $e_{ij}=e_i\wedge e_j$, $i<j$, for the wedges
of the four computational basis vectors. They form a basis of the
six-dimensional space $\bigwedge^2\mathbb C^4$. A matrix $V$ acts on
this space by $e_i\wedge e_j\mapsto Ve_i\wedge Ve_j$. This action is
the \emph{exterior square} of $V$, and we write it $\rho(V)$. For
$V\in\SU_4$ it commutes with the antilinear map $\star$, the Hodge
star, given by
$\star e_{12}=e_{34}$, $\star e_{13}=-e_{24}$, $\star e_{14}=e_{23}$
and $\star\star=1$. So $\rho(V)$ preserves the real subspace of
vectors fixed by $\star$, which has basis
\[
 \begin{gathered}
 e_{12}+e_{34},\quad i(e_{12}-e_{34}),\quad
 e_{13}-e_{24},\quad i(e_{13}+e_{24}),\quad
 e_{14}+e_{23},\quad i(e_{14}-e_{23}).
 \end{gathered}
\]
The vectors have equal length. In this basis $\rho(V)$ is a real
$6\times6$ matrix that preserves $q(y)=\sum_{j=1}^6y_j^2$. The map
$\rho$ sends $\SU_4$ onto the rotation group $\SO_6$, and two matrices
have the same image exactly when they differ by a sign. This is the
spin double cover of $\SO_6$, with kernel $\{\pm I_4\}$
\cite[Eq.~(9)]{cyc:GRT}. Since $\rho(iI_4)=-I_6$, two-qubit gates up
to a scalar phase correspond to elements of
$\SO_6/\{\pm I_6\}$.
Let $C\subseteq\SO_6$ be the group of rotations that correspond in
this way to two-qubit circuits. It contains $-I_6$.

The Clifford gates act by signed permutations of the six coordinates
\cite[Lemma~2.20]{cyc:GRT}. In the displayed basis, the gates $H_2\otimes I$, $I\otimes H_2$,
$S_2\otimes I$, $I\otimes S_2$ and $\CZ$ induce the permutations
$(2\,6)$, $(3\,5)$, $(1\,2)$, $(3\,4)$ and $(1\,2)(3\,4)(5\,6)$ of the
coordinate axes, respectively.
The last three give $(5\,6)$, which joins the first four
transpositions into a connected path. Thus every permutation of the
axes is available up to signs.

We next find the rotation given by the new phase gate
$T_{2,k}\otimes I_2=\diag(1,1,\xi,\xi)$. Its exterior square, divided
by $\xi$,
multiplies $e_{12},e_{34}$ by $\xi^{-1},\xi$ and fixes the other
wedges. The gate and its inverse give the
rotations by $\pm2\pi/2^k$ in the plane of the first two real
coordinates.
Thus $C$ contains the rotation by $2\pi/2^k$ in any coordinate plane,
in either direction. We call it the \emph{new rotation}.

Write $r_y=I-2yy^{\mathsf T}$ for reflection in the hyperplane
perpendicular to a real unit vector $y$. A single reflection reverses
orientation, but a product of two reflections is a rotation.
The change of wedge basis above
uses only $i$ and powers of two in denominators, so the real entries
of $\rho(V)$ belong to $B^+$ whenever $V\in\SU_4(B)$.

\paragraph{Vectors over $B^+$.}
We want to move a unit vector with entries in $B^+$ to one with
entries in the preceding ring $A^+$. To see how the new rotation
helps, we split $B^+$ into two parts.
Put $c=\xi+\xi^{-1}$. The real cyclotomic integer rings at the two heights are generated
by $c$ and by $c^2-2=\xi^2+\xi^{-2}$, respectively. Thus
$B^+=A^+\oplus cA^+$, and every real vector over $B$ is uniquely
$a+cb$ with $a,b$ over $A^+$. The sine and cosine of the new rotation lie in
$cA^+$, as $\xi\mapsto-\xi$ negates both and fixes $i$. The new
rotation therefore takes two entries of $cA^+$ to two entries of
$A^+$, because $c^2\in A^+$. It does not help on coordinates where
both parts are present. So a rotation over the preceding ring first
puts $a$ and $b$ on
disjoint triples of coordinates. This is part~(ii) of the next lemma.

\begin{lemma}[Rotations over the preceding ring]\label{cyc:lem:old-rotations}
In these six coordinates, the rotations $\rho(V)$ with $V\in\SU_4(A)$
have the following two properties.
\begin{enumerate}[label=\textup{(\roman*)}]
 \item If $z$ and $e$ are unit vectors in $(A^+)^6$, then $r_zr_e$ is
       one of these rotations.
 \item Let $a+cb$ be a unit vector with $a,b\in(A^+)^6$ both nonzero.
       One of these rotations puts $a$ in the first three coordinates
       and $b$ in the last three. If $b$ already lies in the last
       three coordinates, the rotation can be chosen to fix $b$.
\end{enumerate}
\end{lemma}

Appendix~\ref{cyc:app:two-wire-inputs} proves the lemma. It also
proves Lemma~\ref{cyc:lem:four-real}, which gives a unit vector
perpendicular to any vector in $(B^+)^4$.

\begin{proof}[Proof of Proposition~\ref{cyc:prop:two-wires} for two qubits]
By induction the circuits contain $\SU_4(A)$, so $C$ contains the
rotations of Lemma~\ref{cyc:lem:old-rotations}. Write $e$ for the
first of the six real coordinate vectors.

\emph{Moving a unit vector into $A^+$.} Let $y=a+cb$ be a
unit vector over $B^+$. We show that some $g\in C$ takes $y$ to a
vector with all entries in $A^+$. If $b=0$ there is nothing to do. If
$a=0$, all entries lie in $cA^+$, and the new rotation on the
coordinate pairs $(1,2)$, $(3,4)$, $(5,6)$ moves them into $A^+$.
Otherwise part~(ii) of the lemma gives a vector $(u,cw)$ with
$u,w\in(A^+)^3$. Apply the new rotation to coordinates four and five.
Their entries now lie in $A^+$, and only coordinate six is still in $cA^+$. If
it is zero we are done. If not, apply part~(ii) again, this time
fixing the part in coordinate six. Its hypothesis holds because
$u\ne0$. The rest of the vector returns to the first three
coordinates, so coordinates four and five are now zero. The new
rotation on coordinates five and six finishes.

\emph{Synthesizing reflections in pairs.} We claim that $r_yr_e\in C$ for every
unit vector $y$ over $B^+$. For a vector $z$ over $A^+$ this is
part~(i) of the lemma. In general take $g\in C$ with $gy=z$ over $A^+$
as above. Then $r_y=g^{-1}r_zg$, and
\[
 r_yr_e=g^{-1}\,(r_zr_e)\,(r_e\,g\,r_e).
\]
The first two factors lie in $C$. So does the third, because
conjugation by $r_e$ maps $C$ to itself. To see this, recall that $C$
is generated by $-I$, the signed permutations coming from the
Clifford gates, and the new rotations. Conjugation by $r_e$ sends each new
rotation to itself or to its inverse. It changes a signed permutation
by at most two signs, that is, by the rotation by $\pi$ in a
coordinate plane. This is a power of the new rotation.

It follows that $C$ contains every pair $r_y r_z$, since
$r_y r_z=(r_y r_e)(r_z r_e)^{-1}$.

\emph{Fixing two coordinates.} We now show that the pairs of
reflections give every rotation we want.
Put $\mathcal P=\rho(\SU_4(B))$ and let
$\mathcal N\subseteq C$ be the group generated by the pairs $r_yr_z$
for unit
$y,z\in(B^+)^6$. Each pair also lies in $\mathcal P$, by the first
step in the proof of Lemma~\ref{cyc:lem:old-rotations}
(Appendix~\ref{cyc:app:two-wire-inputs}), applied over $B$.
Conjugation by $g\in\mathcal P$ sends $r_y r_z$ to $r_{gy}r_{gz}$, so
$\mathcal N$ is normal in $\mathcal P$. We show that
$\mathcal P/\mathcal N$ is abelian. Since $\mathcal P$ is perfect,
this forces $\mathcal P=\mathcal N$.

We first use $\mathcal N$ to simplify an arbitrary element of
$\mathcal P$, one column at a time.
Here is how $\mathcal N$ sends a unit column $x$ to a coordinate
vector, again written $e$, when at least five coordinates are
available. Choose four
coordinates other than that of $e$. By Lemma~\ref{cyc:lem:four-real} applied to
the restriction of $x$, they support a unit vector $w$ perpendicular
to $x$. For orthogonal unit vectors $a,b$, reflection in
$(a-b)/\sqrt2$ interchanges them, and $1/\sqrt2\in B^+$. Two
reflections therefore take $x$ first to $w$ and then to $e$. Both fix
every coordinate that was set aside before.
Apply this to the first column of $g\in\mathcal P$ in six coordinates
and to its second column in the remaining five. Modulo $\mathcal N$,
every element of $\mathcal P$ now has a representative fixing the
first two real basis vectors.

\emph{The two remaining blocks.} The first two real basis vectors
are $e_{12}+e_{34}$ and $i(e_{12}-e_{34})$, so fixing them fixes
$e_{12}$ and $e_{34}$ separately. A lift in $\SU_4(B)$ therefore
preserves the two complex coordinate planes, spanned by $e_1,e_2$ and
by $e_3,e_4$, and has determinant one
on each. Thus the images of $\SU_2(B)\oplus I_2$ and
$I_2\oplus\SU_2(B)$ generate $\mathcal P/\mathcal N$. They commute.
The block swap $X\otimes I_2$ interchanges them and has real image in
$\mathcal N$.
In the displayed real basis its image is
$\diag(1,-1,-1,-1,-1,1)$. This is the product of the reflections in
the second and third coordinate vectors with the reflections in the
fourth and fifth, that is, of two pairs of coordinate reflections.
Hence the two images in $\mathcal P/\mathcal N$
coincide, making $\mathcal P/\mathcal N$ abelian. As $\mathcal P$ is
an image of the perfect group $\SU_4(B)$
(Proposition~\ref{ar:prop:perfection}), we get
$\mathcal P=\mathcal N\subseteq C$.

We have a circuit for each target up to a scalar. Multiplying the
circuit matrix by the target's adjoint shows that the scalar belongs
to $B$ and has modulus one. It is a power of $\xi$ by the argument of
Lemma~\ref{lem:arithmetic-phases}, and $XT_{2,k}XT_{2,k}=\xi I_2$
gives the scalar correction.
\end{proof}

\subsection{Unit vectors and columns in more coordinates}
\label{cyc:app:more-coordinates}

Section~\ref{ar:app:compression} found a unit vector in a given
subspace and a matrix with a given column in four coordinates, which
is all that the main text uses. The next appendix needs both in $m$
coordinates, and they may also be useful for future work. In this
appendix $R=\Z[\zeta_d,1/M]$ and the rest of the notation are those of
Section~\ref{ar:app:compression}.

\begin{lemma}[Unit vectors and columns]
\label{cyc:lem:more-coordinates}
Let $R$ be as in Proposition~\ref{ar:prop:cyclotomic-support}.
\begin{enumerate}[label=\textup{(\roman*)}]
\item Every subspace $W\subseteq K^m$ of dimension $n\ge3$ with
$2n>m$ contains a unit vector with entries in $R$.
\item For $m\ge4$, every unit vector in $R^m$ is a column of a matrix
in $\SU_m(R)$, in any chosen position.
\end{enumerate}
\end{lemma}
\begin{proof}
For~(i) we repeat the argument of Section~\ref{ar:sec:support-plan}
for the vector, in $m$ coordinates and with the lattice $\OO^m$.
The group of corrections is $G=\SU(W)$, acting on $K^m$ as
the identity on $W^\perp$. It is a special unitary group, so it
satisfies hypothesis~(a).
Since $n\ge3$, Lemma~\ref{ar:lem:hermitian-field} gives a
unit vector $z_0\in W$ over $K$ and shows that $G$ is noncompact at the
finite places in $S$. Since $2n>m$, Lemma~\ref{ar:lem:local-hermitian}(i)
gives an integral unit vector in $W_v$ at each finite place $v$ outside
$S$. By Witt's theorem this vector lies in $G(K^+_v)z_0$.
Strong approximation (Theorem~\ref{ar:thm:strong}), with the sets
$\mathcal U_v$ of Section~\ref{ar:sec:support-plan}, therefore gives
$g\in G(K^+)$ for which $gz_0$ is a unit vector in $W$ with
entries in $R$.

For~(ii), let $y$ be the unit vector. We argue as in the first
paragraph of the proof of
Proposition~\ref{ar:prop:coordinate-generation}, with $y$ in place of
the first column and with the support reduction of
Proposition~\ref{ar:prop:cyclotomic-support}. Acting on four nonzero
entries of $y$ at a time, by matrices from $\SU_4(R)$ on those levels,
leaves at most three nonzero entries. This step is also available when
$m=4$. Four levels then contain the remaining support and the chosen
position, and the reflection argument given there sends the vector to
the basis vector of that position by a matrix from $\SU_4(R)$ on these
levels. The product of all these four-level matrices lies in
$\SU_m(R)$ and sends $y$ to that basis vector, so its inverse has $y$
as the column in the chosen position.
\end{proof}

\subsection{Two qutrits at higher orders}\label{cyc:sec:two-qutrits-higher}

Let $k\ge3$, $\xi=\zeta_{3^k}$ and $\omega=\zeta_3$. Assume the
circuits already contain $\SU_9(A)$. We say that a circuit
\emph{prepares} a vector if it sends a basis state to that vector.
We first show that every unit vector on the nine levels can be
prepared. We then use phases on prepared vectors to
implement a four-level commutator.

\begin{lemma}[Preparing a column]\label{cyc:lem:column-nine}
Every unit vector in $B^9$ can be prepared from a basis state on two
qutrits.
\end{lemma}
\begin{proof}
The idea is that of the catalytic embedding. We write each amplitude
in $B$ as three coefficients in $A$, and act on the coefficients by
gates over $A$. The gate that passes between an amplitude and its
three coefficients is
$Q=\diag(\xi^{-1},1,\xi)H_3$. We can apply it on any ordered triple
of levels, using a balanced phase
(Appendix~\ref{cyc:sec:two-qutrits}). Its first column is
\[
 u=\frac{\xi^{-1}}{g}(1,\xi,\xi^2)^{\mathsf T},
 \qquad g=\omega-\omega^2 .
\]
Its entries form an $A$-basis of $B$. Consequently any list of $m$
amplitudes is uniquely $Zu$ with $Z\in M_{m,3}(A)$. Each row of $Z$
holds the three coefficients of one amplitude. A gate $G$ over $A$
sends $Zu$ to $(GZ)u$, so it acts on the rows of $Z$.

\emph{The calculation with space for every triple.}
The preparation is easiest to describe with one triple of rows for
each amplitude. So we
temporarily allow 27 rows. Let $x_1,\ldots,x_9$ be the amplitudes of
the vector to be prepared. Place them
on the first rows of separate triples and fill the other rows with
zeros. This placement is an even permutation after a possible swap
of two zeros. Applying $Q$ on each triple encodes
$(x_j,0,0)^{\mathsf T}$ as $x_j u=\Phi(x_j)u$.
Here $\Phi:B\to M_3(A)$ is the $1\times1$ case of the embedding in
Lemma~\ref{cyc:lem:step}, and $u$ is an eigenvector of $\Phi(\xi)$
with eigenvalue $\xi$.
The state is now $Zu$, where the 27-row matrix $Z$ has the blocks
$\Phi(x_j)$ stacked
vertically. Its three columns are orthonormal, because
\[
 Z^\dagger Z=\sum_j\Phi(x_j)^\dagger\Phi(x_j)
            =\Phi\Bigl(\sum_j|x_j|^2\Bigr)=I_3 .
\]

\emph{Keeping the calculation on nine levels.}
For each application of $Q$, we reserve three levels for
its triple and fit the other rows into the remaining six levels.
We say that a nine-row matrix $X$
\emph{describes} a matrix $Z$ with 27 rows if some $G\in\SU_{27}(A)$
sends $Z$ to $X$ padded by zero rows. The register then holds the
state $Xu$ while the calculation holds $Zu$.
At the start the register holds $x=(x_1,\ldots,x_9)^{\mathsf T}$
itself. Its coefficient matrix describes the 27-row matrix of the
placement, which is this matrix with zero rows added and the rows
permuted.
Before a gate $Q$ on a
triple, we pass to a description that leaves the three rows of that
triple untouched. The same gate on the register then follows the
calculation. Two things must be checked. Such a description exists,
and we can pass between two descriptions by a gate over $A$ on the
nine levels.

For the first point, leave the three rows of the triple alone.
Whenever $m\ge7$ other rows remain, the perpendicular of their three
columns has dimension at least $m-3>m/2$.
Lemma~\ref{cyc:lem:more-coordinates}(i), with $R=A$ and
$K=K_0$, gives a unit
vector there, and part~(ii) completes it to a matrix in $\SU_m(A)$. Its
inverse clears one row. Repeating leaves at most six other nonzero
rows. Move them and the triple to the first nine positions by a
permutation, correcting parity on empty rows.

Write $\tau$ for the triple, $\tau'$ for its position after the
permutation, and $Q_\tau$ for the gate $Q$ applied on $\tau$. Let $G$
be the product of the maps just used. The maps that clear rows do not
touch the rows of $\tau$, and the permutation carries $\tau$ to $\tau'$
in order. Hence $GQ_\tau=Q_{\tau'}G$. So
applying $Q$ on $\tau'$ in the register has the same effect as applying
it on $\tau$ in the calculation.

For the second point, suppose $X,Y$ have $m\ge9$ rows and
$G\in\SU_{m+1}(A)$ carries $\binom{X}{0}$ to $\binom{Y}{0}$. We
show that a matrix in $\SU_m(A)$ already sends $X$ to $Y$, which
removes the last row. Write $Ge_{m+1}=(v,t)$. Choose a unit
$w\in A^m$ perpendicular to $v$ and to the three columns of $Y$,
using part~(i) again since $m-4>m/2$. Then $(w,0)$ is perpendicular
to $Ge_{m+1}$ and to $e_{m+1}$. All three are perpendicular to
$\binom{Y}{0}$. For orthogonal unit vectors $a,b$, the matrix
\[
 I-(a-b)(a-b)^\dagger
\]
interchanges them, fixes their common perpendicular, and has
determinant $-1$. Two such interchanges carry $Ge_{m+1}$ through
$(w,0)$ to $e_{m+1}$ while fixing $\binom{Y}{0}$. Composing with
$G$ gives a determinant-one unitary fixing the last basis vector.
Restrict it to the first $m$ coordinates to obtain a matrix in
$\SU_m(A)$ sending $X$ to $Y$. Removing the extra rows one at a time,
we see that two nine-row descriptions of the same $Z$ are related by
a matrix in $\SU_9(A)$, which is a circuit by assumption.

After the ninth application of $Q$, the register holds
$Xu$. Padding $X$ with zero rows gives $GZ$ for some $G\in\SU_{27}(A)$,
so $X^\dagger X=Z^\dagger Z=I_3$. Lemma~\ref{cyc:lem:more-coordinates}(ii), with $R=A$ and $m=9$, gives
a matrix in $\SU_9(A)$ whose first column is the first column of $X$,
and its inverse sends that column to $e_1$. Orthogonality leaves the
other two columns in the last eight coordinates. The same lemma there,
and then in the last seven coordinates, sends them to $e_2$ and
$e_3$. Each
operation lies in $\SU_9(A)$ and is therefore a circuit by assumption.
The register now holds $u$ on the
first triple, so $Q^\dagger$ sends it to the first basis state.
Reversing the circuit prepares $x$.
\end{proof}

\begin{proof}[Proof of Proposition~\ref{cyc:prop:two-wires} for two qutrits]
Lemma~\ref{cyc:lem:nine} starts the induction. At $k\ge3$ we first
obtain the
phase $\omega$ on a single level. Indeed the nine exponents of
$T_{3,k}$ on one wire sum to nine. Balanced phases concentrate them
on that level, and $(\xi^9)^{3^{k-3}}=\omega$. Now let $a$ be a unit
vector over $B$. By preparing $a$ from that level and conjugating the
phase by the preparing circuit, we can apply $\omega$ on the
line of $a$ while fixing its perpendicular. This is the matrix
$I+(\omega-1)aa^\dagger$, and we call it the \emph{line
phase} of $a$.

The line phases are circuits, and conjugation by any unitary matrix over $B$
permutes them. This lets us form commutators with matrices for which
we do not yet have a circuit.
Let $\mathcal D$ be the group generated by the line phases of all unit
vectors over $B$. Its elements are circuits. Conjugating the line
phase of $a$ by any $g\in\SU_9(B)$ gives the line phase of $ga$. So
$\mathcal D$ is normalized by all of $\SU_9(B)$.

The group $\mathcal D$ contains every even permutation. Indeed, on any
three levels it contains $\diag(1,\omega,\omega^2)$. The gate $H_3$ on
those levels has determinant one, and it conjugates this diagonal to a
three-cycle of the three levels. The three-cycles generate the even
permutations. In particular $\mathcal D$ contains
the swap $\Pi$ of the first four levels with the next four.

For $U,V\in\SU_4(B)$ put $W_U=U\oplus I_5$ and $W_V=V\oplus I_5$,
acting on the first four levels.
Since $\mathcal D$ is normalized by $W_U$ and contains $\Pi$, it
contains $[W_U,\Pi]=(W_U\Pi W_U^{-1})\Pi^{-1}$. For the same reason it
contains $[[W_U,\Pi],W_V]$. By~\eqref{ar:eq:isolation} this is
$[U,V]\oplus I_5$.
Perfection gives every four-level special unitary, and permutations
and four-level generation give $\SU_9(B)$
(Propositions~\ref{ar:prop:perfection} and~\ref{ar:prop:cyclotomic-support}).
\end{proof}

\subsection{Real rotations for two qubits}\label{cyc:app:two-wire-inputs}

This appendix proves the two lemmas used for two qubits,
Lemma~\ref{cyc:lem:old-rotations} on rotations over the preceding
ring and Lemma~\ref{cyc:lem:four-real} below on perpendicular unit
vectors. As in the proof of Lemma~\ref{ar:lem:rational-arithmetic} in
Section~\ref{ar:sec:rational-proof}, the proofs use quaternions and the
matching of local solutions, now over real cyclotomic numbers in
place of $\Z[1/p]$. They use more of the arithmetic of quaternion
algebras and quadratic forms than the rest of the paper, for which we
refer to Voight~\cite{cyc:Voight} and
Schulze-Pillot~\cite{ar:SchulzePillot}.

We use the same argument at either of two adjacent heights of the
tower, that is, over $A^+$ and over $B^+$.
Fix $j\ge3$ and write $F=\Q(\zeta_{2^j})^+$. Let
$R^+=\mathcal O_F[1/2]$ be the real subring of $R_{2^j}$,
and put $q(y)=\sum y_i^2$. The \emph{content} of a vector $y$ is the
ideal of
$R^+$ generated by its coordinates. It plays the role of the
common factor in Section~\ref{ar:sec:rational-matching}, and a
rotation over $R^+$ does not change it. An \emph{odd place}
of $F$ is a finite place not above two, and the \emph{dyadic place}
is the unique place above two.

The first lemma is the analogue over $R^+$ of
Lemma~\ref{ar:lem:rational-arithmetic}.

\begin{lemma}[Three squares and a perpendicular unit vector]\label{cyc:lem:four-real}
For every nonzero vector over $R^+$ there is a vector in
$(R^+)^3$ with the same squared length and the same content.
Every vector in
$(R^+)^4$ has a perpendicular unit vector in
$(R^+)^4$.
\end{lemma}
\begin{proof}
\emph{Quaternions.} As in Section~\ref{ar:sec:rational}, we identify
vectors on four coordinates with quaternions, so that the squared
length becomes the norm. Let $D=(-1,-1)_F$ be the algebra of Hamilton
quaternions with coefficients in $F$, with basis
$1,{\bf i},{\bf j},{\bf i}{\bf j}$. Identify $(R^+)^4$ with
the subring $\Lambda=R^+[{\bf i},{\bf j}]$ of quaternions
with coefficients in $R^+$.
Its norm is $q$, and the last three coordinates are its trace-zero
quaternions, which we call \emph{pure}.

We need two facts about $D$ and $\Lambda$. The first is that $D$
\emph{splits} at every finite place $v$ of $F$. This means that over
the completion $F_v$ it becomes the algebra of $2\times2$ matrices,
with the norm becoming the determinant. Indeed, the rational Hamilton
algebra splits at every odd finite
place. At the dyadic place of $F$ the local degree $2^{j-2}$
is even, so $D$ splits there as
well~\cite[\S14.1 and Proposition~13.4.4]{cyc:Voight}.
The second fact concerns orders. An \emph{order} in $D$ is a subring
that is a full lattice over $R^+$, and it is \emph{maximal}
if no larger order contains it. The order $\Lambda$ is maximal, since
its trace discriminant is a power of two and hence a unit in
$R^+$.

\emph{Maximal orders are conjugate.} The argument below produces a
second maximal order, and we will need to move it back to $\Lambda$.
All maximal $R^+$-orders in $D$ are conjugate. Indeed $D$ is
split at the inverted place, so Voight's type formula applies
\cite[Corollary~28.5.10]{cyc:Voight}. It describes the conjugacy
classes of maximal orders by a quotient of a class group, called the
type group. At each remaining finite place
a maximal order is a matrix order
\cite[Lemma~10.5.4 and Corollary~10.5.5]{cyc:Voight}, and the reduced
norms of its normalizer, which here are determinants, contain all
units (use $\diag(u,1)$) and all
squares (use scalars).
Thus the type group is a quotient of the narrow ideal class group
of $R^+$ modulo squares. This is trivial, since $F$ has odd
narrow class number and inverting two gives a quotient of its narrow
class group~\cite[Proposition~1 and the first remark]{cyc:Dummit}.

\emph{Three squares.} We now prove the first claim. Let $y$ be a
nonzero vector, put $s=q(y)\ne0$ and let $I$ be the content of $y$.
We look for a pure quaternion in $\Lambda$ of norm $s$ and content
$I$. We first find one over the field $F$, with no control on its
content. The pure
quaternion norm represents $s$ over $F$ by Hasse--Minkowski. Indeed
it is positive definite at real places, where $s$ is positive, and at
each finite place it is the determinant on trace-zero $2\times2$
matrices, which represents every scalar. Fix a pure quaternion
$h\in D$ of norm $s$.

To correct the content we do not change $h$. Instead we build, one
place at a time, a maximal order in which $h$ has content $I$, and
then conjugate this order to $\Lambda$. At an odd place $v$, let
$R^+_v$ be the completion of $R^+$ and write
$I_v=\alpha R^+_v$. Since $s\in I_v^2$, the matrix
\[
 \alpha\begin{pmatrix}0&-s/\alpha^2\\1&0\end{pmatrix}
\]
has trace zero, norm $s$ and content $\alpha R^+_v$. It is
conjugate to $h$ over $F_v$, since both have characteristic
polynomial $X^2+s$ with distinct roots over an algebraic closure.
Transporting the matrix order back by this conjugation gives a
maximal local order in
which $h$ has the required content. Almost everywhere the original
order already works. The local orders piece together to a maximal
$R^+$-order by the local-global correspondence for
lattices~\cite[Theorem~9.4.9]{cyc:Voight}.
Conjugate it to $\Lambda$. The image of $h$ is pure and has
content $I$, since membership in each local scalar multiple of the
order is preserved. Its three pure coordinates give the first claim.

\emph{A perpendicular unit vector.} For the second claim take
$0\ne y\in\Lambda$ and, by the first claim, a pure $h\in\Lambda$ of
the same norm $s$ and content. We look for $a,b\in\Lambda$ of norm
one with $ay=hb$. The map $x\mapsto axb^{-1}$ is then a rotation of
$\Lambda$ that sends $y$ to $h$. Since $h$ is pure, it is
perpendicular to $1$, so the preimage of $1$ is a unit vector
perpendicular to $y$. We first find $a$ and $b$ at each place
dividing $s$. At each odd place dividing $s$, regard $y$ and $h$ as
matrices and
divide both by their common content generator. Each now has
a unit entry. Determinant-one row and column operations put both into
the same form $\diag(1,\det)$ by moving a unit to the upper left,
scaling it to one and clearing its row and column. Hence
$a_v y=h b_v$ with $a_v,b_v\in\Lambda_v^1$, where the superscript
denotes norm one. As $D$ splits above two, reduction of
$\Lambda^1$ modulo $s\Lambda$ is onto the norm-one group
\cite[Corollary~28.5.14]{cyc:Voight}. Choose $b\in\Lambda^1$
congruent to these $b_v$ modulo $s$ by the Chinese remainder theorem.
Then $a=h b\bar y/s$ is integral. At the places dividing $s$ it
differs from $a_v$ by an integral element, and elsewhere $s$ is a
unit in $R^+_v$. Its norm is one. Thus $x\mapsto axb^{-1}$
is an isometry of $\Lambda$ carrying $y$ to the pure quaternion $h$.
Pulling back $1$ gives the desired unit vector perpendicular to $y$.
For $y=0$ use $1$ itself.
\end{proof}

\begin{proof}[Proof of Lemma~\ref{cyc:lem:old-rotations}]
\emph{Lifting real rotations.} We first determine which rotations of
the six real coordinates have the form $\rho(V)$ with $V$ over the
ring. We call such a $V$ a lift of the rotation. There is one
condition over the field and one on integrality. A rotation is
\emph{proper} if it has determinant one. A proper rotation over $F$
is a product of an even number of reflections in vectors $y$, and its
\emph{spinor norm} is the product of the values $q(y)$, taken up to
squares in $F$.
Over $F$ the exterior square in
Appendix~\ref{cyc:sec:two-qubits} identifies the special unitary
group for $F(i)/F$ with the spin group $\operatorname{Spin}(q)$ in six
variables.
Over an algebraic closure this is the exterior-square double cover
$\SL_4\to\SO_6$, and the displayed real basis defines it over $F$. A proper rotation lifts
over $F$ exactly when its spinor norm is a square. If it and its
inverse preserve $(R^+)^6$, its lift over $F$ is integral
away from two, that is, it has entries in $R_{2^j}$.
In fact the real basis and the usual wedge basis span the same
lattice after adjoining $i$ and inverting two. So the exterior square
of the lift and its inverse are integral at every odd prime. At such
a prime, let $n_1,\ldots,n_4$ be the elementary divisor exponents of
the lift. These are the exponents of a uniformizer on the diagonal
when the lift is brought to diagonal form by integral changes of
basis. The exterior square then has the exponents $n_i+n_j$. They
therefore satisfy $n_i+n_j=0$ for every $i<j$, whence all $n_i=0$.
For unit $z,e$ the spinor norm of $r_zr_e$ is $q(z)q(e)=1$.
This proves part~(i) over $A^+$ and the corresponding assertion
over $B^+$ used in the two-qubit proof.

\emph{Separating the two vectors.} We turn to part~(ii). Take
$F=K_0^+$, so that
$R^+=A^+$, and put $c=\xi+\xi^{-1}$ and $d=c^2$. Since
$B^+=A^+\oplus cA^+$, the equation $q(a+cb)=1$ gives
\[
 a\cdot b=0,\qquad s+dt=1,\qquad s=q(a),\quad t=q(b).
\]

By Lemma~\ref{cyc:lem:four-real} choose $u,w\in(A^+)^3$ with the
squared lengths
and contents of $a,b$. If $b$ is already on the last triple, use its
own three coordinates for $w$. It suffices to find a rotation of
trivial spinor norm that sends $a,b$ to $(u,0),(0,w)$ and, together
with its inverse, preserves $(A^+)^6$. By the first step it is then
$\rho(V)$ for some $V\in\SU_4(A)$. We find it by the method of
Section~\ref{ar:sec:support-plan}, applied to the spin group of $q$. This
needs such a rotation over $F$, one at each odd place, and strong
approximation for the stabilizer of the pair $a,b$, which is the group
of corrections.

\emph{A rotation over the field.}
Over $F$, Witt's extension theorem gives an isometry that sends $a,b$
to $(u,0),(0,w)$, because the two pairs have the same squared lengths
and are both orthogonal. Let $W$ be the four-dimensional space
perpendicular to the target pair. Reflections in vectors of $W$ fix
the target pair, and we use them to correct the orientation and the
spinor norm. A reflection in $W$ corrects orientation if necessary.
The space $W$ represents every totally positive scalar $\theta$.
Indeed the form $q(z)-\theta x^2$, with $z\in W$ and $x\in F$, is
indefinite at each real place
and is isotropic at every finite place because its dimension is five
\cite[Theorem~5.31]{ar:SchulzePillot}. Hasse--Minkowski gives a
zero over $F$, whose last coordinate is nonzero since $W$ is positive
definite. The spinor norm of the proper isometry is totally positive.
Composing with two reflections in $W$, in vectors of norm one and of
norm a representative of this
class, therefore gives a rotation over $F$ with trivial spinor norm
that matches the pairs.

\emph{A rotation at each odd place.}
At an odd place at least one of $s,t$ is a unit because $s+dt=1$.
Split off that unit line and divide the other vector by its content
generator, doing the same on the target side. The normalized pair
spans a direct summand, since its second member is primitive in the
perpendicular to the first. The local lattice is \emph{unimodular},
meaning that its Gram matrix has unit determinant. In a unimodular
lattice such a summand
is regularly embedded, since every functional on it extends to the
lattice. Local Witt extension therefore matches the prescribed
vectors integrally~\cite[Theorem~1.44]{ar:SchulzePillot}.

The matching map must also be proper and have trivial spinor norm. We
correct both by reflections perpendicular to the matched pair, which
do not move it.
Their perpendicular contains a unimodular lattice of rank at least
three. In the complement of the first line, the other primitive
vector splits off a unit line if its norm is a unit. Otherwise it
and a vector pairing to one span a unimodular plane. The remaining
unimodular lattice contains a hyperbolic plane
\cite[Theorem~5.26]{ar:SchulzePillot}. A reflection there can correct
orientation. The spinor norm of a proper integral isometry is a
unit square class at an odd place. Indeed, match successive members
of an orthogonal basis of unit-valued norms by reflections. For two
vectors of the same unit-valued norm the squared norms of their sum
and difference add to four times that unit. At least one is therefore
a unit, and reflection in it matches the vectors up to sign. The
hyperbolic plane represents all units, so two further reflections
there correct the spinor norm.

\emph{Strong approximation for the stabilizer.}
The stabilizer of the pair $a,b$ is the spin group of the
four-dimensional space perpendicular to $a$ and $b$. For strong
approximation this space must be isotropic at the dyadic place $v$.
At every real embedding $0<s<1$, since $d$ is totally
positive and $a,b$ are both nonzero. The element $s\in A^+$ is integral
at every odd place. If it were integral at $v$ as well, its absolute norm
would be an integer strictly between zero and one. Hence $v(s)<0$ for
the normalized valuation. Also $v(d)=1$,
since $d$ is the norm to $F$ of the uniformizer $1+\xi^2$ in $K_0$.
Now $dt=1-s$ gives $1+v(t)=v(1-s)=v(s)$.
The determinant of the space has square class
$1/(st)$, of odd valuation at $v$. The space is
therefore isotropic at $v$, since the unique anisotropic form in four
variables
over this local field is the division quaternion norm and has square
determinant~\cite[Theorem~5.31]{ar:SchulzePillot}. Its spin group
then has strong
approximation away from the real places and $v$
\cite[Theorem~9.15 and Corollary~9.17]{ar:SchulzePillot}.
At each odd place where the rotation over $F$ is not integral, the
corrections in the stabilizer that make it integral form an open set,
and this set is nonempty because of the rotation found at that place.
Strong approximation gives a correction over $F$ that lies in all
these sets and is integral at every other odd place. The corrected map
is a single rotation of trivial
spinor norm that sends $a,b$ to $(u,0),(0,w)$ and is integral on the
real lattice away from two. Its lift is in
$\SU_4(A)$ by the first step. Choosing $w$ as
specified fixes $b$ whenever it already lies on the last triple.
\end{proof}

\end{document}